\documentclass[11pt,onecolumn]{IEEEtran}

\usepackage{amsmath, amssymb, amsfonts, amsthm, amstext}
\usepackage{bm}
\usepackage{bbm}
\usepackage{mathrsfs}

\usepackage{graphicx}
\usepackage{epstopdf}
\usepackage[table,xcdraw]{xcolor}
\usepackage{array}
\usepackage{tabularx}
\usepackage{multirow}
\usepackage{multicol}
\usepackage[caption=false, font=footnotesize]{subfig}
\usepackage{adjustbox}
\usepackage{booktabs}
\usepackage{etoolbox}
\makeatletter
\patchcmd{\@makecaption}
  {\@IEEEtabletopskipstrut{\normalfont\footnotesize #1}\\{\normalfont\footnotesize\scshape #2}}
  {\@IEEEtabletopskipstrut{\normalfont\footnotesize #1\nobreakspace{\normalfont\footnotesize\scshape #2}}}
  {}{}
\makeatother

\usepackage[linesnumbered,ruled,vlined]{algorithm2e}
\SetKwComment{Comment}{\color{blue} $\triangleright$\ }{}
\SetKwInOut{KwIn}{Input}
\SetKwInOut{KwOut}{Output}
\SetKwProg{Proc}{Subroutine}{}{}

\usepackage{indentfirst}
\usepackage{verbatim}
\usepackage{stfloats}
\usepackage{float}
\usepackage{placeins}
\usepackage{color}
\usepackage{cite}
\usepackage[colorlinks=true,linkcolor=blue,citecolor=blue]{hyperref}
\usepackage{enumitem}
\usepackage{scalerel}
\usepackage{dsfont}

\newcommand{\cE}{\mathcal{E}}

\theoremstyle{definition}
\newtheorem{theorem}{\bf Theorem}
\newtheorem{lemma}{\bf Lemma}
\newtheorem{proposition}{\bf Proposition}
\newtheorem{corollary}{\bf Corollary}

\newtheorem{definition}{\bf Definition}
\newtheorem{remark}{\bf Remark}

\newtheorem{example}{\bf Example}

\newcommand{\flgcpc}{{\sc FL-GCPC}}
\newcommand{\bolin}[1]{{\color{blue}[Bolin: #1]}}
\newcommand{\shuche}[1]{{\color{blue}[Shuche: #1]}}

\begin{document}

\title{Polar Codes for Probabilistic Function Correction}

\author{Bolin Wu,
        Shuche Wang,
        Kai Niu,~\IEEEmembership{Senior Member,~IEEE,}
        Kui Cai,~\IEEEmembership{Senior Member,~IEEE}
\thanks{
  Bolin Wu is with the School of Mathematical Sciences, Beijing University of Posts and Telecommunications, Beijing 100876, China. (e-mail: bolinwu@bupt.edu.cn.)\\ \indent
  Shuche Wang is with the Department of Mathematics, National University of Singapore, Singapore 119076. (e-mail: shuche.wang@u.nus.edu.)
  \\ \indent
  Kai Niu is with the Key Laboratory of Universal Wireless Communications, Ministry of Education, Beijing University of Posts and Telecommunications, Beijing 100876, China. (e-mail: niukai@bupt.edu.cn.)
  \\ \indent
  Kui Cai is with the Science, Mathematics and Technology Cluster, Singapore University of Technology and Design, Singapore, 487372. (e-mail: cai\_kui@sutd.edu.sg.)\\ \indent
(Corresponding author: Shuche Wang.)}}


\maketitle

\begin{abstract}
This paper investigates probabilistic function-correcting codes, in which a destination reconstructs a prescribed function of a source message from a noisy systematic observation and the output of an independent memoryless redundancy channel. We establish the operational redundancy limit as the ratio of the conditional entropy of the function value given the systematic output to the redundancy-channel capacity and prove a matching strong converse. To construct explicit codes for this setting, we propose function-label generalized concatenated polar codes (FL-GCPC), which compress ordered binary label planes using outer source polar codes with decoder side information and protect the aggregate payload through an inner channel polar code. Although FL-GCPC achieves the optimal redundancy limit asymptotically for any injective label mapping, its finite-length performance depends critically on the mapping and inner-outer rate allocation. In this regime, we show that mappings inducing the same nested partition chain generate identical synthetic reliability spectra, which reduces the mapping search space to distinct partition chains. To accurately evaluate these spectra over continuous systematic observations, we develop a finite-atom Blackwell-measure framework that combines a boundary-aware proposal density with moment-preserving reduction under a bounded atom budget. The inner and outer error estimates yield an end-to-end design metric for joint mapping selection and rate allocation. Numerical results show that FL-GCPC achieves substantial finite-length gains over conventional error-correcting codes with less redundancy and lower error rates.
\end{abstract}


\section{Introduction}

\IEEEPARstart{R}{eliable} reconstruction of the entire transmitted message constitutes the foundational objective of classical error-correcting codes (ECCs). In many modern communication and sensing systems, however, the destination requires only a specific attribute of the source data, such as an aggregate statistic, an empirical count, or a decision threshold. Under this operational criterion, decoding succeeds whenever the receiver determines the prescribed function of the message. Transmitted vectors that share the same function value are operationally equivalent for the end task. A coding scheme can therefore reduce channel redundancy by protecting the partition classes of the message space rather than the individual message points. Function-correcting codes (FCCs) formalize this coding paradigm \cite{lenz2023function}, in which code design is governed jointly by the channel characteristics and the message partition induced by the objective function.

Under an adversarial error model, the function-induced partition gives rise to distance requirements between codewords corresponding to different function values. Lenz et al.\ \cite{lenz2023function} characterized these requirements through irregular-distance codes, which provided general redundancy bounds and constructions for functions of interest. Subsequent research expanded this paradigm through graph-theoretic and optimal redundancy bounds for specific function classes \cite{premlal2025function,zhang2025optimal}, alongside adaptations to symbol-pair read channels \cite{xia2024symbolpair}. These results establish how the structure of a function governs the redundancy needed to correct prescribed error patterns. For transmission over a probabilistic channel, a further design consideration is the statistical information about the function contained in the received observation.

In probabilistic FCCs, the source block is transmitted systematically through a noisy channel, and the encoder sends additional redundancy over an independent memoryless channel. The decoder uses both channel outputs to reconstruct the prescribed function sequence, where reliability is measured by the average function block error probability. The systematic observation serves as decoder side information for compressing the function sequence. The Slepian--Wolf theorem identifies the minimum asymptotic description rate as the conditional entropy of the function value given the systematic observation \cite{slepian1973noiseless}. Combining this compression step with channel coding yields an achievable asymptotic redundancy rate equal to the ratio of that conditional entropy to the redundancy-channel capacity, measured in redundancy-channel uses per source symbol \cite{tuncel2006slepian}. We establish this ratio as the operational redundancy limit by proving a matching strong converse under which the average function block error probability tends to one as the blocklength grows at any fixed redundancy rate below this threshold. This limit serves as the asymptotic benchmark for the finite-blocklength code constructions studied in this paper.


Polar coding provides the asymptotic foundations for this architecture. Source polarization achieves lossless compression at the conditional-entropy limit with decoder side information, and channel polarization achieves the capacity of binary-input memoryless symmetric (BMS) channels \cite{arikan2010source,arikan2009channel}. 
A multilevel representation extends binary source polarization to a finite function alphabet, where an injective binary mapping decomposes each function value into ordered label bits, each of which is compressed conditionally on the preceding bits and the systematic observation. Related binary decompositions underlie multilevel polar-coded modulation \cite{seidl2013polar}; Joint source-channel polar coding \cite{dong2021joint} and generalized concatenated polar constructions \cite{trifonov2011generalized} provide further design techniques. These results motivate a generalized concatenated polar construction for probabilistic FCCs, with outer source polar codes and a rate-matched inner channel polar code protecting their combined payload. These asymptotic foundations do not, however, determine its finite-blocklength design. Three main challenges arise as follows.

\emph{Mapping-dependent finite-blocklength performance.} By the chain rule, the sum of the stagewise conditional-entropy compression rates equals the conditional entropy of the function value given the systematic observation for any injective mapping, so the asymptotic redundancy limit does not determine the choice of mapping. At finite blocklengths, different mappings can induce different component sources and synthetic-bit reliability profiles. Each function value represents a class of source messages and is observed through a weighted mixture of their systematic-channel output distributions. Each label prefix groups these classes, and the next label bit splits their combined posterior mass. Geometric labeling rules for conventional constellations do not directly prescribe suitable partitions of these function-induced mixtures. Moreover, the combinatorial growth in admissible mappings makes direct enumeration costly, so equivalent mappings must be characterized to avoid redundant evaluations.

\emph{Accurate evaluation of synthetic-bit error probabilities.} For the binary-input additive white Gaussian noise (BI-AWGN) systematic channel, the posterior log-likelihood ratios (LLRs) are log-ratios of function-dependent Gaussian mixtures, and their distributions need not be Gaussian and can be multimodal. Scalar Bhattacharyya bounds \cite{arikan2009channel} are insufficient to distinguish synthetic positions with similar reliabilities, and a standard Gaussian approximation \cite{trifonov2012efficient} need not accurately represent these distributions. Distributional methods, including degrading and upgrading constructions \cite{tal2013construct}, provide more detailed descriptions, but their numerical implementation requires a balance between accuracy and computational cost. Blackwell measures provide an exact distributional representation and polarization recursion without a Gaussian assumption \cite{goela2020blackwell}. Applying this framework to probabilistic FCCs nevertheless requires accurate initialization from the continuous mixture posteriors and a tractable approximation of the subsequent recursion. At moderate to high signal-to-noise ratios (SNRs), observations near the label-dependent decision boundaries can dominate the error probability despite their low probability under the output distribution, making direct sampling inefficient. Accurate finite-length construction therefore requires a tractable distributional method that resolves these low-reliability regions while controlling the complexity of polarization recursion.

\emph{Coupled inner-outer code design.} At a fixed redundancy length, transmitting more payload bits reduces the number of outer synthetic bits that must be inferred from side information, but raises the inner code rate and leaves less protection for the payload. Existing double polar codes exploit iterative soft-information exchange between source and channel decoders \cite{dong2021joint}, while generalized concatenated polar constructions allocate outer-code rates according to the reliabilities of the inner subchannels \cite{trifonov2011generalized}. These methods do not directly determine how much information the function-dependent source codes should pass to the inner code. This choice requires evaluating both the outer reconstruction error and the decoding error of the rate-matched inner code. Because the label mapping also affects the required payload through the outer reliability profile, an end-to-end finite-blocklength criterion is needed to select the mapping and payload length and construct the corresponding inner and outer codes.

To address these challenges, we develop function-label generalized concatenated polar coding (FL-GCPC) for probabilistic FCCs. The scheme compresses ordered binary label planes using outer source polar codes with decoder side information and protects the aggregate payload through a rate-matched inner channel polar code.

\subsection{Contributions}

The main contributions are as follows.
\begin{enumerate}
  \item We develop FL-GCPC as a constructive coding scheme for probabilistic FCCs and prove that it asymptotically achieves the operational redundancy limit with vanishing function block error probability for any fixed injective mapping. We characterize how the mapping from function values to binary labels affects the outer codes through its induced partition chain. At each stage, mappings sharing the same parent and child partitions have the same genie-aided error probability at every outer synthetic-bit position for every polar blocklength; in particular, mappings with the same chain share the entire outer error spectrum. Conversely, distinct chains can be distinguished by suitable source and systematic-channel laws at their first differing stage. These results reduce the mapping search for outer-code design to one representative per partition chain and allow stagewise reliability profiles to be reused across chains when the corresponding parent and child partitions coincide.
  
  \item We estimate the outer synthetic-bit error probabilities using the Blackwell measures of the conditional label sources. For BI-AWGN systematic channels, we construct finite-atom initial measures by combining boundary-aware importance sampling with randomized quasi-Monte Carlo integration. The proposal includes samples near the decision boundaries to resolve low-probability observations that contribute to decoding errors. We apply Gauss--Christoffel reduction to control the number of atoms during the polarization recursion. The proposed method provides accurate estimates of the outer synthetic-bit error probabilities and can also be used to evaluate bit-position reliabilities in rate-matched inner polar codes.
  
  \item We derive an end-to-end SC error bound for arbitrary outer decoding sets and inner information sets. We use the synthetic-bit error estimates from the Blackwell-measure analysis to form a design metric that combines the outer reconstruction and inner decoding contributions. At a fixed redundancy length, minimizing this metric selects the mapping and compression payload. The corresponding outer decoding sets and inner information set follow from their respective synthetic-bit error orderings. The same metric also guides redundancy-length selection under a prescribed threshold on the estimated error sum.
\end{enumerate}

\subsection{Organization and Notation}

Section~\ref{sec:model} formulates the probabilistic FCC model and establishes the first-order redundancy benchmark. Section~\ref{sec:flgcpc} presents FL-GCPC and its reliability analysis. Section~\ref{sec:error-outer-codes} develops the Blackwell-based evaluation of synthetic-bit error probabilities. Section~\ref{sec:finite-length-mapping} characterizes label mapping dependence and develops the joint finite-blocklength design. Section~\ref{sec:numerical-res} presents numerical results. Section~\ref{sec:conclusion} concludes the paper.

\emph{Notation Conventions:}
All logarithms are to base two, whereas natural logarithms are used for
LLRs. Random variables are denoted by uppercase letters,
and their realizations by the corresponding lowercase letters. For a
random variable $X$, $P_X$ denotes its probability assignment, and
$P_{Y\mid X}$ denotes the corresponding conditional distribution. 

The notation $x^n$ denotes the row vector $(x_1,\ldots,x_n)$, and
$x_{\mathcal A}$ denotes the subvector indexed by
$\mathcal A\subseteq[1:n]$, with the indices arranged in increasing
order. A void subvector is understood to be empty, and $\boldsymbol{0}$
denotes an all-zero vector of the appropriate dimension. Calligraphic
letters denote alphabets or sets, and $|\mathcal A|$ denotes the
cardinality of a finite set $\mathcal A$. For integers $i\leq j$, let
$[i:j]\triangleq\{i,i+1,\ldots,j\}$. We set $[i:j]=\varnothing$ when $i>j$. The indicator function of a set
$\mathcal A$ is denoted by $\mathbbm{1}_{\mathcal A}(\cdot)$, and
$\mathcal A^{\mathsf c}$ denotes the complement of $\mathcal A$ with
respect to the relevant ambient set. We write $\mathbf{1}\{E\}$ for the indicator of an event or condition $E$.

The Dirac measure at $x$ is denoted by $\Delta_x$. We use
$H(\cdot)$, $I(\cdot;\cdot)$, $\mathbb{E}[\cdot]$,
$\operatorname{Var}[\cdot]$, and $\Pr\{\cdot\}$ for entropy, mutual
information, expectation, variance, and probability, respectively. For a binary random variable $X$ with side information $Y$, define the
source Bhattacharyya parameter as
\begin{equation}
  Z(X\mid Y)
  \triangleq
  2\int_{\mathcal Y}
  \sqrt{P_{X\mid Y}(0\mid y)P_{X\mid Y}(1\mid y)}
  \,P_Y(\mathrm{d}y).
  \label{eq:source-bhattacharyya-parameter}
\end{equation}
A channel transition law is denoted by $W$. Let $\mu$ be any measure on
$\mathcal Y$ that dominates both $W(\cdot\mid 0)$ and
$W(\cdot\mid 1)$, and write
$W(y\mid x)\triangleq \frac{\mathrm dW(\cdot\mid x)}{\mathrm d\mu}(y)$
for the corresponding Radon--Nikodym density. The channel Bhattacharyya
parameter is
\begin{equation}
  Z_{\mathrm B}(W)
  \triangleq
  \int_{\mathcal Y}
  \sqrt{W(y\mid 0)W(y\mid 1)}\,\mu(\mathrm{d}y).
  \label{eq:channel-bhattacharyya-parameter}
\end{equation}
This definition is independent of the choice of $\mu$. For discrete output
alphabets, the integrals reduce to sums. When $X$ is
uniform and $Y$ is the output of $W$, $Z(X\mid Y)=Z_{\mathrm B}(W)$.

\section{System Model and Fundamental Limit}\label{sec:model}

This section formulates the probabilistic FCC problem, characterizes the mixture structure of the induced target posterior at the receiver, and establishes the fundamental redundancy limit alongside conventional ECC baselines.

\subsection{System Model}\label{subsec:FCC_model}

Let $U$ be a discrete random variable taking values in a finite alphabet $\mathcal{U}$ with distribution $P_U$, and let $\varphi:\mathcal{U}\to\mathcal{S}$ be a prescribed target function with finite image $\mathcal{S}\triangleq\varphi(\mathcal{U})$. Rather than reconstructing the source $U$, the receiver aims to recover the target attribute $S\triangleq\varphi(U) \in \mathcal{S}$. When approximating a real-valued function $f$ via a finite quantizer $Q_{\mathrm{quant}}$, the quantizer is absorbed into the target mapping by defining $\varphi = Q_{\mathrm{quant}}\circ f$, so that exact recovery refers strictly to the discrete target $S$ rather than the unquantized value $f(U)$.

\begin{figure*}[t]
  \centering
  \includegraphics[width=0.8\textwidth]{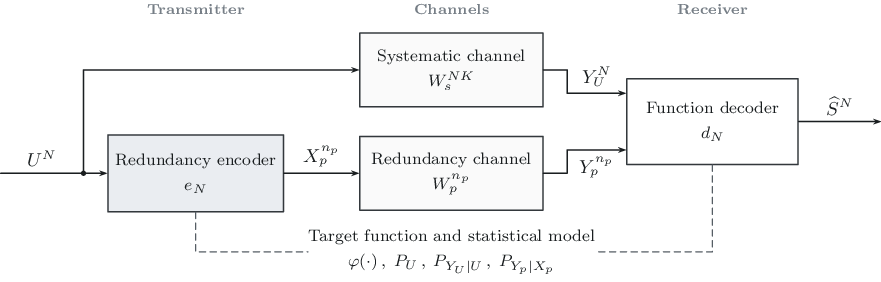}
  \caption{System model of a probabilistic FCC. The encoder maps the source block $U^N$ to a redundancy sequence $X_p^{n_p}$ to protect the target $S^N = \varphi^N(U^N)$. The decoder observes both the noisy systematic output $Y_U^N$ and the parity output $Y_p^{n_p}$ to reconstruct $S^N$ without decoding $U^N$. Channel statistics and the target mapping $\varphi$ are known to both terminals, while the channel outputs are available only at the receiver.}
  \label{fig:operational_fcc_model}
\end{figure*}

Consider a block $U^N=(U_1,\ldots,U_N)$ of $N$ independent and identically distributed (i.i.d.) copies of $U$ drawn according to $P_U$, and let $S^N=\varphi^N(U^N)$ denote the corresponding target block, where $\varphi^N$ applies $\varphi$ componentwise. The mapping $\varphi$ and all statistical models are known to both terminals. As illustrated in Fig.~\ref{fig:operational_fcc_model}, the source block reaches the receiver through two paths.

\emph{Systematic path.} Each source symbol $U_i$ is transmitted uncoded across a memoryless \emph{systematic channel} $P_{Y_U \mid U}$ with a standard Borel output alphabet $\mathcal{Y}_U$, yielding the systematic observation $Y_U^N=(Y_{U,1},\ldots,Y_{U,N})$. For bitwise systematic transmission, each source symbol is a $K$-bit vector $U=(U^{(1)},\ldots,U^{(K)})\in\{0,1\}^K$, and each component bit is sent independently over a BMS channel $W_s:\{0,1\}\to\mathcal{Y}_s$. In this case, $\mathcal{Y}_U=\mathcal{Y}_s^K$ and
\begin{equation}
    P_{Y_U \mid U}(\mathrm{d} y \mid u) = \prod_{k=1}^{K} W_s(\mathrm{d} y^{(k)} \mid u^{(k)}).
    \label{eq:bitwise_systematic_channel}
\end{equation}

\emph{Redundancy path.} To facilitate target recovery, the encoder maps $U^N$ to a binary redundancy sequence $X_p^{n_p}\in\{0,1\}^{n_p}$, which is transmitted across $n_p$ independent uses of a BMS \emph{redundancy channel} $W_p:\{0,1\}\to\mathcal{Y}_p$ with capacity $C_p \triangleq \max_{P_{X_p}} I(X_p; Y_p) > 0$, attained by the uniform input distribution. Conditioned on $X_p^{n_p}$, the redundancy channel output $Y_p^{n_p}$ is independent of $(U^N, Y_U^N)$, inducing the Markov chain $(U^N, Y_U^N) \to X_p^{n_p} \to Y_p^{n_p}$ and
\begin{equation}
    P_{Y_p^{n_p} \mid X_p^{n_p}, U^N, Y_U^N}(\mathrm{d} y_p^{n_p} \mid x_p^{n_p}, u^N, y_U^N) = \prod_{t=1}^{n_p} W_p(\mathrm{d} y_{p,t} \mid x_{p,t}).
    \label{eq:op_redundancy_law}
\end{equation}

\begin{definition}[Probabilistic FCC]
\label{def:probabilistic_fcc}
For integers $N \geq 1$ and $n_p \geq 0$, an $(N,n_p)$ probabilistic FCC $\mathcal{C} = (e_N, d_N)$ consists of
\begin{itemize}
  \item a measurable deterministic encoding function $e_N: \mathcal{U}^N \to \{0,1\}^{n_p}$ that generates the redundancy sequence $X_p^{n_p} = e_N(U^N)$;
  \item a measurable deterministic decoding function $d_N: \mathcal{Y}_U^N \times \mathcal{Y}_p^{n_p} \to \mathcal{S}^N$ that forms the target estimate $\widehat{S}^N = d_N(Y_U^N, Y_p^{n_p})$.
\end{itemize}
Its average function block error probability and redundancy rate are defined respectively as
\begin{equation*}
  P_{\rm e}^{(N)}(\mathcal{C}) \triangleq \Pr\{\widehat{S}^N \ne S^N\}, \qquad R_p^{(N)} \triangleq \frac{n_p}{N},
\end{equation*}
where the rate $R_p^{(N)}$ is measured in redundancy-channel uses per source symbol.
\end{definition}

Let $P_{e}^{\star}(N,n_p) \triangleq \inf\{ P_{\rm e}^{(N)}(\mathcal C): \mathcal C\text{ is an }(N,n_p)\text{ probabilistic FCC} \}$ denote the optimal function block error probability. Given an error tolerance $\epsilon \in [0,1)$, the minimum required redundancy length is
\begin{equation*}
  n_p^\star(N,\epsilon) \triangleq \min \{n_p \in \mathbb{N}_0 : P_{\rm e}^{\star}(N,n_p) \leq \epsilon\}.
\end{equation*}
We use the convention $\min\varnothing=+\infty$. A redundancy rate $R \geq 0$ is said to be \emph{$\epsilon$-achievable} if there exists a sequence of $(N, n_p(N))$ probabilistic FCCs $\{\mathcal{C}_N\}_{N \geq 1}$ such that $\limsup_{N \to \infty} n_p(N)/N \leq R$ and $\limsup_{N \to \infty} P_{\rm e}^{(N)}(\mathcal{C}_N) \leq \epsilon$. The optimal asymptotic redundancy rate at error tolerance $\epsilon$ is
\begin{equation}
  R_p^\star(\epsilon) \triangleq \inf \{R \geq 0 : R \text{ is } \epsilon\text{-achievable}\}.
  \label{eq:op_asymptotic_rate}
\end{equation}

\subsection{Function Regions and the Mixture Posterior}\label{subsec:residual}

For each $s\in\mathcal{S}$, the \emph{function region} $\mathcal{U}_s \triangleq \varphi^{-1}(\{s\}) = \{u \in \mathcal{U} : \varphi(u) = s\}$ collects all source configurations that map to the same functional attribute. The collection $\{\mathcal{U}_s\}_{s\in\mathcal{S}}$ forms a partition of $\mathcal{U}$. Since $\mathcal{U}$ is finite, there exists a measure $\mu_U$ on $\mathcal{Y}_U$ dominating $P_{Y_U \mid U=u}$ for every $u\in\mathcal{U}$, with corresponding Radon--Nikodym density $w_U(y_U \mid u) \triangleq \frac{\mathrm{d}P_{Y_U \mid U=u}}{\mathrm{d}\mu_U}(y_U)$. Given the systematic channel output $Y_U = y_U$, the posterior distribution over the target alphabet $\mathcal{S}$ satisfies, for $P_{Y_U}$-almost every $y_U$,
\begin{equation}
  P_{S \mid Y_U}(s \mid y_U) = P_{U \mid Y_U}(\mathcal{U}_s \mid y_U) = \sum_{u \in \mathcal{U}_s} P_{U \mid Y_U}(u \mid y_U)
  = \frac{\sum_{u\in\mathcal{U}_s}P_U(u)\,w_U(y_U \mid u)}{\sum_{u\in\mathcal{U}}P_U(u)\,w_U(y_U \mid u)},
  \quad s\in\mathcal{S}.\label{eq:posterior}
\end{equation}

The residual uncertainty regarding the target attribute given $Y_U$ is quantified by the conditional entropy
\begin{equation*}
  H(S \mid Y_U) = -\mathbb{E}\left[ \sum_{s \in \mathcal{S}} P_{S \mid Y_U}(s \mid Y_U) \log P_{S \mid Y_U}(s \mid Y_U) \right].
\end{equation*}
Since $S=\varphi(U)$ is a deterministic mapping, the total source uncertainty decomposes via the chain rule as
\begin{equation}
  H(U \mid Y_U) = H(S \mid Y_U) + H(U \mid S, Y_U).
  \label{eq:uncertainty_decomposition}
\end{equation}
The term $H(U \mid S, Y_U)$ represents the intra-region uncertainty, which is irrelevant to function recovery. Therefore, the redundancy sequence transmitted over $W_p$ only needs to resolve the inter-region ambiguity $H(S \mid Y_U)$.

Structurally, the receiver observes each target value $s \in \mathcal{S}$ through a mixture of the channel output laws across its function region $\mathcal{U}_s$. In standard bitwise transmission where $\varphi$ is the identity, each bit value corresponds to a single channel law, so the channel LLR over a BI-AWGN channel is Gaussian conditioned on the transmitted bit. Under a many-to-one mapping $\varphi$, however, the posterior $P_{S \mid Y_U}$ in~\eqref{eq:posterior} is a ratio of mixtures. When $\mathcal{S}$ is represented by binary labels for polar coding, the choice of label mapping determines how the function regions are successively partitioned into binary mixtures. Consequently, the induced label-bit LLR distributions need not be Gaussian and can be multimodal, even conditioned on the true label bit. For continuous-output channels such as BI-AWGN, accurately resolving the low-reliability regions near the decision boundaries between function subsets is critical for evaluating decoding error probabilities. Tracking these mixture posteriors via Blackwell measures and optimizing the binary label mapping are addressed in Sections~\ref{sec:error-outer-codes} and~\ref{sec:finite-length-mapping}, respectively.

\begin{example}\label{ex:hamming}
Let $U$ be uniformly distributed on $\{0,1\}^7$ and consider the Hamming weight $S=\mathrm{wt}(U)\in\{0,1,\ldots,7\}$, where $|\mathcal{U}_s|=\binom{7}{s}$. At the receiver, the hypothesis $S=3$ is observed through a mixture of $35$ channel output laws, whereas $S=0$ corresponds to a single output law.
\end{example}

\subsection{Fundamental Limit and Sources of Gain}

\begin{proposition}[Operational redundancy limit and strong converse]
\label{thm:operational_redundancy_limit}
Let $\{(U_i,Y_{U,i})\}_{i=1}^{\infty}$ be an i.i.d.\ sequence, where each $U_i$ takes values in a finite alphabet $\mathcal{U}$ and $Y_{U,i}$ takes values in a standard Borel space $\mathcal{Y}_U$. Let $S_i = \varphi(U_i) \in \mathcal{S}$ with $|\mathcal{S}| < \infty$, and let $W_p: \{0,1\} \to \mathcal{Y}_p$ be a BMS redundancy channel with capacity $C_p > 0$. Then, for every fixed error tolerance $\epsilon \in (0,1)$, the minimum required redundancy length $n_p^\star(N,\epsilon)$ satisfies
\begin{equation}
  R_p^\star(\epsilon) = \lim_{N\to\infty} \frac{n_p^\star(N,\epsilon)}{N} = \frac{H(S\mid Y_U)}{C_p}.
  \label{eq:op_first_order_limit}
\end{equation}
The operational limit \eqref{eq:op_first_order_limit} also holds under the vanishing-error criterion, i.e., $R_p^\star(0) = H(S\mid Y_U)/C_p$. Furthermore, for any sequence of $(N, n_p(N))$ probabilistic FCCs, the condition
\begin{equation}
  \limsup_{N\to\infty} \frac{n_p(N)}{N} < \frac{H(S\mid Y_U)}{C_p}
  \label{eq:op_strong_converse_condition}
\end{equation}
implies that $\lim_{N\to\infty} P_{\rm e}^{(N)} = 1$.
\end{proposition}

The proof of Proposition~\ref{thm:operational_redundancy_limit} combines source--channel separation with decoder side information. The achievability scheme pairs Slepian--Wolf compression of $S^N$~\cite{slepian1973noiseless} with channel codes over $W_p$~\cite{ShamaiVerduZamir1998}. The strong converse follows from a conditional extension of the joint source--channel converse bounds in~\cite{Han2003,KostinaVerdu2013}. A self-contained proof is given in Appendix~\ref{app:proof_operational_redundancy_limit}.

Observing $U^N$ rather than $S^N$ at the encoder cannot lower the asymptotic first-order redundancy limit. For a fixed redundancy channel, this limit depends on the induced joint law $P_{S,Y_U}$ only through $H(S\mid Y_U)$. Moreover, for any injective map $\lambda$ from $\mathcal{S}$ to fixed-length binary strings, recovering $S^N$ and recovering $\lambda^N(S^N)$ are equivalent up to deterministic post-processing. Hence $P_{\rm e}^\star(N,n_p)$ and $n_p^\star(N,\epsilon)$, and therefore the limit~\eqref{eq:op_first_order_limit}, are the same for every label mapping of $\mathcal{S}$. As shown in Section~\ref{sec:finite-length-mapping}, this invariance does not extend to structured multistage schemes, whose finite-blocklength performance depends on the choice of mapping.


\begin{figure*}[t]
  \centering
  \includegraphics[width=\textwidth]{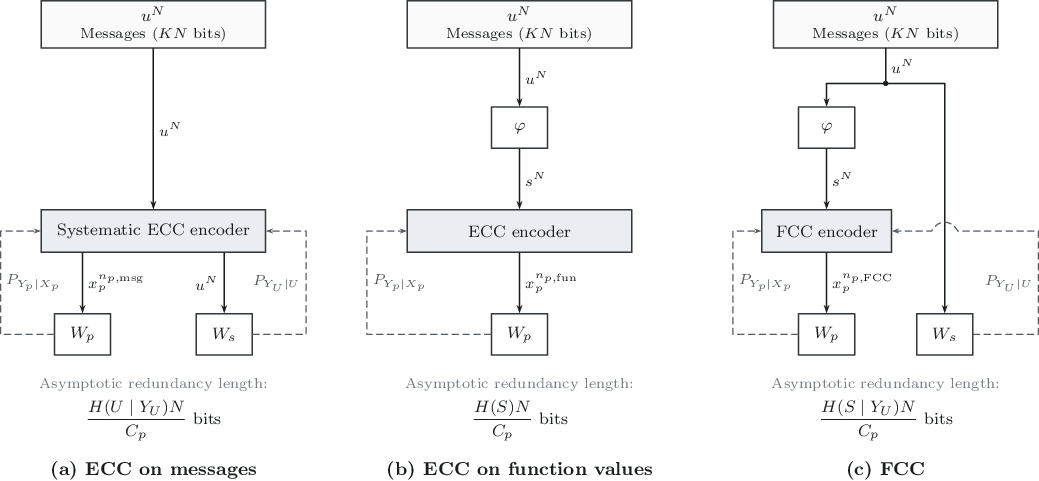}
  \caption{Operational comparison between FCC and conventional ECC-based strategies for reliable function recovery. Solid arrows denote the operational information flows, whereas dashed arrows represent code design adaptation to the underlying channel transition probabilities.}
  \label{Fig_FCC_vs_ECC}
\end{figure*}

To identify the sources of rate reduction in FCC, we compare Proposition~\ref{thm:operational_redundancy_limit} against two conventional error-correction baselines, whose operational architectures are illustrated in Fig.~\ref{Fig_FCC_vs_ECC}:
\begin{enumerate}
  \item \emph{ECC on messages:} A systematic ECC is deployed to protect $U^N$ under the full-message reliability constraint $\Pr\{\widehat{U}^N \neq U^N\} \to 0$. The decoder reconstructs $U^N$ as $\widehat{U}^N$ from $(Y_U^N, Y_p^{n_p})$ and subsequently evaluates $\widehat{S}^N = \varphi^N(\widehat{U}^N)$.
  \item \emph{ECC on function values:} The transmitter computes $S^N$ and encodes it via a standalone source--channel code over $W_p$, while the decoder recovers $\widehat{S}^N$ directly from $Y_p^{n_p}$ under $\Pr\{\widehat{S}^N \neq S^N\} \to 0$ without utilizing $Y_U^N$.
\end{enumerate}
The corresponding optimal first-order redundancy rates are given by
\begin{equation*}
  R_{\mathrm{msg}}^\star = \frac{H(U\mid Y_U)}{C_p}, \qquad
  R_{\mathrm{fun}}^\star = \frac{H(S)}{C_p}, \qquad
  R_{\mathrm{FCC}}^\star = \frac{H(S\mid Y_U)}{C_p}.
\end{equation*}
By~\eqref{eq:uncertainty_decomposition} and the identity $H(S) - H(S \mid Y_U) = I(S; Y_U)$, the rate savings achieved by FCC decompose as
\begin{align}
  R_{\mathrm{msg}}^\star - R_{\mathrm{FCC}}^\star &= \frac{H(U\mid S,Y_U)}{C_p}, \label{eq:msg_gain}\\
  R_{\mathrm{fun}}^\star - R_{\mathrm{FCC}}^\star &= \frac{I(S;Y_U)}{C_p}. \label{eq:fun_gain}
\end{align}
The \emph{function-recovery gain} in \eqref{eq:msg_gain} arises from bypassing the intra-region uncertainty $H(U \mid S, Y_U)$, avoiding the expenditure of channel resources on distinguishing source realizations within the same function region. The \emph{side-information gain} in \eqref{eq:fun_gain} accounts for the mutual information $I(S; Y_U)$ already provided by the systematic observation.

\begin{figure*}[t]
  \centering
  \includegraphics[scale=0.75]{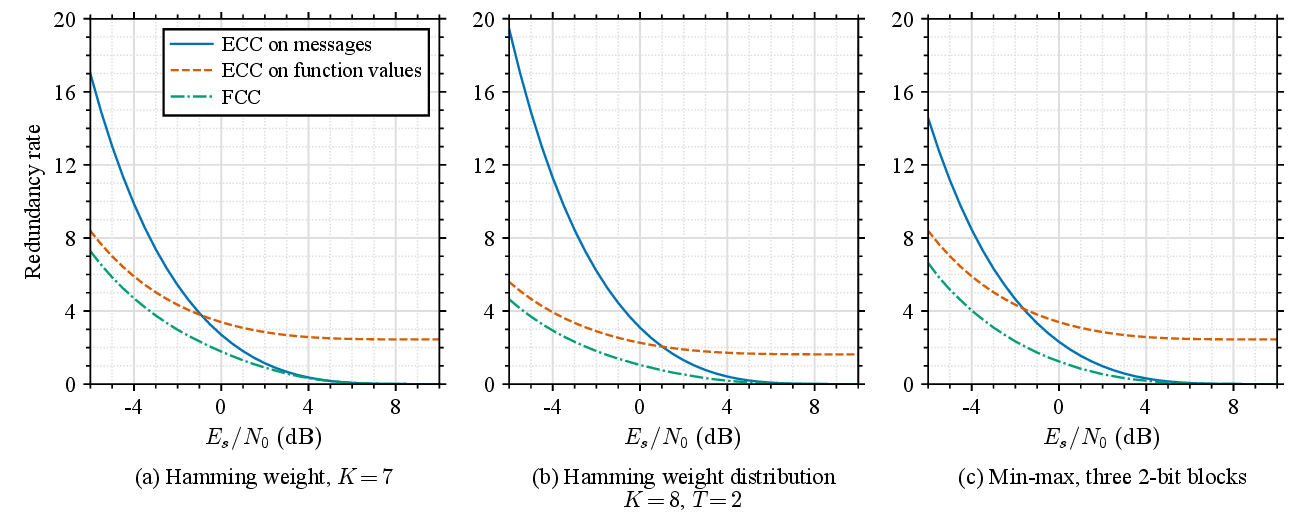}  \caption{Asymptotic redundancy rates over BI-AWGN channels versus SNR: (a) Hamming weight, $K=7$; (b) Hamming weight distribution, $K=8$, $T=2$; (c) min--max indices of three $2$-bit sub-blocks.}
  \label{Fig_Redundancy_Rate}
\end{figure*}

When $U = (U^{(1)}, \ldots, U^{(K)}) \in \{0,1\}^K$ is uniform and both the systematic and redundancy transmissions occur over identical BMS channels $W$ with capacity $C_p = I(W)$, we have $H(U \mid Y_U) = K [1 - I(W)]$ and the benchmark rates specialize to
\begin{equation*}
  R_{\mathrm{msg}}^\star = \frac{K[1-I(W)]}{I(W)}, \qquad
  R_{\mathrm{fun}}^\star = \frac{H(S)}{I(W)} \leq \frac{q}{I(W)}, \qquad
  R_{\mathrm{FCC}}^\star = \frac{H(S\mid Y_U)}{I(W)},
\end{equation*}
where $q = \lceil \log_2 |\mathcal{S}| \rceil$ denotes the length of a fixed-length binary representation of $S$, and $q / I(W)$ represents an uncompressed implementation baseline. Here SNR denotes $E_s/N_0=1/(2\sigma^2)$, where $\sigma^2$ is the noise variance per real dimension. Fig.~\ref{Fig_Redundancy_Rate} illustrates these operational limits over BI-AWGN channels across three representative target functions requiring a $3$-bit label ($q=3$), where
\begin{itemize}
\item[(a)] the Hamming weight $S=\mathrm{wt}(U)$ for uniform $U\in\{0,1\}^7$ ($|\mathcal{S}|=8$, Example~\ref{ex:hamming});
\item[(b)] the Hamming weight distribution function $S=\lfloor \mathrm{wt}(U)/T \rfloor$ for uniform $U\in\{0,1\}^8$ with $T=2$ ($|\mathcal{S}|=5$);
\item[(c)] the pair of minimum and maximum indices across three $2$-bit sub-blocks of uniform $U\in\{0,1\}^6$, with ties resolved by selecting the first minimum and the last maximum ($|\mathcal{S}|=6$).
\end{itemize}
In all three cases, the vertical gap between $R_{\mathrm{msg}}^\star$ and $R_{\mathrm{FCC}}^\star$ quantifies the function-recovery gain $H(U \mid S, Y_U) / I(W)$, whereas the gap between $R_{\mathrm{fun}}^\star$ and $R_{\mathrm{FCC}}^\star$ captures the side-information gain $I(S; Y_U) / I(W)$. In the high-SNR regime, both $R_{\mathrm{msg}}^\star$ and $R_{\mathrm{FCC}}^\star$ vanish because $Y_U$ alone resolves the target, whereas $R_{\mathrm{fun}}^\star$ approaches the non-zero limit $H(S)$ since this baseline ignores $Y_U$. The next section develops a constructive polar coding architecture that achieves $R_{\mathrm{FCC}}^\star$ with quasi-linear complexity.

\section{Function-Label Generalized Concatenated Polar Coding}
\label{sec:flgcpc}

In this section, we develop function-label generalized concatenated polar coding (FL-GCPC), a constructive coding scheme that asymptotically achieves the fundamental redundancy limit $H(S \mid Y_U)/C_p$ established in Proposition~\ref{thm:operational_redundancy_limit} for any fixed injective binary mapping on $\mathcal S$. The target block $S^N$ is decomposed into $q$ binary label planes. Each plane is compressed by an outer source-polar code that uses the systematic observation and the earlier planes as decoder side information, and the aggregate payload is protected over the redundancy channel by a single rate-matched inner channel-polar code.

We first define the component sources and their induced auxiliary channels (Section~\ref{subsec:labeling}), then specify the outer and rate-matched inner encoders for general index sets (Section~\ref{sec:length-matched}), formulate the multistage SC decoder and finite-length error decomposition (Section~\ref{subsec:outer-polar-code-decoding}), and finally establish asymptotic optimality under polarization threshold sets (Section~\ref{subsec:asymptotic}).

\subsection{Function-Label Mapping and Component Sources}
\label{subsec:labeling}

Let $q \triangleq \lceil \log_2 |\mathcal S| \rceil$ and fix an injective binary mapping $\lambda: \mathcal S \to \{0,1\}^q$ with image $\mathcal B_\lambda \triangleq \lambda(\mathcal S)$. For each target symbol $S$, denote its binary label vector by $B_1^q \triangleq \lambda(S) = (B_1, \ldots, B_q)$. Applying $\lambda$ componentwise to $S^N$ yields $q$ binary label bit-planes $B_1^N, \ldots, B_q^N \in \{0,1\}^N$, where $B_{j,t}$ is the $j$-th label bit of $S_t$. For a single symbol, $B_1^{j-1}=(B_1,\ldots,B_{j-1})$ denotes the
prefix of its label. For a block, $B_j^N=(B_{j,1},\ldots,B_{j,N})$
denotes the $j$-th bit-plane across time, and
$B_{1,t}^{j-1}=(B_{1,t},\ldots,B_{j-1,t})$ denotes the label prefix
at time $t$. The same conventions apply when the mapping $\lambda$
is shown as a superscript. Because $\lambda$ is injective, recovering all $q$ bit-planes is equivalent to recovering $S^N$, and the chain rule gives
\begin{equation}
  H(S \mid Y_U) = H(B_1^q \mid Y_U) = \sum_{j=1}^q H(B_j \mid Y_U, B_1^{j-1}).
  \label{eq:op_label_bit_planes}
\end{equation}

\emph{Component sources.} At stage $j \in [1:q]$, plane $B_j^N$ is processed with respect to the block side information $\mathsf R_j^N = (\mathsf R_{j,1}, \ldots, \mathsf R_{j,N})$, where $\mathsf R_{j,t} \triangleq (Y_{U,t}, B_{1,t}, \ldots, B_{j-1,t})$ are i.i.d.\ draws of the single-letter side information $\mathsf R_j \triangleq (Y_U, B_1^{j-1})$. We call $(B_j, \mathsf R_j)$ the $j$-th \emph{component source}. While the distribution of $Y_U^N$ is known to both terminals, its realization is observed solely by the decoder.

For $b \in \{0,1\}$ and a label prefix $b_1^{j-1} \in \{0,1\}^{j-1}$, define the set of consistent source symbols as
\begin{equation}
  \mathcal U_j(b,b_1^{j-1})
  \triangleq
  \left\{
    u\in\mathcal U:
    [\lambda(\varphi(u))]_1^{j-1}=b_1^{j-1},\,
    [\lambda(\varphi(u))]_j=b
  \right\}. \label{eq:consistent-source-symbols}
\end{equation}
For a realization $\mathsf r_j=(y_U,b_1^{j-1})$ of $\mathsf R_j$, the component posterior LLR of $B_j$ is
\begin{equation}
  L_j(\mathsf r_j)
  \triangleq
  \ln\frac{P_{B_j\mid\mathsf R_j}(0\mid\mathsf r_j)}{P_{B_j\mid\mathsf R_j}(1\mid\mathsf r_j)}
  =
  \ln\frac{\sum_{u\in\mathcal U_j(0,b_1^{j-1})}P_U(u)w_U(y_U\mid u)}{\sum_{u\in\mathcal U_j(1,b_1^{j-1})}P_U(u)w_U(y_U\mid u)}.
  \label{Eq_LLR_Outer_Code_Posterior}
\end{equation}
The identity holds $P_{R_j}$-almost surely. We use $\ln(a/0)=+\infty$ and $\ln(0/a)=-\infty$ for $a>0$. If both sums vanish at a decoded side-information value, the decoder applies the termination rule in Section~\ref{subsec:outer-polar-code-decoding}.

\emph{Auxiliary BMS channel.} To link source polarization and decoding of $(B_j, \mathsf R_j)$ to standard channel polarization, let $\widetilde X_j$ be uniform on $\{0,1\}$ and independent of $(B_j, \mathsf R_j)$, and define the auxiliary channel $\widetilde W_j$ with input $\widetilde X_j$ and output $(C_j, \mathsf R_j) \triangleq (\widetilde X_j \oplus B_j, \mathsf R_j)$. With respect to the counting measure on $\{0,1\}$ and $P_{\mathsf R_j}$, its transition density is
\begin{equation}
  \widetilde W_j((c,\mathsf r)\mid\tilde x)
  =
  P_{B_j\mid\mathsf R_j}(c\oplus\tilde x\mid\mathsf r),
  \qquad c,\tilde x\in\{0,1\}.
  \label{eq:induced-bms-channel}
\end{equation}
The channel $\widetilde W_j$ is a BMS channel under the output permutation $(c,\mathsf r)\mapsto(c\oplus1,\mathsf r)$, with symmetric capacity $I(\widetilde W_j) = 1 - H(B_j \mid \mathsf R_j)$, Bhattacharyya parameter $Z_{\rm B}(\widetilde W_j) = Z(B_j \mid \mathsf R_j)$, and LLR at output $(c,\mathsf r)$ given by
\begin{equation}
  \ln\frac{\widetilde W_j((c,\mathsf r)\mid0)}{\widetilde W_j((c,\mathsf r)\mid1)}
  =
  (-1)^c L_j(\mathsf r).
  \label{eq:outer-llr-channel}
\end{equation}

\subsection{Outer Compression and Rate-Matched Inner Coding}
\label{sec:length-matched}

\emph{Outer source-polar compression.} Let $N = 2^n$ and $G_N \triangleq F^{\otimes n}$ with $F \triangleq \left[\begin{smallmatrix} 1 & 0 \\ 1 & 1 \end{smallmatrix}\right]$, omitting the bit-reversal permutation without loss of generality. The $j$-th outer encoder computes $V_j^N = B_j^N G_N$. Let $\mathcal L_j \subseteq \{1,\dots,N\}$ denote the outer decoding set whose coordinates the receiver recovers from $\mathsf R_j^N$ and prior decisions. The complementary set $\mathcal L_j^c \triangleq \{1,\dots,N\} \setminus \mathcal L_j$ constitutes the payload coordinates and forms the compressed vector
\begin{equation}
  M_j \triangleq V_{j, \mathcal L_j^c}, \qquad |M_j| = N - |\mathcal L_j|.
  \label{eq:outer-compressed-sequence}
\end{equation}
Concatenating the outputs of all $q$ outer encoders yields the aggregate payload
\begin{equation*}
  M \triangleq (M_1, \ldots, M_q), \qquad \kappa_N \triangleq |M| = \sum_{j=1}^q |\mathcal L_j^c| = qN - \sum_{j=1}^q |\mathcal L_j|.
\end{equation*}
If $\kappa_N=0$, we set $n_p=0$, omit the inner encoder and decoder,
and define both $M$ and $\widehat{M}$ as the empty sequence.
In this case, set $\mathcal D_0=\mathcal A=\varnothing$.
The outer decoder operates as usual. The inner-code construction and inner SC decoder described below apply only when $\kappa_N\ge1$. All empty inner error sums are interpreted as zero.

\emph{Rate-matched inner polar coding.} The inner encoder maps $M \in \{0,1\}^{\kappa_N}$ to a redundancy codeword $X_p^{n_p}$ of length $n_p$ transmitted over the redundancy channel $W_p$ with capacity $C_p$. Because $\kappa_N$ and the target redundancy length $n_p$ are arbitrary integers, encoding $M$ with a conventional power-of-two polar code of length $2^{\lceil \log_2 n_p \rceil}$ would incur a non-vanishing rounding overhead. We therefore employ a rate-matched polar code via puncturing~\cite{NiuChenLin2013} or shortening~\cite{WangLiu2014}.

\begin{figure*}[t]
  \centering
  \includegraphics[width=1\textwidth]{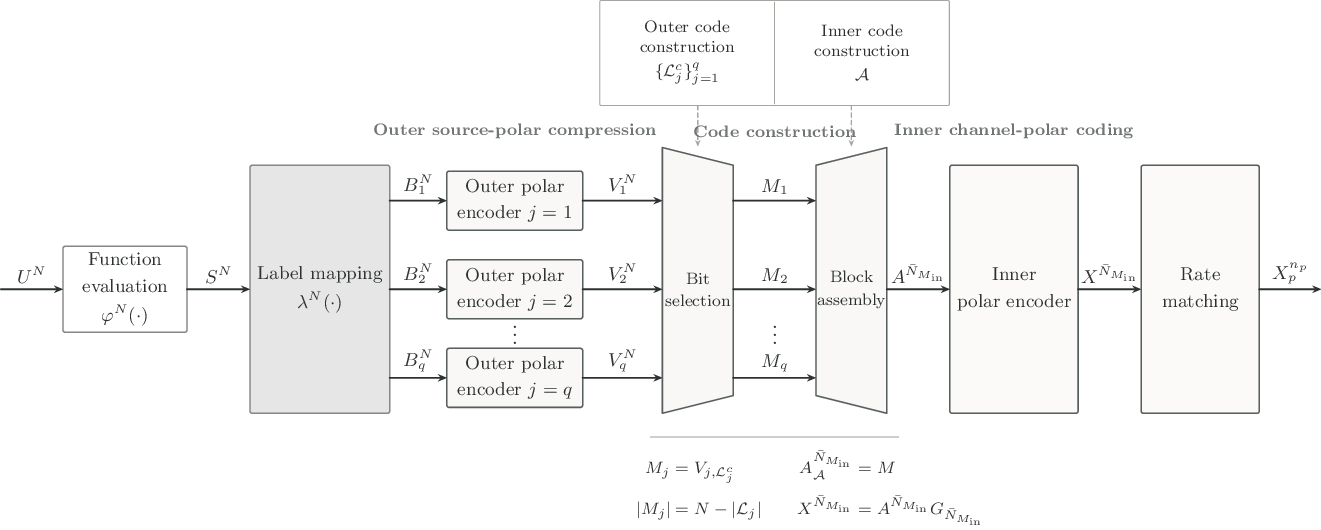}
  \caption{FL-GCPC encoding architecture. Outer source-polar codes compress the binary label planes into a payload $M$, which is protected by a single punctured or shortened inner channel-polar code of length $n_p$. The decoder side information is not shown.}
  \label{Fig_System_Model}
\end{figure*}

For a target inner blocklength $M_{\rm in} \ge 1$, let $\bar N_{M_{\rm in}} \triangleq 2^{\lceil \log_2 M_{\rm in} \rceil}$ be the mother code length and $c_{M_{\rm in}} \triangleq \bar N_{M_{\rm in}} - M_{\rm in}$ the number of removed coordinates. An input vector $A^{\bar N_{M_{\rm in}}} \in \{0,1\}^{\bar N_{M_{\rm in}}}$ is mapped to $X^{\bar N_{M_{\rm in}}} = A^{\bar N_{M_{\rm in}}} G_{\bar N_{M_{\rm in}}}$. Since $G_{\bar N_{M_{\rm in}}}$ is lower triangular with unit diagonal, $X_k$ depends only on $A_i$ with $i \ge k$, yielding two rate-matching modes as follows.
\begin{itemize}
  \item \emph{Puncturing:} Coordinates $X_1, \ldots, X_{c_{M_{\rm in}}}$ are not transmitted, and the corresponding inputs $A_1, \ldots, A_{c_{M_{\rm in}}}$ are frozen to zero. The active input index set is $\mathcal D_{M_{\rm in}} \triangleq [c_{M_{\rm in}}+1 : \bar N_{M_{\rm in}}]$.
  \item \emph{Shortening:} Inputs $A_{\bar N_{M_{\rm in}}-c_{M_{\rm in}}+1}, \ldots, A_{\bar N_{M_{\rm in}}}$ are frozen to zero, forcing $X_{\bar N_{M_{\rm in}}-c_{M_{\rm in}}+1} = \cdots = X_{\bar N_{M_{\rm in}}} = 0$, which are not transmitted. The active input index set is $\mathcal D_{M_{\rm in}} \triangleq [1 : \bar N_{M_{\rm in}}-c_{M_{\rm in}}]$.
\end{itemize}
Given $n_p \ge \kappa_N$ and an inner information set $\mathcal A \subseteq \mathcal D_{n_p}$ with $|\mathcal A| = \kappa_N$, the encoder places the bits of $M$ onto $\mathcal A$ in increasing index order, freezes all remaining inputs in $[1:\bar N_{n_p}] \setminus \mathcal A$ to zero, and transmits the $n_p$ unremoved coordinates $X_p^{n_p}$ of $A^{\bar N_{n_p}} G_{\bar N_{n_p}}$. The overall encoder is illustrated in Fig.~\ref{Fig_System_Model}.

\subsection{Concatenated Multistage SC Decoding and Error Decomposition}
\label{subsec:outer-polar-code-decoding}

The receiver recovers $S^N$ in two phases. It first decodes the rate-matched inner code to obtain $\widehat M = (\widehat M_1, \ldots, \widehat M_q)$, and then reconstructs the bit-planes $\widehat B_1^N, \ldots, \widehat B_q^N$ via multistage SC source decoding.

\emph{Inner SC decoding.} The inner decoder runs standard SC decoding over the mother transform $G_{\bar N_{n_p}}$, feeding the channel LLRs of $W_p$ on the $n_p$ transmitted coordinates, $0$ on punctured coordinates (modeled as completely noisy BMS channels), and $+\infty$ on shortened coordinates (modeled as noiseless BMS channels). Likelihood ties at information positions $i \in \mathcal A$ are resolved in favor of $0$, ensuring a deterministic decoder as required by Definition~\ref{def:probabilistic_fcc}. Let $W_{p,n_p}^{(i)}$, $i \in \mathcal D_{n_p}$, denote the resulting $i$-th synthetic BMS channel under $G_{\bar N_{n_p}}$. We write $\mathcal V(n_p)\triangleq\{a^{\bar N_{n_p}}\in\{0,1\}^{\bar N_{n_p}}:
a_{\mathcal D_{n_p}^c}=0\}$, with the complement taken within $[1:\bar N_{n_p}]$, for the input vectors allowed by the rate-matching
constraint, and let $p_i^{\mathrm{in}}(n_p)$ denote the worst-case genie-aided bit
error probability of $A_i$ given the true prefix $A^{i-1}$ over
$A^{\bar N_{n_p}}\in\mathcal V(n_p)$.


\emph{Outer multistage SC decoding.}
Given $y_U^N$ and $\widehat M=(\widehat M_1,\ldots,\widehat M_q)$, the outer decoder reconstructs the label planes in the order $j=1,\ldots,q$. At stage $j$, the decoded side information is $\widehat{\mathsf r}_j^N = (\widehat{\mathsf r}_{j,1},\ldots,\widehat{\mathsf r}_{j,N})$ with $\widehat{\mathsf r}_{j,t} \triangleq (y_{U,t},\widehat b_{1,t},\ldots,\widehat b_{j-1,t})$ (where the label prefix is empty for $j=1$).

For a prefix $v_j^{i-1}$, candidate bits $v,\tilde v\in\{0,1\}$, and suffixes $v_{j,i+1}^N,\tilde v_{j,i+1}^N\in\{0,1\}^{N-i}$, write $b_j^N=(v_j^{i-1},v,v_{j,i+1}^N)G_N$ and $\tilde b_j^N=(v_j^{i-1},\tilde v,\tilde v_{j,i+1}^N)G_N$. For $P_{\mathsf R_j^N}$-almost every $\mathsf r_j^N$ and every prefix satisfying $P_{V_j^{i-1}\mid \mathsf R_j^N}(v_j^{i-1}\mid \mathsf r_j^N)>0$, the synthetic source posterior is
\begin{equation}
  P_{V_{j,i}\mid V_j^{i-1},\mathsf R_j^N}\bigl(v\mid v_j^{i-1},{\mathsf r}_j^N\bigr)
  =
  \frac{\sum_{v_{j,i+1}^N \in \{0,1\}^{N-i}}\prod_{t=1}^N P_{B_j\mid \mathsf R_j}\bigl(b_{j,t}\mid{\mathsf r}_{j,t}\bigr)}{\sum_{\tilde v\in\{0,1\}}\sum_{\tilde v_{j,i+1}^N \in \{0,1\}^{N-i}}\prod_{t=1}^N P_{B_j\mid \mathsf R_j}\bigl(\tilde b_{j,t}\mid{\mathsf r}_{j,t}\bigr)}.
  \label{Eq_Outer_Source_SC_Posterior}
\end{equation}
Let $\widetilde W_{j,N}^{(i)}$ denote the $i$-th synthetic channel obtained by applying $G_N$ to $N$ i.i.d.\ uses of the auxiliary BMS channel $\widetilde W_j$ in~\eqref{eq:induced-bms-channel}. The following lemma, proved in Appendix~\ref{Proof_Prop_Outer_Polar_Polarization}, identifies the synthetic source bits with $\widetilde W_{j,N}^{(i)}$.

\begin{lemma}[Component sources as synthetic channels]
\label{lem:component_equivalence}
Fix $j\in[1:q]$ and $i\in[1:N]$. For $P_{\mathsf R_j^N}$-almost every $\mathsf r_j^N$ and every prefix $v_j^{i-1}$ satisfying $P_{V_j^{i-1}\mid \mathsf R_j^N}(v_j^{i-1}\mid \mathsf r_j^N)>0$,
\begin{equation}
  \ln\frac{P_{V_{j,i}\mid V_j^{i-1},\mathsf R_j^N}(0\mid v_j^{i-1},\mathsf r_j^N)}{P_{V_{j,i}\mid V_j^{i-1},\mathsf R_j^N}(1\mid v_j^{i-1},\mathsf r_j^N)}
  =
  \ln\frac{\widetilde W_{j,N}^{(i)}((0^N,\mathsf r_j^N),v_j^{i-1}\mid0)}{\widetilde W_{j,N}^{(i)}((0^N,\mathsf r_j^N),v_j^{i-1}\mid1)},
  \label{Eq_Outer_Source_SC_Channel_Recursion}
\end{equation}
which equals the output of the standard polar SC LLR recursion~\cite{arikan2009channel} for $G_N$ with prefix $v_j^{i-1}$ and initial component LLRs $L_j(\mathsf r_{j,1}), \ldots, L_j(\mathsf r_{j,N})$. Moreover, the absolute posterior LLR under the source law has the same distribution as the absolute LLR of $\widetilde W_{j,N}^{(i)}$ under uniform input; in particular, $Z(V_{j,i}\mid V_j^{i-1},\mathsf R_j^N) = Z_{\rm B}(\widetilde W_{j,N}^{(i)})$.
\end{lemma}

Fix $s_0\in\mathcal S$. At stage $j$, the outer decoder terminates and outputs the constant sequence $s_0^N$ if both mixture weights in~\eqref{Eq_LLR_Outer_Code_Posterior} vanish at some $\widehat{\mathsf r}_{j,t}$, or if the denominator in~\eqref{Eq_Outer_Source_SC_Posterior} vanishes for the decoded prefix $\widehat v_j^{i-1}$ and side information $\widehat{\mathsf r}_j^N$ at any index $i=1,\ldots,N$. The latter condition is checked using the standard SC likelihood-pair recursion. Otherwise, it processes $i=1,\ldots,N$ successively. For $i\in\mathcal L_j^c$, it sets $\widehat v_{j,i}$ to the corresponding bit of $\widehat M_j$; for $i\in\mathcal L_j$, it sets $\widehat v_{j,i}=0$ when the SC LLR in~\eqref{Eq_Outer_Source_SC_Channel_Recursion} at $(\widehat v_j^{i-1},\widehat{\mathsf r}_j^N)$ is non-negative and $\widehat v_{j,i}=1$ otherwise, with $\ln(a/0)=+\infty$ and $\ln(0/a)=-\infty$ for $a>0$. It then forms $\widehat b_j^N=\widehat v_j^NG_N$. After all $q$ stages finish without termination, the decoder outputs
\begin{equation*}
  \widehat s_t=
  \begin{cases}
    \lambda^{-1}(\widehat b_{1,t},\ldots,\widehat b_{q,t}),
    & (\widehat b_{1,t},\ldots,\widehat b_{q,t}) \in\mathcal B_\lambda,\\
    s_0,
    & \text{otherwise},
  \end{cases}
  \qquad t\in[1:N].
\end{equation*}

\emph{Error decomposition.} For $j \in [1:q]$ and $i \in [1:N]$, let $\mathcal E_{j,i}^{\mathrm{out}}(\lambda)$ denote the genie-aided error event of the maximum a posteriori (MAP) decision on $V_{j,i}$ given the true prefix $V_j^{i-1}$ and true side information $\mathsf R_j^N$, with ties resolved in favor of $0$. Its probability satisfies
\begin{equation}
  p_{j,i}^{\mathrm{out}}(\lambda)
  \triangleq
  \Pr\{\mathcal E_{j,i}^{\mathrm{out}}(\lambda)\}
  =
  \mathbb E\!\left[\min_{v\in\{0,1\}} P_{V_{j,i}\mid V_j^{i-1},\mathsf R_j^N}(v\mid V_j^{i-1},\mathsf R_j^N)\right]
  \leq
  \frac12 Z(V_{j,i}\mid V_j^{i-1},\mathsf R_j^N).
  \label{eq:bit-pos-error-bhatt}
\end{equation}

\begin{lemma}[Error decomposition]\label{lem:bms-maximal-message-sc}
For any outer decoding sets $\mathcal L_1, \ldots, \mathcal L_q \subseteq [1:N]$, any inner information set $\mathcal A \subseteq \mathcal D_{n_p}$ with $|\mathcal A| = \kappa_N$, and for every payload vector $m \in \{0,1\}^{\kappa_N}$, the inner SC decoding error probability satisfies
\begin{equation}
  \Pr_m\{\widehat M\ne m\}
  \leq
  \sum_{i\in\mathcal A} p_i^{\mathrm{in}}(n_p)
  \leq
  \sum_{i\in\mathcal A} Z_{\rm B}\bigl(W_{p,n_p}^{(i)}\bigr),
  \label{eq:inner-polar-block-error}
\end{equation}
and the overall function block error probability satisfies
\begin{equation}
  P_{\rm e}^{(N)}
  \leq
  \sum_{i\in\mathcal A} p_i^{\mathrm{in}}(n_p)
  +
  \sum_{j=1}^q \sum_{i\in\mathcal L_j} p_{j,i}^{\mathrm{out}}(\lambda)
  \leq
  \sum_{i\in\mathcal A} Z_{\rm B}\bigl(W_{p,n_p}^{(i)}\bigr)
  +
  \frac12 \sum_{j=1}^q \sum_{i\in\mathcal L_j} Z(V_{j,i}\mid V_j^{i-1},\mathsf R_j^N).\label{eq:error_decomposition}
\end{equation}
Here $\Pr_m$ denotes the channel law induced by encoding the fixed payload $m$.
\end{lemma}

\begin{proof}
For $\kappa_N=0$, \eqref{eq:inner-polar-block-error} holds trivially under the zero-payload convention of Section~\ref{sec:length-matched}. For $\kappa_N\ge1$, the coordinatewise symmetry argument in Appendix~\ref{Proof_Prop_Outer_Polar_Polarization} establishes~\eqref{eq:inner-polar-block-error} for every fixed payload realization $m\in\{0,1\}^{\kappa_N}$. Averaging over the possibly non-uniform distribution of $M$ therefore yields the same bound on $P_{\rm in}^{(N)} \triangleq \Pr\{\widehat M\ne M\}$. Next, let $\widetilde S^N$ denote the output of the outer decoder when supplied with the true payload $M$ under the same termination rule, so that $\{\widehat S^N \ne S^N\} \subseteq \{\widehat M \ne M\} \cup \{\widetilde S^N \ne S^N\}$. Under the true payload, prior to the first outer SC decision error, all decoded planes and synthetic prefixes coincide with their true realizations $\bigl((B_1^N,\ldots,B_{j-1}^N),\,V_j^{i-1}\bigr)$, whose component normalizers and prefix probabilities in~\eqref{Eq_LLR_Outer_Code_Posterior} and~\eqref{Eq_Outer_Source_SC_Posterior} are positive almost surely; hence early termination cannot precede the first decision error outside a null event. On $\{\widetilde S^N \ne S^N\}$ outside this null event, the first erroneous outer decision (ordered by plane $j$ and coordinate $i$) must occur at some $i \in \mathcal L_j$ with true side information $\mathsf R_j^N$ and true prefix $V_j^{i-1}$, which triggers $\mathcal E_{j,i}^{\mathrm{out}}(\lambda)$. A union bound and~\eqref{eq:bit-pos-error-bhatt} then yield~\eqref{eq:error_decomposition}.
\end{proof}

Lemma~\ref{lem:bms-maximal-message-sc} holds at any finite blocklength without assuming independence between inner and outer errors; Section~\ref{sec:finite-length-mapping} minimizes an estimate of the middle expression in \eqref{eq:error_decomposition}.

\subsection{Asymptotic Optimality and Reliability}
\label{subsec:asymptotic}

To establish asymptotic optimality as $N = 2^n \to \infty$, we specialize $\mathcal L_j$ and $\mathcal A$ to polarization threshold sets. For $0 < \beta_{\rm s} < 1/2$ and $\delta_N \triangleq 2^{-N^{\beta_{\rm s}}}$, define the high- and low-entropy outer sets
\begin{align}
  \mathcal H_j &\triangleq \left\{ i \in [1:N] : Z(V_{j,i} \mid V_j^{i-1}, \mathsf R_j^N) \geq 1 - \delta_N \right\}, \label{Eq_Outer_High_Entropy_Set} \\
  \mathcal L_j &\triangleq \left\{ i \in [1:N] : Z(V_{j,i} \mid V_j^{i-1}, \mathsf R_j^N) \leq \delta_N \right\}. \label{Eq_Outer_Low_Entropy_Set}
\end{align}

\begin{proposition}[Conditional source polarization]
\label{Prop_Outer_Polar_Polarization}
For every $j \in [1:q]$ and $0 < \beta_{\rm s} < 1/2$,
\begin{equation*}
  \lim_{N \to \infty} \frac{|\mathcal H_j|}{N} = H(B_j \mid Y_U, B_1^{j-1}), \qquad
  \lim_{N \to \infty} \frac{|\mathcal L_j|}{N} = 1 - H(B_j \mid Y_U, B_1^{j-1}).
\end{equation*}
\end{proposition}
\begin{proof}
By Lemma~\ref{lem:component_equivalence}, $Z(V_{j,i} \mid V_j^{i-1}, \mathsf R_j^N) = Z_{\rm B}(\widetilde W_{j,N}^{(i)})$ for the BMS channel $\widetilde W_j$ with capacity $I(\widetilde W_j) = 1 - H(B_j \mid \mathsf R_j)$. The limit for $|\mathcal L_j|/N$ follows from~\cite{arikan2009rate}, and the limit for $|\mathcal H_j|/N$ follows by applying the same rate-of-polarization theorem to the expected posterior reliability (see Appendix~\ref{Proof_Prop_Outer_Polar_Polarization}).
\end{proof}
For the rate-matched inner code of length $M_{\rm in}$, fix $0 < \beta_{\rm c} < 1/2$ and define the reliable index set
\begin{equation}
  \mathcal G_{M_{\rm in}}
  \triangleq
  \left\{
    i \in \mathcal D_{M_{\rm in}} :
    Z_{\rm B}\bigl(W_{p,M_{\rm in}}^{(i)}\bigr) \le 2^{-M_{\rm in}^{\beta_{\rm c}}}
  \right\},
  \qquad g(M_{\rm in}) \triangleq |\mathcal G_{M_{\rm in}}|.
  \label{eq:good_set_rm}
\end{equation}
For the zero-payload case, set $\mathcal G_0 \triangleq \varnothing$ and $g(0) \triangleq 0$. By~\cite[Th.~1]{ShuvalTal2024}, applied with the uniform input distribution, for
which $1-H(X_p\mid Y_p)=C_p$, both rate-matching schemes satisfy
\begin{equation}
  \lim_{M_{\rm in} \to \infty} \frac{g(M_{\rm in})}{M_{\rm in}} = C_p.
  \label{eq:shuval_tal}
\end{equation}
Given $\kappa_N \ge 1$ and a fixed $0 < \alpha < 1$, we select the inner blocklength
\begin{equation}
  n_p(N) \triangleq \min\left\{ M_{\rm in} \ge \lceil N^\alpha \rceil : g(M_{\rm in}) \ge \kappa_N \right\},\label{eq:multiblock-redundancy-length}
\end{equation}
with $n_p(N) = 0$ if $\kappa_N = 0$, and choose any information set $\mathcal A \subseteq \mathcal G_{n_p(N)}$ of size $|\mathcal A| = \kappa_N$.

\begin{theorem}[Asymptotic optimality of FL-GCPC]
\label{Thm_FL_GCPC_Error}
Under the assumptions of Proposition~\ref{thm:operational_redundancy_limit}, fix an injective mapping $\lambda:\mathcal S \to \mathcal B_\lambda \subseteq \{0,1\}^q$ with $q$ independent of $N$, and fix $0 < \beta_{\rm s}, \beta_{\rm c} < 1/2$ and $0 < \alpha < 1$. For $N = 2^n$, let the outer sets $\mathcal L_j$ be given by~\eqref{Eq_Outer_Low_Entropy_Set} and let the inner code be the punctured or shortened polar code of length $n_p(N)$ in~\eqref{eq:multiblock-redundancy-length} with $\mathcal A \subseteq \mathcal G_{n_p(N)}$. When $\kappa_N=0$, the inner stage follows the zero-payload convention of Section~\ref{sec:length-matched}. Then
\begin{equation}
  \lim_{N\to\infty} \frac{n_p(N)}{N} = \frac{H(S\mid Y_U)}{C_p},
  \label{eq:flgcpc-rate-limit}
\end{equation}
and the function block error probability satisfies
\begin{equation}
  P_{\rm e}^{(N)}
  \leq
  \kappa_N 2^{-n_p(N)^{\beta_{\rm c}}}
  +
  \frac12 \sum_{j=1}^q |\mathcal L_j| 2^{-N^{\beta_{\rm s}}}
  \longrightarrow 0.
  \label{eq:flgcpc-total-error}
\end{equation}
In particular, $P_{\rm e}^{(N)} = O(2^{-N^\gamma})$ for every $\gamma < \min\{\beta_{\rm s}, \alpha\beta_{\rm c}\}$ (and every $\gamma < \min\{\beta_{\rm s}, \beta_{\rm c}\}$ when $H(S \mid Y_U) > 0$), so every decay exponent $\gamma < 1/2$ is achievable. The encoding and SC decoding complexity is $O(qN\log N + N|\mathcal U| + qN|\mathcal S|)$.
\end{theorem}

\begin{proof}
By Proposition~\ref{Prop_Outer_Polar_Polarization} and~\eqref{eq:op_label_bit_planes}, the normalized payload length satisfies
\begin{equation}
  \frac{\kappa_N}{N} = \sum_{j=1}^q \left(1 - \frac{|\mathcal L_j|}{N}\right) \longrightarrow \sum_{j=1}^q H(B_j \mid Y_U, B_1^{j-1}) = H(S \mid Y_U).
  \label{eq:outer-payload-limit}
\end{equation}
For any $\epsilon \in (0, C_p)$, \eqref{eq:shuval_tal} implies $g(M_{\rm in}) \ge (C_p - \epsilon)M_{\rm in}$ for all $M_{\rm in} \ge M_\epsilon$. For $N$ large enough that $\lceil N^\alpha \rceil \ge M_\epsilon$, $M^\ast \triangleq \max\{\lceil N^\alpha \rceil, \lceil \kappa_N / (C_p - \epsilon) \rceil\}$ satisfies $g(M^\ast) \ge \kappa_N$, so $n_p(N) \le M^\ast$. Since $N^\alpha / N \to 0$, \eqref{eq:outer-payload-limit} gives
\begin{equation}
  \limsup_{N\to\infty} \frac{n_p(N)}{N} \le \frac{H(S \mid Y_U)}{C_p - \epsilon},
  \label{eq:rate-squeeze}
\end{equation}
and letting $\epsilon \to 0$ yields the upper bound in~\eqref{eq:flgcpc-rate-limit}. Substituting~\eqref{Eq_Outer_Low_Entropy_Set} and~\eqref{eq:good_set_rm} into Lemma~\ref{lem:bms-maximal-message-sc} directly gives~\eqref{eq:flgcpc-total-error}, which vanishes since $\kappa_N, |\mathcal L_j| \le qN$ and $n_p(N) \ge N^\alpha$ whenever $\kappa_N \ge 1$. In particular, $n_p(N)\ge n_p^\star(N,1/2)$ for all sufficiently large $N=2^n$, since the constructed code then has block error probability at most $1/2$. The matching converse $\liminf_{N\to\infty} n_p(N)/N \ge H(S \mid Y_U)/C_p$ then follows from Proposition~\ref{thm:operational_redundancy_limit}. Whenever $\kappa_N \ge 1$, we have $n_p(N) \ge N^\alpha$, whereas when $\kappa_N = 0$ the inner error term vanishes; together with $n_p(N) = \Theta(N)$ when $H(S \mid Y_U) > 0$, choosing $\beta_{\rm s}, \beta_{\rm c} \in (\gamma, 1/2)$ and $\alpha \in (\gamma/\beta_{\rm c}, 1)$ yields $P_{\rm e}^{(N)} = O(2^{-N^\gamma})$. Finally, the $q$ outer transforms and SC decoders take $O(qN\log N)$ operations, the inner code (when $\kappa_N \ge 1$, with mother length $\bar N_{n_p(N)} < 2n_p(N) = O(N)$) takes $O(N\log N)$ operations, and evaluating~\eqref{eq:posterior} for each source symbol takes $O(N|\mathcal{U}|)$ operations, after which each component LLR in~(14) follows by summing the posterior over the target values consistent with the label prefix, for a total of $O(qN|\mathcal{S}|)$ operations.
\end{proof}

\section{Blackwell-Measure Evaluation of Outer Synthetic-Bit Error Probabilities}\label{sec:error-outer-codes}

Lemma~\ref{lem:bms-maximal-message-sc} bounds the end-to-end block error rate (BLER) of FL-GCPC by a sum of inner and outer genie-aided bit error probabilities, with the outer terms $p_{j,i}^{\mathrm{out}}(\lambda)$ given in~\eqref{eq:bit-pos-error-bhatt}. In the finite-blocklength design of Section~\ref{sec:finite-length-mapping}, selecting the outer decoding sets, the payload allocation, and the label mapping requires comparing these probabilities across many orders of magnitude and candidate mappings.

Evaluating $p_{j,i}^{\mathrm{out}}(\lambda)$ at finite blocklengths poses fundamental analytical challenges. Because the systematic observations enter the outer decoder through nonlinear likelihood mixtures (Section~\ref{subsec:residual}), the induced component LLR distributions are generally non-Gaussian and multimodal. Standard polar code construction tools have limitations in this regime. The Bhattacharyya parameter recursion compresses each distribution into a single scalar bound that becomes too loose for coordinate ranking over multiple stages, whereas the Gaussian approximation~\cite{trifonov2012efficient} fails to capture the multimodal mixture structure. While Blackwell measures provide an exact distributional framework for BMS channel polarization~\cite{goela2020blackwell}, existing studies consider standard channels with given discrete or analytically tractable initial laws. In probabilistic FCCs over continuous channels, by contrast, each label bit-plane induces a prefix-conditioned mixture posterior whose initial Blackwell measure has no closed form, with decoding errors governed by low-reliability observations concentrated near the decision boundaries between function regions.

To address these challenges, we develop a reliability-domain Blackwell-measure framework for the outer polar codes. We first formulate the exact Blackwell-measure polarization recursion for the component sources (Section~\ref{subsec:ivb-blackwell-label-bits}). For continuous-output systematic channels, we then construct a boundary-aware importance sampling and randomized quasi-Monte Carlo (RQMC) approximation that resolves the decision-boundary region of the initial measures (Section~\ref{subsec:mapping-awgn-finite-atom}), followed by a Gauss--Christoffel moment-reduction recursion that tracks the polarized measures with controlled complexity (Section~\ref{subsec:ivd-finite-atom-polarization}).

\subsection{Blackwell Measures and the Exact Recursion}
\label{subsec:ivb-blackwell-label-bits}

For each realization $\mathsf r_j=(y_U,b_1^{j-1})$ of $\mathsf R_j=(Y_U,B_1^{j-1})$, the posterior reliability is defined by
\begin{equation}
 D_j(\mathsf r_j)
 \triangleq
 \left|
 P_{B_j\mid\mathsf R_j}(0\mid\mathsf r_j)
 -
 P_{B_j\mid\mathsf R_j}(1\mid\mathsf r_j)
 \right|
 =
 \left|
 \tanh\left(\frac{L_j(\mathsf r_j)}{2}\right)
 \right|
 \in[0,1],
 \label{eq:ivb-blackwell-reliability}
\end{equation}
where $L_j(\mathsf r_j)$ is the component LLR in~\eqref{Eq_LLR_Outer_Code_Posterior}. Since the two posterior probabilities sum to one, the conditional MAP error probability is
\begin{equation}
 \min_{b\in\{0,1\}}
 P_{B_j\mid\mathsf R_j}(b\mid\mathsf r_j)
 =
 \frac{1-D_j(\mathsf r_j)}{2}.
 \label{eq:ivb-local-map-error}
\end{equation}
Thus $D_j(\mathsf r_j)=0$ corresponds to an uninformative posterior and $D_j(\mathsf r_j)=1$ to a deterministic one. By~\eqref{eq:outer-llr-channel}, the LLR of the auxiliary channel $\widetilde W_j$ in~\eqref{eq:induced-bms-channel} at output $(c,\mathsf r_j)$ equals $\pm L_j(\mathsf r_j)$, so $D_j(\mathsf r_j)$ is also the reliability of that output.

The reliability-domain Blackwell measure $\nu_j$ is the distribution of $D_j(\mathsf R_j)$, that is, the pushforward of $P_{\mathsf R_j}$ under $\mathsf r_j\mapsto D_j(\mathsf r_j)$:
\begin{equation}
 \nu_j
 \triangleq
 \sum_{b_1^{j-1}\in\{0,1\}^{j-1}}
 \int_{\mathcal Y_U}
 \Delta_{D_j(y_U,b_1^{j-1})}
 P_{\mathsf R_j}
 \bigl(\mathrm d y_U,b_1^{j-1}\bigr),
\label{eq:ivb-blackwell-measure}
\end{equation}
where $\Delta_d$ denotes the Dirac measure at $d\in[0,1]$. Averaging~\eqref{eq:ivb-local-map-error} over $\mathsf R_j$ gives
\begin{equation}
 \Pr\!\left\{
 \widehat B_j^{\mathrm{MAP}}(\mathsf R_j)\ne B_j
 \right\}
 =
 \frac{1-\mathbb E[D_j(\mathsf R_j)]}{2}
 =
 \int_{[0,1]}
 \frac{1-\delta}{2}\,
 \nu_j(\mathrm d\delta)
 \triangleq
 \operatorname{err}(\nu_j).
\label{eq:ivb-blackwell-pe}
\end{equation}
For any probability measure $\mu$ on $[0,1]$, we define $\operatorname{err}(\mu)\triangleq\int_{[0,1]}(1-\delta)\,\mu(\mathrm d\delta)/2$.

\emph{Polar transforms in the reliability domain.} A BMS channel is a mixture of binary symmetric channels (BSCs) whose index is revealed at the output, and its Blackwell measure is the mixing distribution of the reliabilities~\cite{goela2020blackwell}. An atom with reliability $d\in[0,1]$ thus represents a BSC with crossover probability $\eta=(1-d)/2$. Consider two discrete probability measures
\begin{equation}
 \mu=\sum_{\ell=1}^{n_\mu}w_\ell\Delta_{d_\ell},
 \qquad
 \mu'=\sum_{\ell=1}^{n_{\mu'}}w'_\ell\Delta_{d'_\ell},
 \qquad
 w_\ell,w'_\ell>0,
 \quad d_\ell,d'_\ell\in[0,1],
 \quad \sum_{\ell}w_\ell=\sum_{\ell}w'_\ell=1,
 \label{eq:ivd-generic-finite-measure}
\end{equation}
which represent two independent channels. A pair of component reliabilities $(d_1,d_2)$ is drawn with probability equal to the product of the corresponding weights.

In the minus transform, the two channel outputs combine through a modulo-two sum. Conditioned on $(d_1,d_2)$, the synthesized channel is a BSC with crossover probability $\eta^-=\eta_1(1-\eta_2)+(1-\eta_1)\eta_2$, so
\begin{equation}
 d^- = 1 - 2\eta^- = (1-2\eta_1)(1-2\eta_2) = d_1 d_2.
 \label{eq:ivd-minus-derivation}
\end{equation}
In the plus transform, the first synthetic bit is known, and the decoder obtains two independent observations of the second bit with reliabilities $d_1$ and $d_2$. The observations agree in sign with probability $p_{\mathrm s}=(1-\eta_1)(1-\eta_2)+\eta_1\eta_2=(1+d_1d_2)/2$, in which case the combined reliability is $d_{\mathrm s}=(d_1+d_2)/(1+d_1d_2)$. They disagree with probability $p_{\mathrm d}=\eta_1(1-\eta_2)+(1-\eta_1)\eta_2=(1-d_1d_2)/2$, in which case the combined reliability is $d_{\mathrm d}=|d_1-d_2|/(1-d_1d_2)$; the term $p_{\mathrm d}\Delta_{d_{\mathrm d}}$ is set to zero when $d_1d_2=1$. Accordingly, we define
\begin{align}
 \mu\boxtimes\mu'
 &\triangleq\sum_{\ell_1=1}^{n_\mu}\sum_{\ell_2=1}^{n_{\mu'}}
 w_{\ell_1}w'_{\ell_2}\,\Delta_{d_{\ell_1}d'_{\ell_2}},
 \label{eq:ivd-minus-measure}\\
 \mu\circledast\mu'
 &\triangleq\sum_{\ell_1=1}^{n_\mu}\sum_{\ell_2=1}^{n_{\mu'}}
 w_{\ell_1}w'_{\ell_2}
 \left(p_{\mathrm s}\Delta_{d_{\mathrm s}}
       +p_{\mathrm d}\Delta_{d_{\mathrm d}}\right),
 \label{eq:ivd-plus-measure}
\end{align}
where $p_{\mathrm s},d_{\mathrm s},p_{\mathrm d},d_{\mathrm d}$ are evaluated at $(d_1,d_2)=(d_{\ell_1},d'_{\ell_2})$, and we write $\mu^-\triangleq\mu\boxtimes\mu$ and $\mu^+\triangleq\mu\circledast\mu$. For general probability measures on $[0,1]$, the sums in~\eqref{eq:ivd-minus-measure} and~\eqref{eq:ivd-plus-measure} are replaced by integrals with respect to the product measure $\mu\otimes\mu'$. The outer codes involve only identical measures; the binary form is used for the rate-matched inner code in Section~\ref{sec:finite-length-mapping}, whose punctured and shortened coordinates carry the measures $\Delta_0$ and $\Delta_1$, respectively.

\begin{proposition}[Exact Blackwell recursion]\label{prop:ivb-exact-recursion}
Let $\nu_{j,1}^{(1)}\triangleq\nu_j$ and, for $N'\in\{1,2,4,\dots,N/2\}$ and $i\in[1:N']$,
\begin{equation}
 \nu_{j,2N'}^{(2i-1)}\triangleq\bigl(\nu_{j,N'}^{(i)}\bigr)^-,
 \qquad
 \nu_{j,2N'}^{(2i)}\triangleq\bigl(\nu_{j,N'}^{(i)}\bigr)^+.
 \label{eq:ivb-exact-recursion}
\end{equation}
Then, for every $j\in[1:q]$ and $i\in[1:N]$, $\nu_{j,N}^{(i)}$ is the distribution of $|\tanh(L_j^{(i)}/2)|$, where $L_j^{(i)}$ is the posterior LLR of $V_{j,i}$ given $(V_j^{i-1},\mathsf R_j^N)$. In particular,
\begin{equation}
 p_{j,i}^{\mathrm{out}}(\lambda)=\operatorname{err}\bigl(\nu_{j,N}^{(i)}\bigr).
 \label{eq:ivb-exact-position-error}
\end{equation}
\end{proposition}

\begin{proof}
By Lemma~\ref{lem:component_equivalence}, $|L_j^{(i)}|$ has the same distribution as the absolute LLR of $\widetilde W_{j,N}^{(i)}$ under uniform input, and $\nu_j$ is the Blackwell measure of $\widetilde W_j$. The Blackwell measures of the synthetic channels of a BMS channel obey~\eqref{eq:ivb-exact-recursion}~\cite{goela2020blackwell}; omitting the bit-reversal permutation only permutes the codeword coordinates and does not change the synthetic channels. Finally,~\eqref{eq:ivb-blackwell-pe} identifies $\operatorname{err}(\cdot)$ with the MAP error probability, which equals $p_{j,i}^{\mathrm{out}}(\lambda)$ by~\eqref{eq:bit-pos-error-bhatt}.
\end{proof}

\emph{Two approximations.} When the systematic channel has a finite output alphabet $\mathcal Y_U$, the initial measure is the finite sum
\begin{equation}
 \nu_j
 =
 \sum_{b_1^{j-1}\in\{0,1\}^{j-1}}
 \sum_{y_U\in\mathcal Y_U}
 P_{\mathsf R_j}(y_U,b_1^{j-1})
 \Delta_{D_j(y_U,b_1^{j-1})},
 \label{eq:ivb-discrete-initial-measure}
\end{equation}
but the number of atoms grows quadratically at every step of~\eqref{eq:ivb-exact-recursion}. When $\mathcal Y_U$ is continuous, the initial measure itself has no closed form. Two approximations are therefore needed. First, the initial measure is replaced by a finite-atom measure
\begin{equation}
 \widehat\nu_j
 =
 \sum_{\ell=1}^{n_{j,\mathrm a}^{\mathrm{init}}}
 w_{j,\ell}\Delta_{d_{j,\ell}},
 \qquad
 d_{j,\ell}\in[0,1],
 \qquad
 w_{j,\ell}\ge0,
 \qquad
 \sum_{\ell=1}^{n_{j,\mathrm a}^{\mathrm{init}}}
 w_{j,\ell}=1,
 \label{eq:ivb-finite-initial-measure}
\end{equation}
where $n_{j,\mathrm a}^{\mathrm{init}}$ denotes the number of atoms, with error functional
\begin{equation}
 \operatorname{err}(\widehat\nu_j)
 =
 \sum_{\ell=1}^{n_{j,\mathrm a}^{\mathrm{init}}}
 w_{j,\ell}\frac{1-d_{j,\ell}}{2}.
 \label{eq:ivb-finite-initial-error}
\end{equation}
Section~\ref{subsec:mapping-awgn-finite-atom} constructs $\widehat\nu_j$ for the BI-AWGN systematic channel. Second, the support growth of the recursion is controlled by a moment-preserving reduction (Section~\ref{subsec:ivd-finite-atom-polarization}).

\subsection{Boundary-Aware Initial Measures for Continuous Outputs}
\label{subsec:mapping-awgn-finite-atom}

We now consider the BI-AWGN systematic channel. Let $x(u)\in\{-1,+1\}^K$ denote the binary phase-shift keying (BPSK) vector transmitted for source symbol $u\in\mathcal U$. The systematic observation is
\begin{equation}
 Y_U=x(U)+Z,
 \qquad
 Z\sim\mathcal N(0,\sigma^2I_K),
 \label{eq:ivc-awgn-channel}
\end{equation}
where $\sigma^2$ is the noise variance per real channel use. Let $\phi_{\sigma^2I_K}(z)\triangleq(2\pi\sigma^2)^{-K/2}\exp(-\lVert z\rVert^2/(2\sigma^2))$ denote the noise density.


Fix a label plane $j$ and define the set of reachable prefixes
\begin{equation*}
  \mathcal B_{j-1}^{\mathrm{reach}}
  \triangleq
  \left\{
    b_1^{j-1}\in\{0,1\}^{j-1}:
    P_{B_1^{j-1}}(b_1^{j-1})>0
  \right\},
\end{equation*}
which contains only the empty prefix for $j=1$. Zero-probability prefixes outside $\mathcal B_{j-1}^{\mathrm{reach}}$ carry zero mass in $\nu_j$ and are omitted. For $b_1^{j-1}\in\mathcal B_{j-1}^{\mathrm{reach}}$ and $\mathsf r_j=(y_U,b_1^{j-1})$, the two mixture weights in~\eqref{Eq_LLR_Outer_Code_Posterior} become the joint-density contributions
\begin{equation}
 \Gamma_j(b,\mathsf r_j)
 \triangleq
 \sum_{u\in\mathcal U_j(b,b_1^{j-1})}
 P_U(u)
 \phi_{\sigma^2I_K}\bigl(y_U-x(u)\bigr),
 \qquad b\in\{0,1\},
 \label{eq:ivc-label-evidence}
\end{equation}
so that the joint density with respect to the product of the Lebesgue and counting measures is $p_{\mathsf R_j}(y_U,b_1^{j-1})=\Gamma_j(0,\mathsf r_j)+\Gamma_j(1,\mathsf r_j)$, and
\begin{equation}
 L_j(y_U,b_1^{j-1})
 =
 \ln
 \frac{
 \Gamma_j\bigl(0,(y_U,b_1^{j-1})\bigr)
 }{
 \Gamma_j\bigl(1,(y_U,b_1^{j-1})\bigr)
 }.
 \label{eq:ivc-auxiliary-evidence}
\end{equation}
For each reachable prefix with two branches with positive prior probability $\mathcal U_j(0,b_1^{j-1})$ and $\mathcal U_j(1,b_1^{j-1})$, the component LLR is the log-ratio of two Gaussian mixtures and induces a continuous reliability distribution; if one branch is empty, $B_j$ is deterministic ($D_j(y_U,b_1^{j-1})=1$), contributing a point mass at $1$ without a decision boundary.

\emph{Why direct sampling fails.} By~\eqref{eq:ivb-blackwell-pe}, the error functional weights each reliability $\delta$ by $(1-\delta)/2$, which is largest at $\delta=0$, that is, on the decision boundary
\begin{equation}
 L_j(y_U,b_1^{j-1})=0.
 \label{eq:ivc-decision-boundary}
\end{equation}
Sampling directly from the output density $p_{Y_U}$ places most nodes near the constellation points $x(u)$, where $D_j\approx1$, and very few near~\eqref{eq:ivc-decision-boundary}. At moderate and high SNR, this produces large relative errors in the estimated error probability.

\emph{Boundary-aware proposal.} We therefore sample from a proposal density with additional Gaussian components near the boundary. For label plane $j$, let $\mathcal Y_j^\star\triangleq \{y_1^\star,\ldots,y_{n_{\mathrm b}}^\star\} \subset\mathbb R^K$ be a finite set of anchor points selected across all reachable prefixes with two branches with positive prior probability, with each anchor lying on or near the corresponding decision boundary~\eqref{eq:ivc-decision-boundary}. For a boundary fraction $\theta_{\mathrm b}\in[0,1)$ and variance $\sigma_{\mathrm b}^2>0$, the proposal density is
\begin{equation}
 p_{\mathrm{prop}}(y_U)
 =
 (1-\theta_{\mathrm b})p_{Y_U}(y_U)
 +
 \frac{\theta_{\mathrm b}}{n_{\mathrm b}}
 \sum_{h=1}^{n_{\mathrm b}}
 \phi_{\sigma_{\mathrm b}^2I_K}(y_U-y_h^\star),
 \label{eq:ivc-boundary-proposal}
\end{equation}
where $p_{Y_U}(y_U)=\sum_{u\in\mathcal U}P_U(u)\phi_{\sigma^2I_K}(y_U-x(u))$. If $n_{\mathrm b}=0$, we set $\theta_{\mathrm b}=0$ and $p_{\mathrm{prop}}=p_{Y_U}$. Since $p_{\mathsf R_j}(y_U,b_1^{j-1})\le p_{Y_U}(y_U)$, the importance ratio is uniformly bounded:
\begin{equation}
 0
 \le
 \frac{
 p_{\mathsf R_j}(y_U,b_1^{j-1})
 }{
 p_{\mathrm{prop}}(y_U)
 }
 \le
 \frac{1}{1-\theta_{\mathrm b}},
 \qquad
 \theta_{\mathrm b}<1.
 \label{eq:ivc-importance-ratio-bound}
\end{equation}
This bound guarantees absolute continuity and numerical stability. The proposal is a Gaussian mixture with component index set
\begin{equation}
 \mathcal C_j
 \triangleq
 \begin{cases}
 \bigl(\{0\}\times\mathcal U\bigr)
 \cup
 \bigl(\{1\}\times[1:n_{\mathrm b}]\bigr),
 & n_{\mathrm b}\ge1,\\
 \{0\}\times\mathcal U,
 & n_{\mathrm b}=0,
 \end{cases}
 \label{eq:ivc-proposal-index-set}
\end{equation}
where the mixture weight, mean vector, and covariance matrix of component $r\in\mathcal C_j$ are
\begin{equation}
 (\pi_r,\mu_r,\Sigma_r)
 =
 \begin{cases}
 \bigl(
 (1-\theta_{\mathrm b})P_U(u),
 x(u),
 \sigma^2I_K
 \bigr),
 & r=(0,u),\\[1mm]
 \bigl(
 \theta_{\mathrm b}/n_{\mathrm b},
 y_h^\star,
 \sigma_{\mathrm b}^2I_K
 \bigr),
 & r=(1,h),\quad n_{\mathrm b}\ge1,
 \end{cases}
 \label{eq:ivc-proposal-components}
\end{equation}
so that
\begin{equation}
 p_{\mathrm{prop}}(y_U)
 =
 \sum_{r\in\mathcal C_j}
 \pi_r\phi_{\Sigma_r}(y_U-\mu_r).
 \label{eq:ivc-proposal-mixture}
\end{equation}
The initial measure~\eqref{eq:ivb-blackwell-measure} can then be written as
\begin{equation}
 \nu_j
 =
 \sum_{b_1^{j-1}\in\mathcal B_{j-1}^{\mathrm{reach}}}
 \sum_{r\in\mathcal C_j}
 \pi_r
 \int_{\mathbb R^K}
 \frac{
 p_{\mathsf R_j}(y_U,b_1^{j-1})
 }{
 p_{\mathrm{prop}}(y_U)
 }
 \Delta_{D_j(y_U,b_1^{j-1})}
 \phi_{\Sigma_r}(y_U-\mu_r)
 \,\mathrm d y_U.
\label{eq:ivc-proposal-blackwell-measure}
\end{equation}

\emph{RQMC quadrature.} We evaluate the integrals in~\eqref{eq:ivc-proposal-blackwell-measure} by RQMC quadrature using randomly shifted Halton point sets~\cite{cranley1976randomization}. For each component $r\in\mathcal C_j$, we generate $n_{\mathrm{rep}}$ independently randomized sets of $n_{\mathrm{qmc}}$ low-discrepancy points $\{v_{r,\rho,t}\}_{t=1}^{n_{\mathrm{qmc}}}\subset(0,1)^K$, $\rho\in[1:n_{\mathrm{rep}}]$, and map them to the observation space via
\begin{equation}
 y_{r,\rho,t}
 \triangleq
 \mu_r+\Sigma_r^{1/2}\Phi^{-1}(v_{r,\rho,t}),
 \qquad
 t\in[1:n_{\mathrm{qmc}}],
 \label{eq:ivc-rqmc-node}
\end{equation}
where $\Phi^{-1}$ is the componentwise inverse standard normal cumulative distribution function (CDF). Each node yields, for every reachable prefix $b_1^{j-1}\in\mathcal B_{j-1}^{\mathrm{reach}}$, the reliability atom and unnormalized mass
\begin{align}
 d_{j,r,\rho,t,b_1^{j-1}}^{\mathrm{RQMC}}
 &\triangleq
 D_j(y_{r,\rho,t},b_1^{j-1}),
 \label{eq:ivc-rqmc-reliability-atom}
 \\
 \widetilde w_{j,r,\rho,t,b_1^{j-1}}^{\mathrm{RQMC}}
 &\triangleq
 \frac{\pi_r}{n_{\mathrm{rep}}n_{\mathrm{qmc}}}
 \frac{
 p_{\mathsf R_j}(y_{r,\rho,t},b_1^{j-1})
 }{
 p_{\mathrm{prop}}(y_{r,\rho,t})
 },
 \label{eq:ivc-rqmc-atom-weight}
\end{align}
which define the raw measure
\begin{equation}
 \widetilde\nu_j^{\mathrm{RQMC}}
 \triangleq
 \sum_{b_1^{j-1}\in\mathcal B_{j-1}^{\mathrm{reach}}}
 \sum_{r\in\mathcal C_j}
 \sum_{\rho=1}^{n_{\mathrm{rep}}}
 \sum_{t=1}^{n_{\mathrm{qmc}}}
 \widetilde w_{j,r,\rho,t,b_1^{j-1}}^{\mathrm{RQMC}}
 \Delta_{d_{j,r,\rho,t,b_1^{j-1}}^{\mathrm{RQMC}}}.
 \label{eq:ivc-raw-rqmc-measure}
\end{equation}
Normalization yields the probability measure $\nu_j^{\mathrm{RQMC}}\triangleq\widetilde\nu_j^{\mathrm{RQMC}}/\widetilde\nu_j^{\mathrm{RQMC}}([0,1])$, which is a finite-atom measure of the form~\eqref{eq:ivb-finite-initial-measure}.

\emph{Cost.} For a given anchor set, the quadrature uses $|\mathcal C_j|n_{\mathrm{rep}}n_{\mathrm{qmc}}$ nodes with $|\mathcal C_j|=|\mathcal U|+n_{\mathrm b}$. At each node $y_{r,\rho,t}$, evaluating the $|\mathcal U|$ source Gaussian densities and $n_{\mathrm b}$ boundary Gaussian densities in $p_{\mathrm{prop}}(y_{r,\rho,t})$ takes $O(K|\mathcal C_j|)$ operations, while accumulating $\Gamma_j$ across the partition $\{\mathcal U_j(b,b_1^{j-1})\}$ takes $O(|\mathcal U|)$ additions, for a total of $O\bigl(K|\mathcal C_j|^2 n_{\mathrm{rep}}n_{\mathrm{qmc}}\bigr)$ operations. When the proposal is shared across candidate mappings in Section~\ref{sec:finite-length-mapping}, the nodes, source likelihoods, and $p_{\mathrm{prop}}(y_{r,\rho,t})$ are precomputed once, and each additional mapping requires only $O\bigl(|\mathcal C_j|n_{\mathrm{rep}}n_{\mathrm{qmc}}|\mathcal U|\bigr)$ operations per plane to update~\eqref{eq:ivc-rqmc-reliability-atom}--\eqref{eq:ivc-rqmc-atom-weight}.

\begin{figure*}[t]
  \centering
  \includegraphics[scale=0.8]{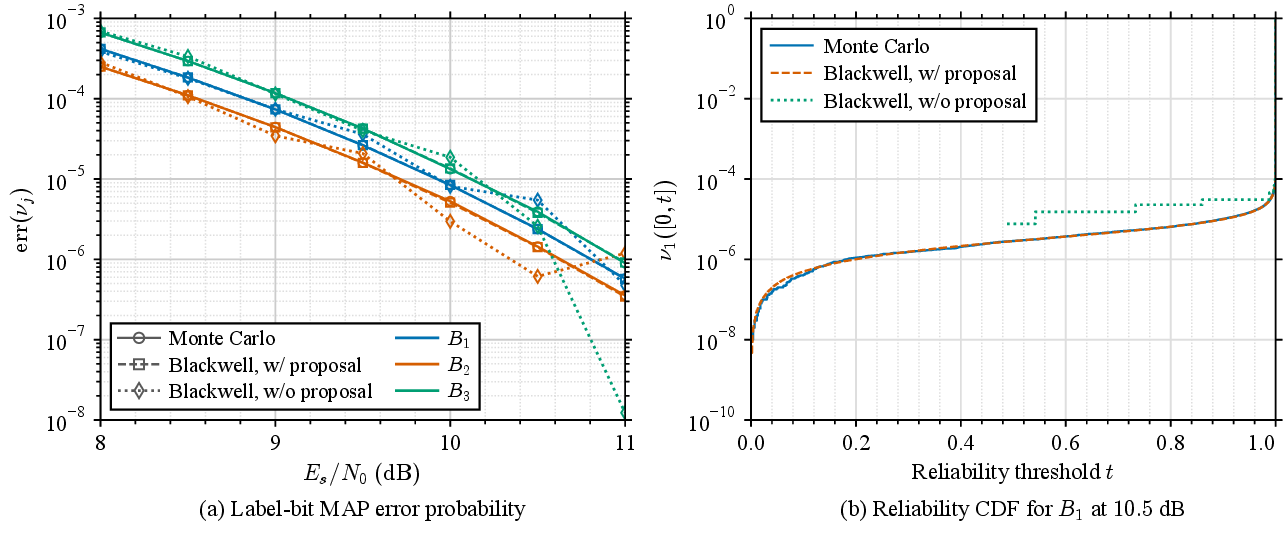}
  \caption{Initial Blackwell-measure approximation for the Hamming weight of seven equiprobable bits with the natural binary mapping over the BI-AWGN systematic channel. (a) Label-bit MAP error probabilities. (b) Reliability CDF for $B_1$ at $10.5$ dB. The finite-atom approximations with (w/) and without (w/o) boundary proposal components are compared with Monte Carlo estimates.}
  \label{Fig_Label_Bit_Measure}
\end{figure*}

Fig.~\ref{Fig_Label_Bit_Measure} illustrates the accuracy of this approximation for the Hamming weight of seven equiprobable bits with the natural binary mapping, using $n_{\mathrm{qmc}}=256$, $n_{\mathrm{rep}}=4$, $\theta_{\mathrm b}=0.5$, and $\sigma_{\mathrm b}^2=\sigma^2$. In Fig.~\ref{Fig_Label_Bit_Measure}(a), the approximation with boundary components tracks the Monte Carlo reference across the entire SNR range, whereas the approximation without boundary components deviates substantially at high SNR. Fig.~\ref{Fig_Label_Bit_Measure}(b) displays the CDF $\nu_1([0,t])$ at $10.5$ dB. The boundary components resolve the small probability mass near $t=0$, which direct sampling misses. Because atoms near zero reliability carry the largest weight in the error functional, resolving this region is essential.

\subsection{Finite-Atom Recursion with Moment Reduction}
\label{subsec:ivd-finite-atom-polarization}

Starting from a finite-atom initial measure, the transforms~\eqref{eq:ivd-minus-measure} and~\eqref{eq:ivd-plus-measure} produce up to $n_\mu^2$ and $2n_\mu^2$ atoms, respectively, so the exact recursion~\eqref{eq:ivb-exact-recursion} quickly becomes intractable. To prevent this growth, we apply Gauss--Christoffel reduction. Let $\mathsf{GC}_{n_{\mathrm a}}(\mu)$ denote the reduction of $\mu$ to at most $n_{\mathrm a}$ atoms on $[0,1]$. When $\mu$ has more than $n_{\mathrm a}$ support points, the reduction matches the first $2n_{\mathrm a}$ algebraic moments:
\begin{equation}
 \int_{[0,1]}\delta^k\,
 \mathsf{GC}_{n_{\mathrm a}}(\mu)(\mathrm d\delta)
 =\int_{[0,1]}\delta^k\,\mu(\mathrm d\delta),
 \qquad k\in[0:2n_{\mathrm a}-1].
 \label{eq:ivd-gc-moment-preservation}
\end{equation}
Preservation of the first moment ($k=1$) ensures that the reduction preserves the local MAP error:
\begin{equation}
 \operatorname{err}(\mathsf{GC}_{n_{\mathrm a}}(\mu))
 =
 \operatorname{err}(\mu).
 \label{eq:ivd-initial-error-preservation}
\end{equation}
Moreover, since $\int\delta^k\,\mu^-(\mathrm d\delta)=\bigl(\int\delta^k\,\mu(\mathrm d\delta)\bigr)^2$ by~\eqref{eq:ivd-minus-derivation}, the moments matched by the reduction are propagated exactly through minus transforms; the reduction error enters only through plus transforms.

Let $\widehat\nu_{j,N'}^{(i)}$ denote the approximate Blackwell measure at coordinate $i$ and transform length $N'$. With $\widehat\nu_{j,1}^{(1)}=\mathsf{GC}_{n_{\mathrm a}}(\nu_j^{\mathrm{RQMC}})$, the recursion is
\begin{align}
 \widehat\nu_{j,2N'}^{(2i-1)}
 &=\mathsf{GC}_{n_{\mathrm a}}\!\left(
   (\widehat\nu_{j,N'}^{(i)})^-\right),
 \nonumber\\
 \widehat\nu_{j,2N'}^{(2i)}
 &=\mathsf{GC}_{n_{\mathrm a}}\!\left(
   (\widehat\nu_{j,N'}^{(i)})^+\right),
 \label{eq:ivd-compressed-blackwell-recursion}
\end{align}
for $N'\in\{1,2,4,\dots,N/2\}$ and $i\in[1:N']$. By Proposition~\ref{prop:ivb-exact-recursion}, the estimate of the outer error probability at coordinate $(j,i)$ is
\begin{equation}
 \widehat p_{j,i}^{\mathrm{out}}(\lambda)
 \triangleq\operatorname{err}(\widehat\nu_{j,N}^{(i)})
 =\int_{[0,1]}\frac{1-\delta}{2}\,
   \widehat\nu_{j,N}^{(i)}(\mathrm d\delta).
 \label{eq:ivd-blackwell-position-error}
\end{equation}
Each plane requires $2N-2$ transforms, each of which forms at most $2n_{\mathrm a}^2$ atoms followed by one reduction. The stage-$j$ measures depend on the mapping only through the adjacent partitions $(\Pi_{j-1},\Pi_j)$ (Theorem~\ref{prop:representation-partition}(i) in Section~\ref{sec:finite-length-mapping}),
so one recursion per stage and per distinct pair $(\Pi_{j-1},\Pi_j)$ suffices.

Although the reduction preserves the linear functional $\operatorname{err}(\cdot)$ at each node, it does not guarantee channel degradation or upgrading. Under the plus transform, the error probability of a pair satisfies
\begin{equation}
 p_{\mathrm s}\frac{1-d_{\mathrm s}}{2}
 +p_{\mathrm d}\frac{1-d_{\mathrm d}}{2}
 =
 \frac{1-\max\{d_1,d_2\}}{2},
 \label{eq:ivd-plus-pair-error}
\end{equation}
which is nonlinear in $(d_1,d_2)$. Its expectation depends on properties of the measure that are not fully determined by the preserved moments. Therefore, $\widehat p_{j,i}^{\mathrm{out}}(\lambda)$ is a numerical estimate rather than a rigorous one-sided bound. Rigorous bounds can be obtained as follows.

\begin{remark}[Certified two-sided Blackwell bounds]
\label{rem:ivd-one-sided-blackwell}
Rigorous two-sided bounds on the synthetic coordinate error probabilities can be obtained by replacing Gauss--Christoffel reduction with two one-sided recursions, one based on channel-degrading and one on channel-upgrading quantization over a partition of the reliability interval $[0,1]$. Within each subinterval $[a_k,b_k]$, the degrading operator collapses the constituent atoms to their conditional mean reliability, while the upgrading operator splits each component $(w,d)$ between the endpoints via the mean-preserving spread $w\Delta_d\mapsto w\frac{b_k-d}{b_k-a_k}\Delta_{a_k}+w\frac{d-a_k}{b_k-a_k}\Delta_{b_k}$.

These channel relations follow from explicit output postprocessing. Let $W_d$ denote the BSC with crossover probability $(1-d)/2$; its transition law is affine in $d$. The degrading operation discards the within-bin component index while retaining the bin index, yielding exactly the BSC at the conditional mean reliability. For each original component, the endpoint mixture reproduces $W_d$ when the endpoint index is hidden. Revealing this additional index therefore gives an upgraded channel, since discarding it recovers the original component. Components with the same endpoint reliability can then be merged without loss of information about the input.

Both operations preserve the local error functional. Write $\mu_1\succeq\mu_2$ if the BMS channel represented by $\mu_2$ can be obtained from that represented by $\mu_1$ through output postprocessing independent of the input. Because Ar{\i}kan's polar transforms preserve this degradation order, recursive propagation from certified enclosures $\widehat\nu_{j,1}^{(1),\uparrow}\succeq\nu_j\succeq\widehat\nu_{j,1}^{(1),\downarrow}$ guarantees the two-sided bounds $\operatorname{err}(\widehat\nu_{j,N}^{(i),\uparrow})\le p_{j,i}^{\mathrm{out}}(\lambda)\le\operatorname{err}(\widehat\nu_{j,N}^{(i),\downarrow})$, which parallels the Tal--Vardy construction~\cite{tal2013construct} in the reliability domain. When initialized from the normalized RQMC measure $\nu_j^{\mathrm{RQMC}}$, these bounds apply to the exact polarization of that numerical measure and do not certify the initial quadrature discrepancy relative to $\nu_j$.
\end{remark}

\begin{figure*}[t]
  \centering
  \includegraphics[scale=0.8]{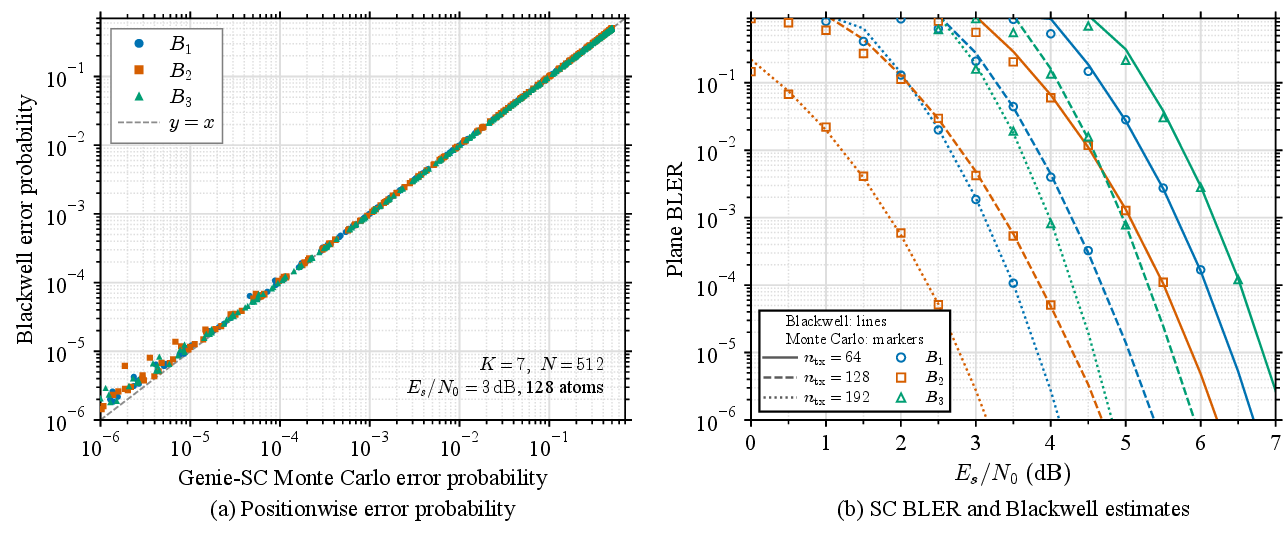}
  \caption{Blackwell estimates and Monte Carlo results for the Hamming weight of seven equiprobable bits with the natural binary mapping and $N=512$ over the BI-AWGN systematic channel. (a) Synthetic-position error probabilities at $3$ dB. (b) Per-plane SC BLERs for $n_{\mathrm{tx}}\in\{64,128,192\}$.}
  \label{Fig_Hamming_Polar_Comparison}
\end{figure*}

\emph{Validation.} Fig.~\ref{Fig_Hamming_Polar_Comparison} illustrates the synthetic coordinate error profiles and per-plane SC BLERs for the Hamming weight of seven equiprobable bits with blocklength $N=512$. In Fig.~\ref{Fig_Hamming_Polar_Comparison}(a), the Blackwell estimates $\widehat p_{j,i}^{\mathrm{out}}(\lambda)$ are compared against genie-aided Monte Carlo simulations over $10^8$ blocks at $E_s/N_0=3$~dB across all three label planes. The initial measures were generated with $n_{\mathrm{qmc}}=1024$, $n_{\mathrm{rep}}=8$, $\theta_{\mathrm b}=0.5$, and $\sigma_{\mathrm b}^2=\sigma^2$. The Gauss--Christoffel reduction maintained an atom budget $n_{\mathrm a}=128$. The Blackwell estimates track the empirical error rates across several orders of magnitude. Discrepancies appear only below $10^{-5}$, where both the finite atom budget and the sample size of the Monte Carlo simulation reach their resolution limits.

Fig.~\ref{Fig_Hamming_Polar_Comparison}(b) assesses the BLER when the outer decoding sets $\mathcal L_j$ are constructed from the Blackwell reliability ordering. For target payload dimensions $n_{\mathrm{tx}} = N-|\mathcal L_j| \in \{64,128,192\}$, the $n_{\mathrm{tx}}$ coordinates with the largest estimated error probabilities form the payload set, and the remaining coordinates constitute $\mathcal L_j$. The analytical curves in Fig.~\ref{Fig_Hamming_Polar_Comparison}(b) reflect refined leaf measures computed with $n_{\mathrm{qmc}}=2048$ and $n_{\mathrm{rep}}=16$ under the same boundary-proposal parameters. The Gauss--Christoffel reduction maintained an atom budget of $n_{\mathrm a} = 512$ for $E_s/N_0 \le 2.5$~dB and $n_{\mathrm a} = 1024$ at higher SNR values.

The per-plane union bound estimates
\begin{equation*}
 \widehat P_{j,\mathrm{UB}}^{\mathrm{BW}}
 \triangleq
 \min\left\{1,
 \sum_{i\in\mathcal L_j}\widehat p_{j,i}^{\mathrm{out}}(\lambda)
 \right\}
\end{equation*}
demonstrate close agreement with empirical SC BLERs across the entire waterfall regime. These numerical results confirm that the finite-atom Blackwell recursion provides an accurate surrogate metric for the joint code design in Section~\ref{sec:finite-length-mapping}.

\section{Finite-Length Design of FL-GCPC}
\label{sec:finite-length-mapping}

This section addresses the finite-length design of the FL-GCPC scheme for a prescribed outer blocklength, label dimension, and channel statistics. For practical length adaptation, we use a single polar inner code with a prescribed puncturing or shortening mode. The complete configuration requires the joint selection of the label mapping, the aggregate payload length, and, when not prescribed, the redundancy length. We decouple the procedure into two stages. First, for each candidate payload length, we minimize the outer union sum over admissible mappings and outer decoding sets. Second, we combine this outer error estimate with the rate-matched inner error cost to construct an end-to-end surrogate metric. This metric enables both error minimization at a fixed redundancy length and redundancy minimization for a target reliability threshold.


\subsection{Mapping Dependence and Outer-Code Cost}
\label{subsec:mapping-criterion}

By Lemma~\ref{lem:bms-maximal-message-sc}, the outer contribution to the end-to-end error bound depends on the label mapping and the outer decoding sets, and is independent of the inner code. This subsection characterizes the mapping dependence of the genie-aided error spectrum and develops an outer union-sum criterion for selecting the outer decoding sets and label mapping for each candidate payload length. The resulting outer cost profile is computed once and reused across all inner-code configurations.

\emph{Partition chains.} Let $\Lambda_q$ denote the set of all injective mappings from $\mathcal S$ to $\{0,1\}^q$. When the mapping dependence is made explicit, we attach the superscript $\lambda$ to the quantities of Section~\ref{sec:flgcpc}: the label vector and stage-$j$ side information are
\begin{equation}
 B_1^{q,\lambda}\triangleq
 (B_1^\lambda,\ldots,B_q^\lambda)=\lambda(S),
 \qquad
 \mathsf R_j^\lambda\triangleq(Y_U,B_1^{j-1,\lambda}),
 \label{eq:finite-mapping-dependent-labels}
\end{equation}
and $\mathsf R_j^{N,\lambda}$, $V_j^{N,\lambda}=B_j^{N,\lambda}G_N$, and $p_{j,i}^{\mathrm{out}}(\lambda)$ in~\eqref{eq:bit-pos-error-bhatt} denote the corresponding block quantities. For each prefix $a_1^j\in\{0,1\}^j$, define
\begin{align*}
 \mathcal Q_j^\lambda(a_1^j)
 &\triangleq\{s\in\mathcal S \mid [\lambda(s)]_1^j=a_1^j\},
 \qquad\mathcal Q_0^\lambda(\varnothing)=\mathcal S,\\
 \Pi_j^\lambda
 &\triangleq\{\mathcal Q_j^\lambda(a_1^j) \mid a_1^j\in\{0,1\}^j\}
                 \setminus\{\varnothing\}.
\end{align*}
The sequence of successive partitions
\begin{equation}
 \boldsymbol\Pi^\lambda\triangleq
 (\Pi_0^\lambda,\Pi_1^\lambda,\ldots,\Pi_q^\lambda)
 \label{eq:finite-partition-chain}
\end{equation}
is the \emph{partition chain} induced by $\lambda$. Each partition $\Pi_j^\lambda$ refines $\Pi_{j-1}^\lambda$ by splitting every cell of $\Pi_{j-1}^\lambda$ into at most two child cells. The chain records the hierarchical clustering of target values at each stage, regardless of which child cell is assigned the bit $0$ or $1$. A prefix $a_1^j$ is called reachable under $\lambda$ if $P_{B_1^{j,\lambda}}(a_1^j)>0$.

At stage $j$, the prefix in $\mathsf R_j^\lambda$ identifies the parent cell in $\Pi_{j-1}^\lambda$, and $B_j^\lambda$ specifies the child cell containing $S$. By~\eqref{Eq_LLR_Outer_Code_Posterior}, the component source $(B_j^\lambda,\mathsf R_j^\lambda)$ is governed by how the posterior mass of each parent cell in $\Pi_{j-1}^\lambda$ is split between its two children. Swapping the binary labels of the two children flips $B_j^\lambda$ by a deterministic function of the prefix, leaving the synthetic posterior reliability invariant. The following theorem formalizes this invariance and establishes the minimality of the partition-chain representation.

\begin{theorem}[Partition-chain characterization]
\label{prop:representation-partition}
Let $\nu_{j,N}^{(i),\lambda}$ denote the reliability-domain Blackwell
measure in Proposition~\ref{prop:ivb-exact-recursion} associated with the mapping $\lambda$.
\begin{enumerate}
\item[(i)] If $\Pi_{j-1}^{\lambda}=\Pi_{j-1}^{\lambda'}$ and
$\Pi_j^{\lambda}=\Pi_j^{\lambda'}$, then $\nu_{j,N}^{(i),\lambda}=\nu_{j,N}^{(i),\lambda'}, i\in[1:N],$ for every polar blocklength $N$. Consequently,
\begin{equation*}
p_{j,i}^{\mathrm{out}}(\lambda)
=p_{j,i}^{\mathrm{out}}(\lambda'),
    \quad i\in[1:N].
\end{equation*}
In particular, if $\Pi^{\lambda}=\Pi^{\lambda'}$, these identities
hold for every $j\in[1:q]$.
\item[(ii)] If $\Pi_{j-1}^\lambda=\Pi_{j-1}^{\lambda'}$ but $\Pi_j^\lambda\neq\Pi_j^{\lambda'}$, then there exist a full-support target distribution $P_S$ and a systematic channel for which $p_{j,1}^{\mathrm{out}}(\lambda)\neq p_{j,1}^{\mathrm{out}}(\lambda')$ at every polar blocklength $N=2^n$, $n\ge 0$.
\end{enumerate}
\end{theorem}

The proof is given in Appendix~\ref{app:proof-representation-partition}. Whereas the fundamental limits $P_{\rm e}^\star(N,n_p)$ and $n_p^\star(N,\epsilon)$ in Section~\ref{sec:model} are invariant to $\lambda$, the genie-aided synthetic-bit error spectrum $\{p_{j,i}^{\mathrm{out}}(\lambda)\}$ may depend on the mapping. Theorem~\ref{prop:representation-partition}(i) shows that the stage-$j$ spectrum $\{p_{j,i}^{\mathrm{out}}(\lambda)\}_{i\in[1:N]}$ depends on $\lambda$ only through the adjacent partitions $(\Pi_{j-1}^\lambda,\Pi_j^\lambda)$, that is, through the way each cell of $\Pi_{j-1}^\lambda$ is split into its children. It depends neither on the partitions at other depths nor on which child is assigned the bit~$0$. Consequently, the complete spectrum, and hence the exact outer union-sum cost in~\eqref{eq:finite-outer-union-sum}, depends on $\lambda$ solely through the partition chain $\boldsymbol\Pi^\lambda$. Under the chain-level numerical evaluation specified below, the estimated outer cost in~\eqref{eq:joint-outer-error-term} is likewise identical for all mappings inducing the same partition chain.

When $|\mathcal S|=2^q$, each chain corresponds to $2^{2^q-1}$ mappings (one binary label assignment at each of the $2^q-1$ internal tree nodes), reducing the search space from $(2^q)!$ mappings to $(2^q)!/2^{2^q-1}$ distinct chains; for Example~\ref{ex:hamming} ($|\mathcal S|=8$), this reduces $40320$ mappings to $315$ chains. Moreover, a stage-$j$ spectrum is shared by all chains with the same pair $(\Pi_{j-1},\Pi_j)$. For Example~\ref{ex:hamming}, the $3\times315=945$ stage spectra of the $315$ chains comprise only $35+315+105=455$ distinct ones. The first stage depends only on the $35$ root splits, the second on the $315$ pairs $(\Pi_1,\Pi_2)$, and the third only on the $105$ partitions of $\mathcal S$ into pairs, since $\Pi_3$ consists of singletons.

Conversely, Theorem~\ref{prop:representation-partition}(ii) shows that, given the parent partition $\Pi_{j-1}$, the stage-$j$ split cannot be coarsened. Mappings that split a common parent partition differently are separated by suitable source and channel laws at every polar blocklength, including the blocklength used in the design. Hence no equivalence relation coarser than the partition chain preserves the indexed genie-aided error spectrum universally across source and channel laws, even at a fixed blocklength $N$.

\emph{Outer-code cost.} Let $\mathfrak L=(\mathcal L_1,\ldots,\mathcal L_q)$ denote the ordered collection of outer decoding sets. At finite blocklengths, these sets are selected subject to
\begin{equation}
 \mathcal L_j\subseteq\{1,\dots,N\},\qquad
 \sum_{j=1}^q|\mathcal L_j^c|=\kappa_N,
 \label{eq:finite-payload-constraint}
\end{equation}
without the asymptotic threshold condition in~\eqref{Eq_Outer_Low_Entropy_Set}, and the complementary coordinates form the aggregate payload
\begin{equation}
 M^\lambda\triangleq
 (V_{1,\mathcal L_1^c}^\lambda,\ldots,V_{q,\mathcal L_q^c}^\lambda),
 \qquad |M^\lambda|=\kappa_N.
 \label{eq:finite-aggregate-payload}
\end{equation}
Let $\widetilde S^{N,\lambda}$ denote the reconstructed target block when the outer decoder is supplied with the true payload $M^\lambda$. By Lemma~\ref{lem:bms-maximal-message-sc},
\begin{equation}
 P_{\mathrm{out}}^{(N)}(\lambda,\mathfrak L)
 \triangleq\Pr\{\widetilde S^{N,\lambda}\ne S^N\}
 \leq\sum_{j=1}^q\sum_{i\in\mathcal L_j}p_{j,i}^{\mathrm{out}}(\lambda).
 \label{eq:mapping-outer-upper-bound}
\end{equation}
Let $p_{(1)}^{\mathrm{out}}(\lambda)\leq\cdots\leq p_{(qN)}^{\mathrm{out}}(\lambda)$ denote the ascending order statistics of the $qN$ probabilities $\{p_{j,i}^{\mathrm{out}}(\lambda)\}$. Because every admissible allocation in~\eqref{eq:finite-payload-constraint} contains $qN-\kappa_N$ outer decoding positions, the union bound in~\eqref{eq:mapping-outer-upper-bound} is minimized by selecting the $qN-\kappa_N$ coordinates with the smallest error probabilities
\begin{equation}
 \Psi_{\mathrm{out}}(\lambda,\kappa_N)
 \triangleq\min_{\mathfrak L\ \text{satisfying}~\eqref{eq:finite-payload-constraint}}
 \sum_{j=1}^q\sum_{i\in\mathcal L_j}p_{j,i}^{\mathrm{out}}(\lambda)
 =\sum_{t=1}^{qN-\kappa_N}p_{(t)}^{\mathrm{out}}(\lambda).
 \label{eq:finite-outer-union-sum}
\end{equation}

In the numerical design, we fix one representative mapping per partition chain, compute its Blackwell error estimates $\widehat p_{j,i}^{\mathrm{out}}(\lambda)$ in~\eqref{eq:ivd-blackwell-position-error} once per plane, and assign this spectrum to all mappings in the chain. Sorting these estimates as $\widehat p_{(1)}^{\mathrm{out}}(\lambda)\leq\cdots\leq\widehat p_{(qN)}^{\mathrm{out}}(\lambda)$ across all $qN$ coordinates yields the estimated outer cost
\begin{equation}
 \widehat\Psi_{\mathrm{out}}(\lambda,\kappa_N)
 \triangleq\sum_{t=1}^{qN-\kappa_N}\widehat p_{(t)}^{\mathrm{out}}(\lambda),
 \label{eq:joint-outer-error-term}
\end{equation}
where the $qN-\kappa_N$ minimizing coordinates form the outer decoding sets $\mathfrak L$.

\emph{Optimization over mappings.} For each candidate payload length, the minimum estimated outer cost is
\begin{equation}
 \min_{\lambda\in\Lambda_q}
       \widehat\Psi_{\mathrm{out}}(\lambda,\kappa_N)
 =\min_{\lambda\in\Lambda_q}
       \sum_{t=1}^{qN-\kappa_N}\widehat p_{(t)}^{\mathrm{out}}(\lambda),
 \qquad \kappa_N\in\{0,\dots,qN\}.
 \label{eq:mapping-outer-upper-optimum}
\end{equation}
By Theorem~\ref{prop:representation-partition}(i) and the chain-level evaluation above, this minimization requires only one representative mapping per partition chain. When a common proposal is used across chains, the same precomputed RQMC nodes and randomizations can also be reused (Section~\ref{subsec:mapping-awgn-finite-atom}). For each $\kappa_N$, the best representative mapping is recorded with ties broken by a predetermined order. The minimum cost in~\eqref{eq:mapping-outer-upper-optimum} is nonincreasing in $\kappa_N$ and vanishes at $\kappa_N=qN$.

The next subsection combines these precomputed outer cost profiles with the error cost of the rate-matched inner code, which depends on $(\kappa_N, n_p)$ and the rate-matching mode but is independent of $\lambda$.

\subsection{End-to-End Error Metric and Inner Payload Allocation}
\label{subsec:joint-union-metric}

We combine the outer cost in~\eqref{eq:joint-outer-error-term} with the inner decoding error cost to obtain a design metric for selecting the payload length $\kappa_N$. For each candidate mapping $\lambda$ and payload length $\kappa_N$, the outer decoding sets defining $M^\lambda$ are selected according to~\eqref{eq:joint-outer-error-term}.

Fix a rate-matching mode $\vartheta\in\{\mathrm{punct},\mathrm{short}\}$ and use the inner-code construction and notation of Section~\ref{sec:length-matched}. The dependence on $\vartheta$ is made explicit in the error probabilities and design costs. For $n_p\geq1$, the inner information set satisfies $\mathcal A\subseteq\mathcal D_{n_p}$ and $|\mathcal A|=\kappa_N$, where $\kappa_N\in\{1,\ldots,\min\{qN,n_p\}\}$. The case $\kappa_N=n_p=0$ is treated separately below.

\emph{Rate-matched inner channels.} Let $W_{\varnothing}(\star\mid x)=1$ and $W_{\mathrm{id}}(z\mid x)=\mathbf1\{z=x\}$ denote the completely uninformative and noiseless binary-input channels, respectively. The channel at mother-codeword position $t$ is
\begin{equation}
 W_t^{\vartheta}\triangleq
 \begin{cases}
 W_{\varnothing},&\vartheta=\mathrm{punct},\quad t\leq c_{n_p},\\
 W_{\mathrm{id}},&\vartheta=\mathrm{short},\quad t>n_p,\\
 W_p,&\text{otherwise}.
 \end{cases}
 \label{eq:finite-inner-position-channel}
\end{equation}
Let $Z_t$ denote its output, including the virtual observation at each omitted position. In shortening mode, the virtual noiseless observations are zero under the encoding constraint. The product channel and the induced synthetic channels are
\begin{align}
 Q_{n_p,\vartheta}(z^{\bar N_{n_p}}\mid a^{\bar N_{n_p}})
 &\triangleq\prod_{t=1}^{\bar N_{n_p}}
 W_t^{\vartheta}\bigl(z_t\mid[a^{\bar N_{n_p}}G_{\bar N_{n_p}}]_t\bigr),
 \label{eq:finite-inner-product-channel}\\
 W_{p,n_p}^{(i)}(z^{\bar N_{n_p}},a^{i-1}\mid a_i)
 &\triangleq2^{-(\bar N_{n_p}-1)}
 \sum_{a_{i+1}^{\bar N_{n_p}}}
 Q_{n_p,\vartheta}(z^{\bar N_{n_p}}\mid a^{\bar N_{n_p}}).
 \label{eq:finite-inner-rate-matched-channel}
\end{align}
The sum is over all binary suffixes. These likelihoods marginalize future inputs uniformly, as in standard SC decoding, and frozen values are imposed when their coordinates are visited. The virtual observations account for the known codeword coordinates in shortening mode.

\emph{Inner error bound.} For $i\in\mathcal D_{n_p}$, let $\mathcal E_i^{\mathrm{in}}(n_p;\vartheta)$ denote the genie-aided SC error event for $A_i$ under $W_{p,n_p}^{(i)}$, given the true prefix $A^{i-1}$ and with ties resolved in favor of $0$. Let $\mathcal V_\vartheta(n_p)$ denote the set $\mathcal V(n_p)$ of Section~\ref{subsec:outer-polar-code-decoding}
with the rate-matching mode made explicit. The worst-case genie-aided error
probability is
\begin{equation}
 p_i^{\mathrm{in}}(n_p;\vartheta)\triangleq
 \max_{a^{\bar N_{n_p}}\in\mathcal V_{\vartheta}(n_p)}
 \Pr\!\left\{\mathcal E_i^{\mathrm{in}}(n_p;\vartheta)
       \mid A^{\bar N_{n_p}}=a^{\bar N_{n_p}}\right\}.
 \label{eq:finite-inner-bit-error}
\end{equation}
The probability is taken over the transmitted uses of $W_p$ with the input vector fixed. The maximization includes every input allowed by any information set $\mathcal A\subseteq\mathcal D_{n_p}$, so the bound applies to arbitrary payload distributions. Let $\widehat M^\lambda$ denote the inner decoder output and set $P_{\mathrm{in}}^{(N)}\triangleq\Pr\{\widehat M^\lambda\ne M^\lambda\}$. By Lemma~\ref{lem:bms-maximal-message-sc} and~\eqref{eq:mapping-outer-upper-bound},
\begin{align}
 P_{\mathrm e}^{(N)}
 &\leq P_{\mathrm{in}}^{(N)}
       +P_{\mathrm{out}}^{(N)}(\lambda,\mathfrak L)
 \nonumber\\
 &\leq\sum_{i\in\mathcal A}p_i^{\mathrm{in}}(n_p;\vartheta)
       +\sum_{j=1}^q\sum_{i\in\mathcal L_j}p_{j,i}^{\mathrm{out}}(\lambda).
 \label{eq:joint-exact-error-bound}
\end{align}
The outer term is evaluated under the original source law, without conditioning on successful inner decoding. No independence between the inner and outer error events is required.

\emph{Exact Blackwell recursion.} For the redundancy channel $W_p$, define the output reliability and its Blackwell measure by
\begin{align}
 D_p(y_p)&\triangleq
 \frac{|W_p(y_p\mid0)-W_p(y_p\mid1)|}
      {W_p(y_p\mid0)+W_p(y_p\mid1)},
 \label{eq:joint-inner-blackwell-reliability}\\
 \nu_p&\triangleq\frac12\int_{\mathcal Y_p}
       \Delta_{D_p(y_p)}
       \bigl[W_p(\mathrm dy_p\mid0)+W_p(\mathrm dy_p\mid1)\bigr].
 \label{eq:joint-inner-blackwell-measure}
\end{align}
Here, $W_p(y_p\mid x)$ denotes a probability mass or density relative to a common reference measure. The denominator is positive almost surely under the uniform-input output law used to define $\nu_p$; the actual payload $M^\lambda$ need not be uniform.

Let $\nu_{\mathrm{in},n_p,\vartheta}^{(i)}$ denote the Blackwell measure of $W_{p,n_p}^{(i)}$. Since all channels in~\eqref{eq:finite-inner-position-channel} are BMS, the conditional probabilities of a strict decision error and a likelihood tie are invariant under changes in the transmitted input vector. For each $i\in\mathcal D_{n_p}$, the set $\mathcal V_{\vartheta}(n_p)$ contains vectors with $a_i=1$, for which every tie is an error. Hence,
\begin{equation}
 p_i^{\mathrm{in}}(n_p;\vartheta)
 =\operatorname{err}\bigl(\nu_{\mathrm{in},n_p,\vartheta}^{(i)}\bigr)
  +\frac12\nu_{\mathrm{in},n_p,\vartheta}^{(i)}(\{0\}).
 \label{eq:finite-inner-exact-blackwell-error}
\end{equation}
The additional term accounts for the half of the tie probability not included in $\operatorname{err}(\cdot)$.

The position channels are independent but need not be identically distributed. Their initial Blackwell measures, in codeword coordinate order, are
\begin{equation}
 \mu_t\triangleq
 \begin{cases}
 \Delta_0,&\vartheta=\mathrm{punct},\quad t\leq c_{n_p},\\
 \Delta_1,&\vartheta=\mathrm{short},\quad t>n_p,\\
 \nu_p,&\text{otherwise}.
 \end{cases}
 \label{eq:finite-inner-initial-measures}
\end{equation}
We propagate these measures using the binary transforms $\boxtimes$ and $\circledast$ in~\eqref{eq:ivd-minus-measure} and~\eqref{eq:ivd-plus-measure}. For a power-of-two length $m$, let $\mathcal R_m$ map the initial measures to the synthetic measures in SC input order. Set $\mathcal R_1(\mu_1)=(\mu_1)$. For $\bar N_{n_p}\geq2$ and $m\in\{1,2,4,\ldots,\bar N_{n_p}/2\}$, construct $\mathcal R_{2m}$ recursively by first computing
\begin{align*}
 (\alpha_1,\ldots,\alpha_m)
 &=\mathcal R_m(\mu_1,\mu_3,\ldots,\mu_{2m-1}),\\
 (\beta_1,\ldots,\beta_m)
 &=\mathcal R_m(\mu_2,\mu_4,\ldots,\mu_{2m}).
\end{align*}
The synthetic measures are then
\begin{align}
 [\mathcal R_{2m}(\mu_1,\ldots,\mu_{2m})]_{2i-1}
 &=\alpha_i\boxtimes\beta_i,
 \nonumber\\
 [\mathcal R_{2m}(\mu_1,\ldots,\mu_{2m})]_{2i}
 &=\alpha_i\circledast\beta_i,\qquad i\in[1:m].
 \label{eq:finite-inner-nonidentical-recursion}
\end{align}
The odd/even split of the input measures and the interleaved output order follow the convention $G_{2m}=F^{\otimes\log_2(2m)}$ without bit reversal. Thus,
\begin{equation}
 (\nu_{\mathrm{in},n_p,\vartheta}^{(1)},\ldots,
   \nu_{\mathrm{in},n_p,\vartheta}^{(\bar N_{n_p})})
 =\mathcal R_{\bar N_{n_p}}(\mu_1,\ldots,\mu_{\bar N_{n_p}}).
 \label{eq:finite-inner-exact-spectrum}
\end{equation}
For $\bar N_{n_p}=1$, the initial condition applies directly. When all initial measures equal $\nu_p$, this is the identical-channel recursion in~\eqref{eq:ivb-exact-recursion}.

\emph{Finite-atom approximation.}
For the numerical evaluation considered in this paper, we specialize to the BI-AWGN redundancy channel with the rate-matching patterns of Section~\ref{sec:length-matched}. We replace $\nu_p$ by a finite-atom approximation $\widehat{\nu}_p$ and apply an endpoint-preserving Gauss--Christoffel reduction after each transform. For a probability measure $\mu$, let $w_e=\mu(\{e\})$ for $e\in\{0,1\}$, $w_{\circ}=\mu((0,1))$, and $b=\mathbf1\{w_0>0\}+\mathbf1\{w_1>0\}$. With an atom budget $n_{\mathrm a}\geq3$, define
\begin{equation}
 \mathsf C_{n_{\mathrm a}}(\mu)
 \triangleq w_0\Delta_0+w_1\Delta_1
+w_{\circ}\mathsf{GC}_{n_{\mathrm a}-b}
\!\left(\frac{\mu|_{(0,1)}}{w_{\circ}}\right),
 \label{eq:finite-inner-endpoint-compression}
\end{equation}
where the last term is omitted if $w_{\circ}=0$. This reduction retains at most $n_{\mathrm a}$ atoms and preserves both endpoint masses and the local error functional $\operatorname{err}(\mu)$.

Let $\widehat{\mathcal R}_m$ denote the recursion~\eqref{eq:finite-inner-nonidentical-recursion} with $\mathsf C_{n_{\mathrm a}}$ applied after every binary transform. The initial measures are $\widehat\nu_p$ at transmitted positions and the exact measures $\Delta_0$ or $\Delta_1$ at omitted positions. The resulting synthetic measures $\widehat\nu_{\mathrm{in},n_p,\vartheta}^{(i)}$ give the estimates
\begin{equation}
\widehat{p}^{\mathrm{in}}_i(n_p;\vartheta)\triangleq\operatorname{err}\!\left(\widehat{\nu}^{(i)}_{\mathrm{in},n_p,\vartheta}
 \right),\qquad i\in\mathcal{D}_{n_p}.
 \label{eq:joint-inner-blackwell-bit-error}
\end{equation}

We now justify the omission of the tie term in~\eqref{eq:joint-inner-blackwell-bit-error}. For BI-AWGN at finite positive SNR, the exact reliability measure $\nu_p$ is atomless, and the measures $\Delta_0$ and $\Delta_1$ at the omitted positions are supported on the endpoints. The binary transforms in \eqref{eq:ivd-minus-measure}--\eqref{eq:ivd-plus-measure} preserve the absence of atoms in $(0,1)$. Pairs of endpoint reliabilities produce only endpoint outputs. If $d_1\in(0,1)$, then for each fixed $d_2\in[0,1]$, every interior value is attained by at most two values of $d_1\in(0,1)$ under each of the maps defining $d^-$, $d_{\mathrm s}$, and $d_{\mathrm d}$, and symmetrically in $(d_1,d_2)$. Since the interior parts of the input measures are atomless, no interior output value receives positive mass. Consequently, if the two input measures have zero masses $\zeta_1$ and $\zeta_2$, the minus and plus outputs have zero masses $\zeta_1+\zeta_2-\zeta_1\zeta_2$ and $\zeta_1\zeta_2$, respectively, so the exact recursion~\eqref{eq:finite-inner-nonidentical-recursion} preserves the total zero mass. Under prefix puncturing, this total equals $c_{n_p}$. By the lower-triangular structure of $G_{\bar N_{n_p}}$, the first $c_{n_p}$ inputs affect only punctured coordinates, so their synthetic channels are completely uninformative and carry all of this zero mass; every other synthetic channel therefore has no atom at zero. Under shortening, the total zero mass is zero. Hence the tie correction in~\eqref{eq:finite-inner-exact-blackwell-error} vanishes at every $i\in\mathcal D_{n_p}$, and $p^{\mathrm{in}}_i(n_p;\vartheta) =\operatorname{err}\bigl(\nu^{(i)}_{\mathrm{in},n_p,\vartheta}\bigr)$. The finite-atom recursion $\widehat{\mathcal R}_m$ need not preserve this total zero mass, since plus transforms can introduce additional zero mass when interior atoms with equal reliability are paired. At eligible information positions, any positive zero mass produced by the finite-atom recursion is a numerical artifact. It remains part of the approximation used to evaluate $\operatorname{err}(\cdot)$ and receives no additional tie correction.

\emph{Inner-code cost and payload allocation.} Let $\widehat p_{(1)}^{\mathrm{in}}(n_p;\vartheta)\leq\cdots\leq\widehat p_{(n_p)}^{\mathrm{in}}(n_p;\vartheta)$ denote the ascending order statistics over the active coordinates $i\in\mathcal D_{n_p}$. The minimum estimated inner union sum is
\begin{equation}
 \widehat\Psi_{\mathrm{in}}(\kappa_N,n_p;\vartheta)
 \triangleq\sum_{t=1}^{\kappa_N}
       \widehat p_{(t)}^{\mathrm{in}}(n_p;\vartheta).
 \label{eq:joint-inner-error-term}
\end{equation}
The minimizing information set $\mathcal A$ consists of the $\kappa_N$ coordinates with the smallest estimates, with ties resolved by a predetermined coordinate order. Together with the outer cost in~\eqref{eq:joint-outer-error-term}, this gives the end-to-end design metric
\begin{equation}
 \widehat\Psi(\lambda,\kappa_N,n_p;\vartheta)
 \triangleq\widehat\Psi_{\mathrm{out}}(\lambda,\kappa_N)
 +\widehat\Psi_{\mathrm{in}}(\kappa_N,n_p;\vartheta).
 \label{eq:joint-end-to-end-metric}
\end{equation}
For fixed $n_p$ and $\vartheta$, the outer cost is nonincreasing in $\kappa_N$, whereas the inner cost is nondecreasing. Their sum therefore measures the trade-off between outer compression and inner protection. As in Section~\ref{subsec:ivd-finite-atom-polarization}, finite-atom reduction yields numerical estimates rather than certified one-sided bounds. Accordingly, $\widehat\Psi$ is a design metric and may exceed one.

\subsection{Joint Design at a Fixed Redundancy Length}
\label{subsec:finite-joint-fixed-length}

Fix the rate-matching mode $\vartheta$. For a prescribed redundancy length $n_p>0$, the mother-code length and omitted positions are fixed by the construction in Section~\ref{sec:length-matched}. The design therefore optimizes only the label mapping and payload length by
\begin{equation}
 (\lambda^\star,\kappa_N^\star)
 \in\operatorname*{arg\,min}_{\substack{
        \lambda\in\Lambda_q,\\
        \kappa_N\in\{1,\dots,\min\{qN,n_p\}\}}}
       \widehat\Psi(\lambda,\kappa_N,n_p;\vartheta).
 \label{eq:finite-joint-fixed-length-optimization}
\end{equation}
The selected mapping and payload length determine the outer decoding sets through \eqref{eq:joint-outer-error-term}. Equation~\eqref{eq:joint-inner-error-term} determines the inner information set within $\mathcal D_{n_p}$.

The outer profiles in \eqref{eq:mapping-outer-upper-optimum} are independent of $n_p$ and $\vartheta$ and can be precomputed. At each prescribed length, one position-dependent inner Blackwell recursion yields the ordered eligible spectrum. Prefix sums of that spectrum give the inner costs for all feasible payload lengths. The outer and inner sorted orders then specify the complete FL-GCPC code. Let $\widehat\Psi_{\min}(n_p;\vartheta)$ denote the minimum value in \eqref{eq:finite-joint-fixed-length-optimization}. For $n_p=0$, set $\widehat\Psi_{\min}(0;\vartheta)=\min_{\lambda\in\Lambda_q}\widehat\Psi_{\mathrm{out}}(\lambda,0)$.

\subsection{Minimum Redundancy Length for a Target Error Metric}
\label{subsec:finite-joint-target-error}

For a prescribed threshold $\epsilon\in(0,1)$ and a fixed mode $\vartheta$, we seek the shortest redundancy sequence whose estimated end-to-end metric is at most $\epsilon$. Define
\begin{equation}
 \widehat n_p^{\mathrm{FL}}(N,\epsilon;\vartheta)
 \triangleq\min\left\{n_p\in\mathbb N_0:
 \widehat\Psi_{\min}(n_p;\vartheta)\leq\epsilon\right\},
 \label{eq:finite-joint-minimum-length-optimization}
\end{equation}
with the minimum of an empty feasible set defined as $+\infty$. The zero-redundancy design is feasible if and only if $\min_{\lambda\in\Lambda_q}\widehat\Psi_{\mathrm{out}}(\lambda,0)\leq\epsilon$.

The optimized metric $\widehat\Psi_{\min}(n_p;\vartheta)$ need not be monotone in $n_p$, since the omitted coordinates and mother-code length vary with $n_p$. If the zero-redundancy condition is not satisfied, an increasing-length search determines~\eqref{eq:finite-joint-minimum-length-optimization} exactly. To reduce the number of metric evaluations, bisection can be used as a heuristic on an integer interval with an infeasible lower endpoint and a feasible upper endpoint. At each midpoint, we solve~\eqref{eq:finite-joint-fixed-length-optimization} and update the corresponding endpoint according to feasibility. The search requires logarithmically many metric evaluations in the interval width and returns a feasible upper endpoint, although global minimality is not guaranteed.

Also note that the minimum in~\eqref{eq:finite-joint-minimum-length-optimization} is taken over the prescribed rate-matched family using estimated error probabilities. It therefore differs in scope from $n_p^\star(N,\epsilon)$ in Section~\ref{sec:model}, which is defined over all probabilistic FCCs using the true block error probability. In particular, $\widehat\Psi\leq\epsilon$ does not certify $P_{\mathrm e}^{(N)}\leq\epsilon$.

\section{Numerical Results}\label{sec:numerical-res}

This section evaluates the finite-length performance of FL-GCPC. We compare the Blackwell error estimates with SC simulation results and examine the choice of mapping for the design criteria in Section~\ref{sec:finite-length-mapping}. We also compare function-recovery performance with conventional ECC applied to the messages or the function values.

\subsection{Simulation Setup}
\label{subsec:numerical-setup}

Unless otherwise stated, we set the outer blocklength to $N = 512$ with $q = 3$ label bits. Both the systematic and redundancy channels are modeled as independent BI-AWGN channels operating at the same symbol SNR $E_s/N_0$.

To evaluate the generality of the proposed framework, we consider three representative target functions with alphabet sizes $8$, $5$, and $6$. The first is the Hamming-weight function $S = \mathrm{wt}(U)$, where the source $U$ is uniformly distributed over $\{0,1\}^7$. The second is the Hamming weight distribution function $S = \lfloor\mathrm{wt}(U)/2\rfloor$, with $U$ drawn uniformly from $\{0,1\}^8$. The third is the min--max function, where $U$ is uniform over $\{0,1\}^6$ and is partitioned into three $2$-bit blocks, each mapping to an integer in $\{0,1,2,3\}$. This function outputs the indices of the blocks achieving the minimum and maximum values, breaking ties by selecting the first minimum and the last maximum.

All codes are designed in accordance with the finite-length mapping and code construction procedures detailed in Sections~\ref{sec:error-outer-codes} and~\ref{sec:finite-length-mapping}. For the mapping-selection experiments, we use a finite-atom Blackwell approximation for code construction. Specifically, the initial outer Blackwell measure estimates $\nu_j^{\mathrm{RQMC}}$ are obtained by normalizing the raw measures in~\eqref{eq:ivc-raw-rqmc-measure}. We use $n_{\mathrm{qmc}} = 256$ RQMC points per Gaussian mixture component in each of $n_{\mathrm{rep}} = 4$ independent randomizations. The boundary proposal distributions use $\theta_{\mathrm b}=0.5$ and $\sigma_{\mathrm b}^2=\sigma^2$, where $\sigma^2$ denotes the channel noise variance. For each label plane of a candidate mapping, we retain at most $12$ boundary anchors in total across all reachable prefixes. Each polarization transformation is approximated via Gauss--Christoffel reduction, retaining at most $n_{\mathrm{a}} = 128$ atoms per distribution. For the inner code, the BI-AWGN Blackwell measure $\nu_p$ in~\eqref{eq:joint-inner-blackwell-measure} is discretized by $256$-point Gauss--Legendre quadrature and puncturing is used for rate matching. The inner recursion uses the endpoint-preserving reduction $\mathsf C_{n_{\mathrm a}}$ in~\eqref{eq:finite-inner-endpoint-compression}, with the same atom budget $n_{\mathrm a}=128$.

\subsection{Mapping Selection}
\label{subsec:numerical-mapping-selection}

We assign mapping indices by a fixed enumeration of balanced binary partition trees on eight function values. The left group at the root contains the smallest function value, and root splits are ordered by the integer mask of this group. For each root split, the left and right child pairings are enumerated lexicographically by their sorted subset masks, with indices assigned consecutively from zero. For a smaller function alphabet, we use the smallest full-tree index inducing the same partitions on the active values.

\begin{figure*}[t]
  \centering
  \includegraphics[width=\textwidth]{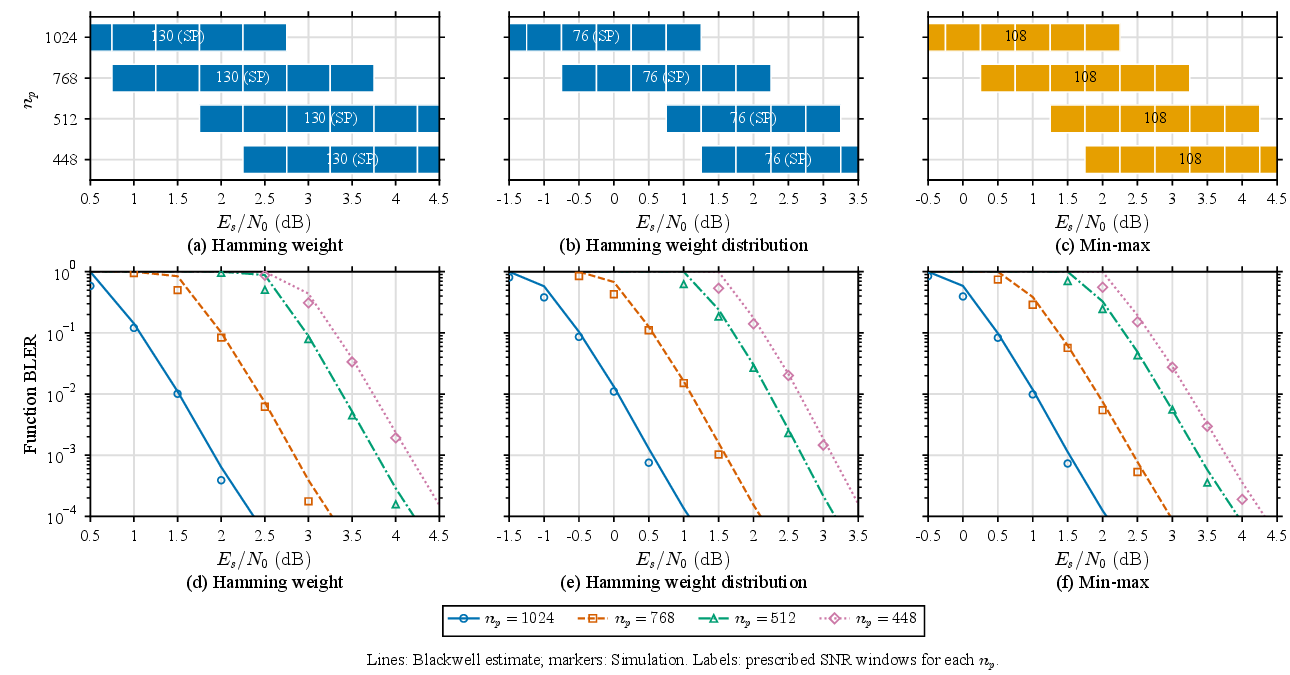}
  \caption{Mapping selection at fixed redundancy ($N=512$, $q=3$, $n_p\in\{448,512,768,1024\}$): (a)--(c) selected mapping indices; (d)--(f) Blackwell estimates (lines, capped at one) and SC simulations (markers).}
  \label{fig:fixed-red-label-bler}
\end{figure*}

Fig.~\ref{fig:fixed-red-label-bler}(a)--(c) show the mapping classes selected by~\eqref{eq:finite-joint-fixed-length-optimization} for $n_p\in\{448,512,768,1024\}$. Within the displayed SNR windows, set partitioning (SP) is selected for Hamming weight (index $130$) and Hamming weight distribution (index $76$), and mapping $108$ is selected for min--max at all four redundancy lengths. Table~\ref{tab:fixed-red-label-mappings} summarizes the representatives of all classes depicted in the fixed-redundancy and target-error evaluations, with indices assigned by the canonical enumeration described above.

Fig.~\ref{fig:fixed-red-label-bler}(d)--(f) compares the Blackwell estimates of the SC union bound with the simulated BLERs of the selected codes, where curves and markers denote analytical estimates and simulation results, respectively. The analytical curves track the empirical performance closely and capture the gains achieved through an increased redundancy budget. This close agreement confirms the suitability of the adopted numerical parameters for code construction. At lower target error probabilities, an expanded atom budget can further tighten the correspondence with empirical SC performance.

\begin{figure*}[t]
  \centering
  \includegraphics[width=\textwidth]{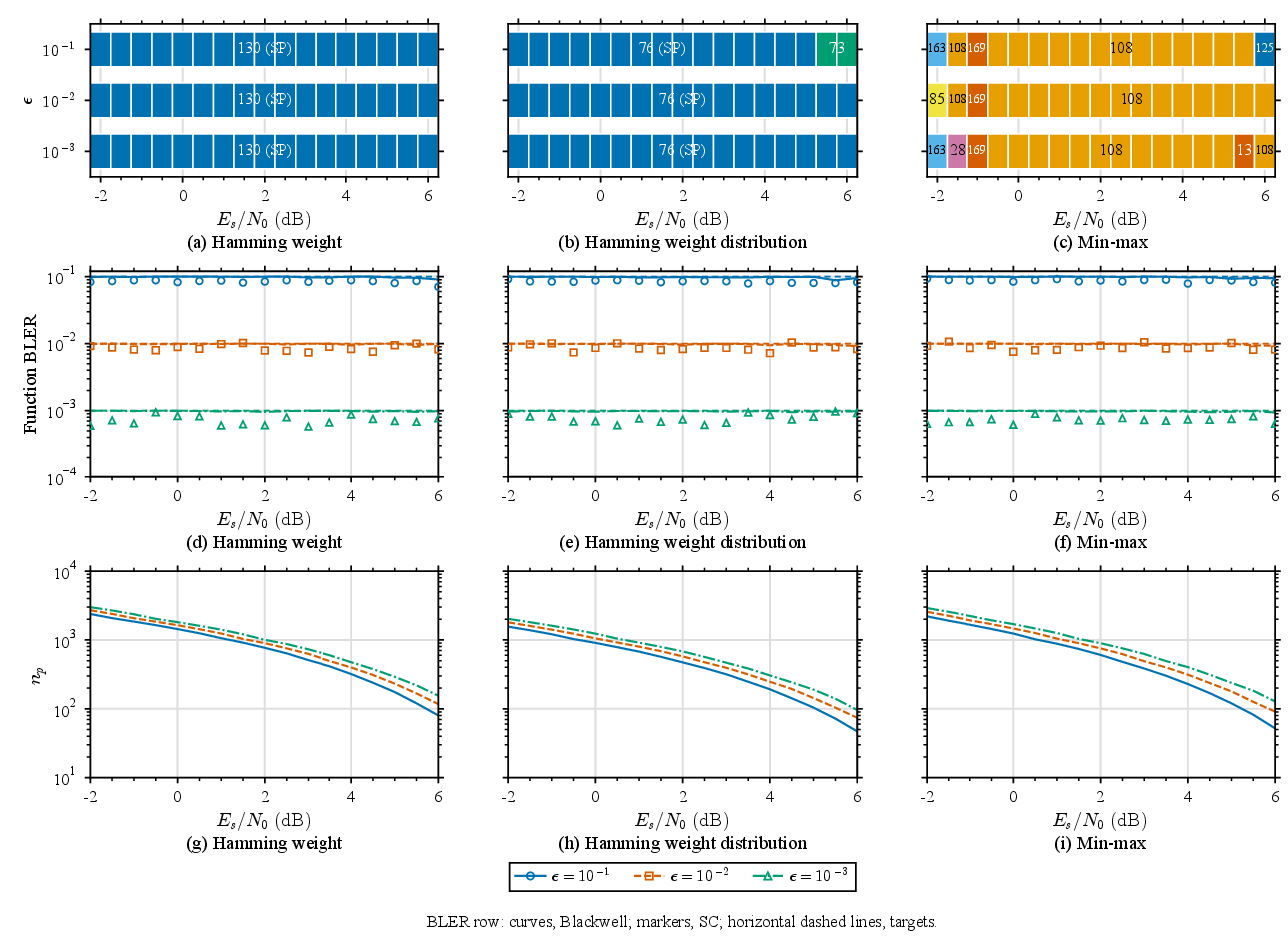}
  \caption{Target-error designs ($N=512$, $q=3$, $\epsilon\in\{10^{-1},10^{-2},10^{-3}\}$): (a)--(c) selected mapping indices; (d)--(f) Blackwell estimates (lines) and SC simulations (markers); (g)--(i) transmitted redundancy lengths.}
  \label{fig:target-error-label-bler-redundancy}
\end{figure*}

Fig.~\ref{fig:target-error-label-bler-redundancy} considers target-error designs with $\epsilon\in\{10^{-1},10^{-2},10^{-3}\}$. The three rows show the selected mapping classes, the Blackwell estimates and simulated SC BLERs, and the actual transmitted redundancy lengths, respectively. Hamming weight selects SP throughout this grid for all three targets. Hamming weight distribution also selects SP except at $5.5$ and $6$~dB for $\epsilon=10^{-1}$, where mapping $73$ is selected. For min--max, mapping $108$ is selected at $42$ of the $51$ SNR--target pairs; the remaining pairs select one of the six other min--max classes in Table~\ref{tab:fixed-red-label-mappings}. The target-error results therefore exhibit mapping changes that are absent from the displayed fixed-redundancy windows.

All selected target-error designs satisfy the estimated criterion $\widehat\Psi\leq\epsilon$. The simulated SC BLERs and the Blackwell error estimates are close to each other and to the prescribed target error probabilities. For lower target error probabilities, increasing the accuracy of the finite-atom Blackwell approximation is expected to improve this agreement. The transmitted length decreases with SNR and increases as the target is tightened throughout the evaluated grid. For example, at $2$~dB, the Hamming-weight designs use $n_p=769$, $899$, and $1003$ for $\epsilon=10^{-1}$, $10^{-2}$, and $10^{-3}$, respectively.

\begin{table*}[!t]
\caption{Mapping classes and canonical indices displayed in the fixed-redundancy and target-error figures ($N=512$, $q=3$)}
\label{tab:fixed-red-label-mappings}
\centering
\begingroup
\footnotesize
\setlength{\tabcolsep}{5pt}
\renewcommand{\arraystretch}{1.05}
\begin{tabularx}{\textwidth}{@{}>{\raggedright\arraybackslash}p{0.30\textwidth}c>{\raggedright\arraybackslash}X@{\hspace{1em}}c>{\raggedright\arraybackslash}X@{}}
\toprule
Function and value order & Index & Decimal label tuple & Index & Decimal label tuple \\
\midrule
Hamming weight ($K=7$)\newline
$0,1,2,3,4,5,6,7$
 & $130$ (SP) & $(0,4,2,6,1,5,3,7)$ &  &  \\
\midrule
Hamming weight distribution ($K=8$, $T=2$)\newline
$0,1,2,3,4$
 & $76$ (SP) & $(0,4,2,6,1,3,5,7)$ & $73$ & $(0,4,1,6,2,3,5,7)$ \\
\midrule
\multirow[t]{4}{=}{Min--max (three 2-bit blocks)\newline
$(1,2),\,(1,3),\,(2,1)$,\newline $(2,3),\,(3,1),\,(3,2)$}
 & $13$ & $(0,2,1,4,3,6,5,7)$ & $28$ & $(0,4,1,2,3,6,5,7)$ \\
 & $85$ & $(0,4,6,2,1,3,5,7)$ & $108$ & $(0,4,1,2,5,6,3,7)$ \\
 & $125$ & $(2,0,6,4,1,5,3,7)$ & $163$ & $(0,4,6,1,5,2,3,7)$ \\
 & $169$ & $(2,4,6,0,5,1,3,7)$ &  &  \\
\bottomrule
\end{tabularx}
\par\smallskip
\begin{minipage}{\textwidth}
\footnotesize
\textit{Notes:} Labels are decimal and follow the listed function-value order; only the first five (Hamming weight distribution) or six (min--max) entries are active. Indices follow the canonical enumeration in Section~\ref{subsec:numerical-mapping-selection}.
\end{minipage}
\endgroup
\end{table*}

The SP partitions help interpret the results for the weight functions. For Hamming weight, SP assigns the least significant bit of the weight to the first label stage. The first one and two label bits specify the weight modulo $2$ and $4$, respectively. Given these prefixes, distinct remaining weights differ by at least $2$ and $4$, respectively. These differences also give lower bounds on the Hamming distances between source vectors with distinct remaining weights. Correct early decisions can therefore improve the separation of the hypotheses at later stages. The Hamming weight distribution function groups consecutive weights and has a similar separation between the remaining groups under SP. The outer-code construction accommodates the resulting unequal stage reliabilities by placing the least reliable synthetic positions in the transmitted payload.

For min--max, several other mapping classes are selected. The probabilities of the function values and their conditional distributions given $Y_U$ determine which partitions are useful. Nearby entries in the listed order of position pairs need not correspond to nearby binary source vectors. These differences help explain why the SP partitions used for the weight functions need not give the smallest error sum for min--max.

An injective mapping preserves $H(S\mid Y_U)$ but can change the conditional binary sources at successive label stages and their polarized reliability spectra. For fixed $N$ and source/channel parameters, the outer error sum in~\eqref{eq:joint-outer-error-term} contains the $qN-\kappa_N$ smallest estimated synthetic-bit error probabilities for the chosen mapping. The sums for different mappings can cross as the payload length $\kappa_N$ varies. Since both the redundancy length and the target error affect the selected payload length, they can also affect the selected mapping. The observed prevalence of SP for the weight functions concerns this evaluated design criterion and does not establish its optimality for the true SC BLER in general.

\FloatBarrier
\subsection{Comparison with Fixed-Mapping Designs}
\label{subsec:numerical-fixed-mapping}

We compare the mapping selected by the proposed method with a fixed Gray mapping for the Hamming-weight function, with $N=512$ and $q=3$. The Gray mapping assigns the decimal labels $(0,1,3,2,6,7,5,4)$ in increasing order of the function value. For each mapping, the payload length and the outer and inner polar sets are selected using the Blackwell SC error metric at the operating SNR. The proposed selection yields SP in all designs shown here and is denoted by ``Prop.'' in the figures. We evaluate the resulting codes under both SC and successive-cancellation list (SCL) decoding. Both the inner and outer codes are decoded using SCL with a list size of $16$, and the outer decoder carries path metrics forward across successive label stages.

\begin{figure*}[t]
  \centering
  \includegraphics[scale=0.8]{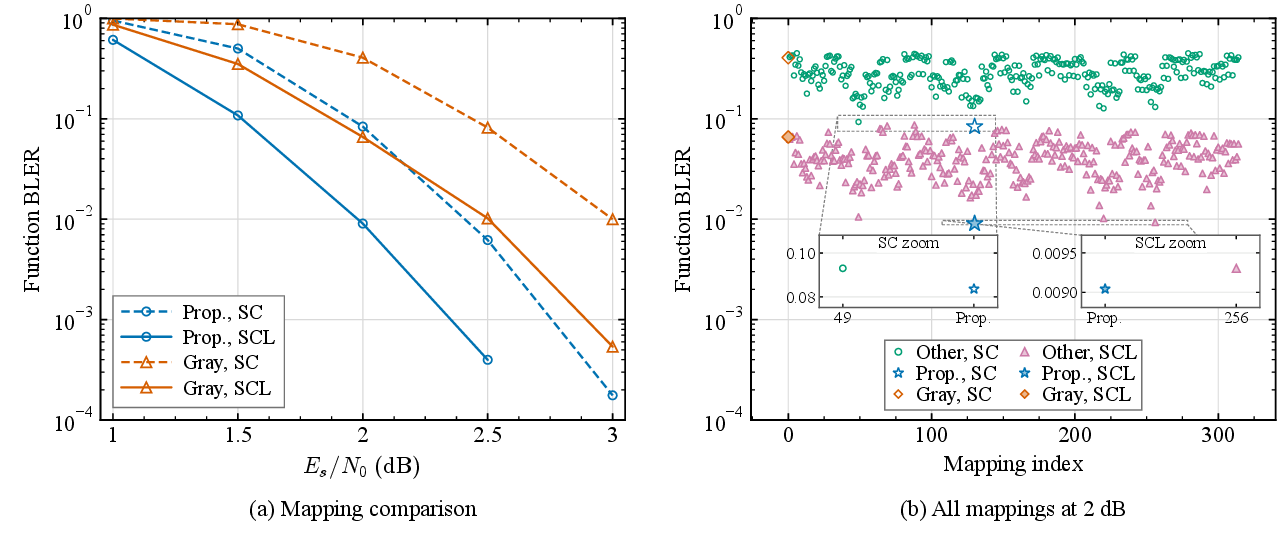}
  \caption{Mapping comparison for Hamming weight with $N=512$ and $n_p=768$: (a) Prop. versus Gray under SC and SCL decoding; (b) all $315$ mapping classes at $2$~dB.}
  \label{fig:fixed-red-mapping-compare}
\end{figure*}

Fig.~\ref{fig:fixed-red-mapping-compare}(a) fixes the transmitted redundancy length at $n_p=768$. The proposed design achieves lower simulated BLERs than the design using the Gray mapping under both decoders. At $2$~dB, the SC BLERs are $8.36\times10^{-2}$ and $4.06\times10^{-1}$ for Prop. and Gray, respectively; the corresponding SCL BLERs are approximately $9.04\times10^{-3}$ and $6.59\times10^{-2}$. SCL improves both designs, and the benefit of the selected mapping persists even though the mapping was chosen using an SC criterion. Fig.~\ref{fig:fixed-red-mapping-compare}(b) compares all $315$ mapping classes at $2$~dB under the same redundancy constraint. Among these classes, the mapping selected by the proposed Blackwell SC criterion achieves the lowest simulated BLER under both SC and SCL decoding.

\begin{table*}[t]
\centering
\caption{Redundancy Lengths and Function BLERs of the Proposed and Gray Mappings for Hamming Weight}
\label{tab:target-error-mapping-compare}
\begingroup
\footnotesize
\setlength{\tabcolsep}{5pt}
\renewcommand{\arraystretch}{1.15}
\begin{tabular}{@{}ccccccccc@{}}
\toprule
SNR & \multicolumn{2}{c}{Redundancy length $n_p$} & \multicolumn{2}{c}{Savings} & \multicolumn{2}{c}{SC BLER} & \multicolumn{2}{c}{SCL BLER} \\
\cmidrule(lr){2-3}\cmidrule(lr){4-5}\cmidrule(lr){6-7}\cmidrule(l){8-9}
(dB) & Gray & Prop. & Bits & (\%) & Gray & Prop. & Gray & Prop. \\
\midrule
0 & 1649 & 1438 & 211 & 12.80\% & $9.48\times 10^{-2}$ & $8.26\times 10^{-2}$ & $5.07\times 10^{-3}$ & $6.61\times 10^{-3}$ \\
1 & 1259 & 1061 & 198 & 15.73\% & $8.88\times 10^{-2}$ & $8.68\times 10^{-2}$ & $8.10\times 10^{-3}$ & $5.44\times 10^{-3}$ \\
2 & 911 & 769 & 142 & 15.59\% & $8.82\times 10^{-2}$ & $8.43\times 10^{-2}$ & $1.02\times 10^{-2}$ & $1.11\times 10^{-2}$ \\
3 & 630 & 509 & 121 & 19.21\% & $9.35\times 10^{-2}$ & $8.35\times 10^{-2}$ & $8.30\times 10^{-3}$ & $8.92\times 10^{-3}$ \\
4 & 397 & 320 & 77 & 19.40\% & $8.89\times 10^{-2}$ & $8.81\times 10^{-2}$ & $1.75\times 10^{-2}$ & $1.19\times 10^{-2}$ \\
\bottomrule
\end{tabular}
\endgroup
\end{table*}


Table~\ref{tab:target-error-mapping-compare} compares the transmitted redundancy lengths selected by the Blackwell design search for a target error probability $\epsilon=10^{-1}$, together with the redundancy savings relative to the design using the Gray mapping and the resulting SC and SCL BLERs. Each mapping uses its own selected redundancy and payload lengths at each SNR. For the SNRs from $0$ to $4$~dB listed in the table, Prop. uses $12.80\%$ to $19.40\%$ fewer redundancy bits than the Gray design, and both designs have simulated SC BLERs close to the prescribed target. At $2$~dB, Prop. and Gray use $769$ and $911$ redundancy bits, respectively, yielding a saving of $142$ bits, with SC BLERs of $8.43\times10^{-2}$ and $8.82\times10^{-2}$. SCL further reduces the BLER for both designs without changing their selected lengths. These results complement those in Fig.~\ref{fig:fixed-red-mapping-compare}. Together, they show that mapping selection can improve reliability at a fixed transmitted length or reduce the transmitted length for a prescribed SC error target. 

\subsection{Comparison with Conventional ECC Schemes}
\label{subsec:numerical-ecc-comparison}

We evaluate the finite-length performance of the proposed FL-GCPC scheme against two benchmark architectures for the Hamming weight function. The source blocklength is $N = 512$, with message lengths $K \in \{7, 31\}$ that correspond to $q = 3$ and $q = 5$ label bits, respectively. The ECC on messages scheme protects the full $KN$-bit source sequence through a systematic channel code, after which the receiver calculates the function from the decoded message. The ECC on function values scheme first compresses the function sequence $S^N$ via arithmetic coding based on the true distribution of $S$, and subsequently transmits the compressed bits across the redundancy channel over a non-systematic polar code. This scheme operates without decoder side information $Y_U^N$, and the receiver is assumed to know the compressed length without transmission overhead.

The proposed FL-GCPC scheme operates under a fixed redundancy budget of $n_p = 1792$ bits for both message lengths. For $K=31$, the fixed-redundancy search is restricted to a candidate set comprising SP and randomly sampled mappings. The initial Blackwell measures are estimated by RQMC under the marginal observation law, using $2^{15}$ points per randomization and four independent random shifts. The inner and outer codes are constructed through the fixed-redundancy design formulation. Under SC decoding, both stages execute SC decoding to reconstruct the function labels. Under list decoding, both stages operate with a list size of $16$. Specifically, a $16$-bit cyclic redundancy check (CRC) is appended to the $\kappa_N$-bit outer payload, which requires the inner polar code to accommodate $\kappa_N+16$ information bits within the budget $n_p$. The code construction metric is modified to account for all $\kappa_N+16$ inner information bits, while the outer code maintains an effective payload of $\kappa_N$ bits. The inner code performs CRC-aided SCL (CA-SCL) decoding and passes the decoded payload vector to the outer stage. The outer decoder then executes multistage SCL decoding, where each surviving path retains its accumulated metric and decoded prefix across successive label stages. Likelihoods in subsequent stages are evaluated conditionally on this prefix, and the candidate list is pruned to the most probable $16$ paths at each step.

The ECC on messages baseline allocates $2048$ parity bits, which yields total transmitted lengths of $5632$ bits for $K=7$ and $17920$ bits for $K=31$. For $K=7$, this baseline is implemented with systematic polar codes and a New Radio (NR) low-density parity-check (LDPC) code. For $K=31$, the source payload expands to $KN=15872$ bits, so this baseline is evaluated exclusively with the NR LDPC code since it is more suitable for long blocklengths. The layered belief propagation (BP) decoding with $15$ iterations is used for LDPC-coded schemes. The ECC on function values baseline transmits $2048$ and $2304$ bits for $K=7$ and $K=31$, respectively. Both polar-coded baselines employ punctured polar codes constructed at each target SNR via the Blackwell method from Section~\ref{subsec:joint-union-metric}, with initial measures discretized through $256$-point Gauss--Legendre quadrature and reduced to at most $128$ atoms per stage. These baselines are decoded under SC and SCL decoding with the same list size and CRC configuration as FL-GCPC.

\begin{figure*}[t]
  \centering
  \includegraphics[scale=0.8]{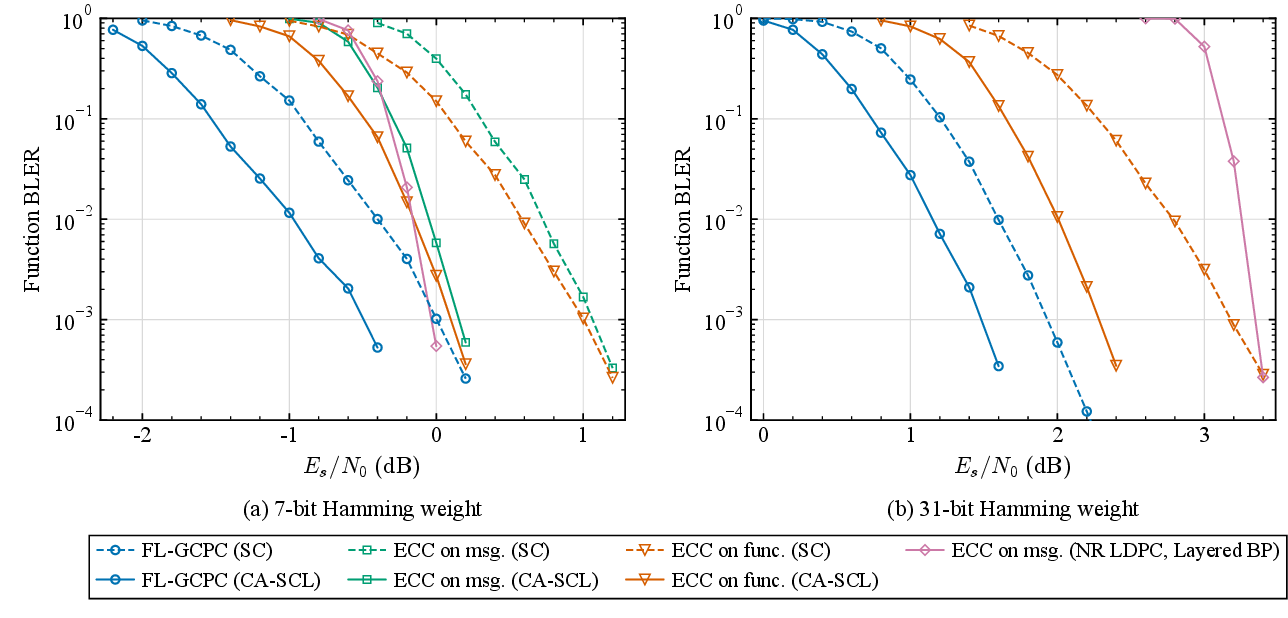}
  \caption{Hamming-weight function BLER over identical BI-AWGN channels with $N=512$. Subfigures (a) and (b) correspond to $(K,q)=(7,3)$ and $(31,5)$, respectively. The redundancy length is $1792$ for FL-GCPC and $2048$ for message ECC. For function ECC, it is $2048$ in subfigure (a) and $2304$ in subfigure (b).}
  \label{fig:fcc-ecc-hamming-comparison}
\end{figure*}

Fig.~\ref{fig:fcc-ecc-hamming-comparison}(a) shows that for $K=7$, FL-GCPC achieves lower function BLER than all benchmark schemes at a smaller redundancy budget. At $0$~dB, FL-GCPC under SC decoding attains a BLER of $1.02\times 10^{-3}$, whereas ECC on messages and ECC on function values achieve error rates of $3.97\times 10^{-1}$ and $1.50\times 10^{-1}$, respectively. Under list decoding, FL-GCPC achieves a BLER of $10^{-2}$ at an SNR of $-0.97$~dB, which represents a gain of $0.81$~dB over the NR LDPC-coded scheme. For $K=31$, Fig.~\ref{fig:fcc-ecc-hamming-comparison}(b) demonstrates a pronounced performance advantage for FL-GCPC. Under list decoding, FL-GCPC and ECC on function values attain error rates of $3.44\times 10^{-4}$ and $3.47\times 10^{-4}$ at $1.6$~dB and $2.4$~dB, respectively, while the NR LDPC scheme requires $3.4$~dB to attain $2.67\times 10^{-4}$. 

These performance gaps reflect the different recovery objectives of the three schemes. ECC on messages protects all $KN$ source bits, resulting in a rapidly increasing effective code rate with $K$ under a constrained redundancy budget. ECC on function values reduces this rate penalty through source compression but does not use the systematic observation $Y_U^N$. FL-GCPC uses this observation as side information to recover the target function without reconstructing the source messages. The comparison assumes $W_s=W_p$. When $W_s\ne W_p$, the systematic and redundancy coordinates follow different channel laws, which can complicate the construction of conventional ECCs, as these codes are often designed for i.i.d. channel uses. FL-GCPC accounts for these distinct channel laws through its two-stage construction.

\section{Conclusion}\label{sec:conclusion}

We established the first-order redundancy limit of probabilistic FCCs as the conditional entropy of the function value given the systematic observation divided by the redundancy-channel capacity. The strong converse holds even when the encoder has access to the entire source block. For any fixed injective mapping, FL-GCPC attains this limit with vanishing function block error probability. At finite blocklength, the partition-chain characterization reduces the mapping search to one representative per chain, and Blackwell-based error estimates guide the joint selection of the mapping, payload length, and polar position sets. For the Hamming-weight function, the joint design yielded lower BLERs at fixed redundancy and required fewer redundancy bits at a prescribed error target than designs based on the Gray mapping.

\appendices
\section{Proof of Proposition~\ref{thm:operational_redundancy_limit}}
\label{app:proof_operational_redundancy_limit}

To prove the strong converse, we first need a finite-blocklength bound that compares the residual information required to recover $S^N$ given $Y_U^N$ with the information supplied by the redundancy channel. The following one-shot converse turns a positive gap between these two quantities into a lower bound on the decoding error. Crucially, it remains valid when the redundancy encoder depends on the complete source block $U^N$, rather than only on the target block $S^N=\varphi^N(U^N)$.

\begin{lemma}[Conditional joint source--channel converse]
\label{lem:conditional-jscc-converse}
Consider any $(N,n_p)$ probabilistic FCC and any probability measure $Q_{Y_p^{n_p}}$ satisfying
\begin{equation*}
W_p^{n_p}(\cdot\mid x_p^{n_p})\ll Q_{Y_p^{n_p}}
\qquad
\text{for every }x_p^{n_p}\in\{0,1\}^{n_p}.
\end{equation*}
Define the following two quantities:
\begin{align}
\jmath_{S^N\mid Y_U^N}(s^N,y_U^N)
&\triangleq
-\log P_{S^N\mid Y_U^N}(s^N\mid y_U^N),
\label{eq:app-source-info-density}\\
\imath_Q(x_p^{n_p};y_p^{n_p})
&\triangleq
\log
\frac{\mathrm d W_p^{n_p}(\cdot\mid x_p^{n_p})}
     {\mathrm d Q_{Y_p^{n_p}}}(y_p^{n_p}).
\label{eq:app-channel-info-density}
\end{align}
Then, for every $\gamma>0$,
\begin{align}
P_{\rm e}^{(N)}\ge\Pr\!\left\{\jmath_{S^N\mid Y_U^N}(S^N,Y_U^N)-\imath_Q(X_p^{n_p};Y_p^{n_p})\ge \gamma\right\}-2^{-\gamma}.
\label{eq:app-one-shot-converse}
\end{align}
\end{lemma}

\begin{proof}
For brevity, write $y=y_U^N$ and $z=y_p^{n_p}$. Fix a regular conditional pmf
\begin{equation*}
\pi_y(u)\triangleq P_{U^N\mid Y_U^N}(u\mid y),
\end{equation*}
and put
\begin{equation*}
p_y(s)
\triangleq
P_{S^N\mid Y_U^N}(s\mid y)
=
\sum_{u:\,\varphi^N(u)=s}\pi_y(u).
\end{equation*}
Because the input alphabet $\{0,1\}^{n_p}$ is finite, the Radon--Nikodym derivatives
\begin{equation*}
\ell_x(z)
\triangleq
\frac{\mathrm d W_p^{n_p}(\cdot\mid x)}
     {\mathrm d Q_{Y_p^{n_p}}}(z),
\qquad x\in\{0,1\}^{n_p},
\end{equation*}
may be chosen simultaneously on a common $Q_{Y_p^{n_p}}$-full set. Set $\ell_u(z)\triangleq \ell_{e_N(u)}(z)$ and
$\widehat s(y,z)\triangleq d_N(y,z)$. Then, let $C\triangleq\{\widehat S^N=S^N\}$ and let $T$ be the event inside the probability in \eqref{eq:app-one-shot-converse}. Using $P_{Y_U^N}\times Q_{Y_p^{n_p}}$ as a dominating measure gives
\begin{align}
\Pr(C\cap T)
={}&
\int P_{Y_U^N}(\mathrm dy)
\int Q_{Y_p^{n_p}}(\mathrm dz)
\sum_{u\in\mathcal U^N}
\pi_y(u)\ell_u(z)
\nonumber\\[-0.2em]
&\quad\times
\mathbf 1\{\varphi^N(u)=\widehat s(y,z)\}
\nonumber\\[-0.2em]
&\quad\times
\mathbf 1\!
\left\{
-\log p_y(\varphi^N(u))-\log\ell_u(z)
\ge\gamma
\right\}.
\label{eq:app-correct-threshold-integral}
\end{align}
Fix $(y,z)$. For every nonzero summand in \eqref{eq:app-correct-threshold-integral}, we have
\begin{equation*}
p_y(\widehat s(y,z))\ell_u(z)\le 2^{-\gamma}.
\end{equation*}
If $p_y(\widehat s(y,z))>0$, the sum of the corresponding summands is therefore at most
\begin{align*}
\frac{2^{-\gamma}}{p_y(\widehat s(y,z))}
\sum_{u:\,\varphi^N(u)=\widehat s(y,z)}\pi_y(u)
=2^{-\gamma}.
\end{align*}
If $p_y(\widehat s(y,z))=0$, the last posterior sum is zero, so the integrand is zero. Hence
\begin{equation*}
\Pr(C\cap T)\le 2^{-\gamma}.
\end{equation*}
Consequently,
\begin{equation*}
P_{\rm e}^{(N)}
=\Pr(C^c)
\ge\Pr(C^c\cap T)=\Pr(T)-\Pr(C\cap T)\ge\Pr(T)-2^{-\gamma},
\end{equation*}
which proves \eqref{eq:app-one-shot-converse}.
\end{proof}

Having established a converse that applies even when the redundancy encoder observes the complete source block, we next prepare the achievability argument. Its first step is to compress the target block $S^N$ using the side information $Y_U^N$ available at the decoder. The following one-shot random-binning lemma provides the required Slepian--Wolf bound while allowing the decoder side information to take values in an arbitrary standard-Borel space.

\begin{lemma}[One-shot random binning with decoder side information]
\label{lem:one-shot-random-binning}
Let $S$ be finite-valued and let $Y$ take values in a standard-Borel space. For every integer $M\ge1$, there exist a deterministic encoder $f:\mathcal S\to[1:M]$ and a decoder $g:[1:M]\times\mathcal Y\to\mathcal S$ such that
\begin{align}
\Pr\{g(f(S),Y)\neq S\}
&\le
\mathbb E\!\left[
\min\!\left\{
1,
\frac{1}{M P_{S\mid Y}(S\mid Y)}
\right\}
\right]
\label{eq:app-random-binning-bound}\\
&\le
\Pr\!\left\{
-\log P_{S\mid Y}(S\mid Y)
>
\log M-\gamma
\right\}
+2^{-\gamma}
\label{eq:app-random-binning-threshold}
\end{align}
for every $\gamma>0$.
\end{lemma}

\begin{proof}
Assign the elements of $\mathcal S$ independently and uniformly to $M$ bins. For a realization of the binning map, the decoder selects, among the symbols in the received bin, one maximizing $P_{S\mid Y}(s\mid y)$, with a fixed deterministic rule for ties. This decoder is measurable because $\mathcal S$ is finite.

Condition on $(S,Y)=(s,y)$ and define
\begin{equation*}
\mathcal A(s,y)
\triangleq
\left\{
\bar s\neq s:
P_{S\mid Y}(\bar s\mid y)
\ge
P_{S\mid Y}(s\mid y)
\right\}.
\end{equation*}
An error can occur only if some $\bar s\in\mathcal A(s,y)$ is assigned to the same bin as $s$. Since
\begin{equation*}
|\mathcal A(s,y)|
\,P_{S\mid Y}(s\mid y)
\le1,
\end{equation*}
a union bound over the random binning gives
\begin{equation*}
\Pr\{\text{error}\mid s,y\}
\le
\min\!\left\{
1,
\frac{1}{M P_{S\mid Y}(s\mid y)}
\right\}.
\end{equation*}
Averaging over $(S,Y)$ and over the random binning shows that at least one deterministic binning map satisfies \eqref{eq:app-random-binning-bound}. On the event
\begin{equation*}
-\log P_{S\mid Y}(S\mid Y)
\le
\log M-\gamma,
\end{equation*}
the second argument of the minimum in \eqref{eq:app-random-binning-bound} is at most $2^{-\gamma}$. Splitting the expectation according to this event proves \eqref{eq:app-random-binning-threshold}.
\end{proof}

\begin{proof}[Proof of Proposition~1]
Let $R_{\mathrm{FCC}}^\star\triangleq H(S\mid Y_U)/C_p$. We prove achievability, the strong converse, and then the operational equalities in turn.

\emph{Conditional Asymptotic Equipartition Property.}
Fix a measurable version of $P_{S\mid Y_U}$. Under the i.i.d. source and memoryless systematic-observation model, a version of the block conditional distribution is
\begin{align}
P_{S^N\mid Y_U^N}(s^N\mid y_U^N)
=
\prod_{i=1}^N
P_{S\mid Y_U}(s_i\mid y_{U,i})
\quad
P_{Y_U^N}\text{-a.s.}
\label{eq:app-product-conditional-pmf}
\end{align}
Therefore,
\begin{align}
\jmath_{S^N\mid Y_U^N}(S^N,Y_U^N)
=
\sum_{i=1}^N
\jmath_{S\mid Y_U}(S_i,Y_{U,i}),
\label{eq:app-source-info-sum}
\end{align}
where
\begin{equation*}
\jmath_{S\mid Y_U}(s,y)
\triangleq
-\log P_{S\mid Y_U}(s\mid y).
\end{equation*}
The summands in \eqref{eq:app-source-info-sum} are i.i.d., nonnegative, and integrable, with
\begin{equation*}
\mathbb E[\jmath_{S\mid Y_U}(S,Y_U)]
=
H(S\mid Y_U)
\le \log|\mathcal S|<\infty.
\end{equation*}
Hence the weak law of large numbers gives
\begin{align}
\frac{1}{N}
\jmath_{S^N\mid Y_U^N}(S^N,Y_U^N)
\xrightarrow{\Pr} H(S\mid Y_U).
\label{eq:app-conditional-aep}
\end{align}

\emph{Achievability.}
Fix $\eta\in(0,C_p)$. Set
\begin{equation*}
K_N\triangleq \left\lceil N(H(S\mid Y_U)+\eta)\right\rceil,
\qquad
M_N\triangleq 2^{K_N}.
\end{equation*}
Apply Lemma~\ref{lem:one-shot-random-binning} to $(S^N,Y_U^N)$ with $M=M_N$ and $\gamma=N\eta/2$. Since
\begin{equation*}
K_N-\frac{N\eta}{2}
\ge
N\left(H(S\mid Y_U)+\frac{\eta}{2}\right),
\end{equation*}
\eqref{eq:app-conditional-aep} implies the existence of a deterministic source encoder and decoder whose error probability tends to zero.

Now let
\begin{align}
n_p^{(\eta)}(N)
\triangleq
\left\lceil
\frac{K_N}{C_p-\eta}
\right\rceil.
\label{eq:app-achievable-length-fixed-eta}
\end{align}
The channel-coding theorem, in its maximal-error form, gives length-$n_p^{(\eta)}(N)$ codes for $W_p$ with at least $M_N$ messages and maximal error probability tending to zero, because
\begin{equation*}
\frac{K_N}{n_p^{(\eta)}(N)}
\le C_p-\eta<C_p.
\end{equation*}
The FCC encoder first computes $S^N=\varphi^N(U^N)$, bins $S^N$, and transmits the bin index through this channel code. The decoder first recovers the bin index and then applies the side-information decoder. A union bound gives a sequence of probabilistic FCCs with vanishing block error and
\begin{align}
\limsup_{N\to\infty}
\frac{n_p^{(\eta)}(N)}{N}
\le
\frac{H(S\mid Y_U)+\eta}{C_p-\eta}.
\label{eq:app-fixed-eta-rate}
\end{align}

To obtain one sequence whose error tends to zero and whose rate tends to $R_{\mathrm{FCC}}^\star$, choose $\eta_m\downarrow0$ with $0<\eta_m<C_p$ for every $m$. For each $m$, choose $N_m$ so large that the fixed-$\eta_m$ construction has error at most $1/m$ and
\begin{equation*}
\frac{n_p^{(\eta_m)}(N)}{N}
\le
\frac{H(S\mid Y_U)+\eta_m}{C_p-\eta_m}+\frac1m
\qquad
\text{for all }N\ge N_m.
\end{equation*}
Take the $N_m$ to be strictly increasing, and for $N_m\le N<N_{m+1}$ use the fixed-$\eta_m$ construction. The resulting diagonal sequence satisfies
\begin{align}
P_{\rm e}^{(N)}\to0,
\qquad
\frac{n_p(N)}{N}\to R_{\mathrm{FCC}}^\star.
\label{eq:app-diagonal-achievability}
\end{align}

\emph{Strong converse.}
Let $X_p^\star\sim\operatorname{Bern}(1/2)$ and define the capacity-achieving output distribution
\begin{align}
P_{Y_p}^\star
\triangleq
\frac12 W_p(\cdot\mid0)
+
\frac12 W_p(\cdot\mid1).
\label{eq:app-capacity-output}
\end{align}
For $x\in\{0,1\}$ and $Y_x\sim W_p(\cdot\mid x)$, set
\begin{align}
Z_x
\triangleq
\log
\frac{\mathrm d W_p(\cdot\mid x)}
     {\mathrm d P_{Y_p}^\star}(Y_x).
\label{eq:app-single-channel-density}
\end{align}
Output symmetry implies that $Z_0$ and $Z_1$ have the same distribution; denote this common distribution by that of $Z$. Moreover,
\begin{align}
\mathbb E[Z]
=
D\!\left(W_p(\cdot\mid x)\middle\|P_{Y_p}^\star\right)
=C_p,
\qquad x\in\{0,1\}.
\label{eq:app-channel-info-mean}
\end{align}
Indeed, symmetry makes the two divergences equal, while their average is the uniform-input mutual information, which equals $C_p$ for a BMS channel.

The measure inequality $W_p(\cdot\mid x)\le2P_{Y_p}^\star$ gives $Z\le1$ almost surely. If
$r_x\triangleq
\frac{\mathrm d W_p(\cdot\mid x)}{\mathrm d P_{Y_p}^\star}$,
then
\begin{align*}
\mathbb E[(-Z_x)^+]
=
\int_{\{r_x<1\}}
-r_x\log r_x\,
\mathrm dP_{Y_p}^\star\le
\frac{1}{e\ln2}<\infty.
\end{align*}
Thus $\mathbb E|Z|<\infty$. Consider an arbitrary sequence of probabilistic FCCs with redundancy lengths $n_p(N)=O(N)$, and apply $
Q_{Y_p^{n_p}}=(P_{Y_p}^\star)^{n_p}$ in Lemma~\ref{lem:conditional-jscc-converse}. Conditional on any transmitted sequence $x_p^{n_p}$, memorylessness and output symmetry give
\begin{align}
\imath_{(P_{Y_p}^\star)^{n_p}}
(x_p^{n_p};Y_p^{n_p})
\overset{\mathrm d}{=}
\sum_{t=1}^{n_p} Z_t,
\label{eq:app-channel-info-sum}
\end{align}
where $Z_1,Z_2,\ldots$ are i.i.d. copies of $Z$. In particular, this conditional distribution does not depend on the transmitted codeword.

We next record the required uniform concentration for the varying sequence $n_p(N)$. Choose $B<\infty$ such that $n_p(N)\le BN$ for all sufficiently large $N$. For any fixed $\xi>0$, put $\delta=\xi/B$. Given $\varepsilon>0$, the weak law provides an integer $k_0$ such that
\begin{equation*}
\Pr\left\{ \frac1n\sum_{t=1}^n Z_t-C_p>\delta \right\}<\varepsilon\qquad
\text{for every }n\ge k_0.
\end{equation*}
If $n_p(N)\ge k_0$, then
\begin{align*}
\left\{\sum_{t=1}^{n_p(N)}Z_t>n_p(N)C_p+N\xi\right\}\subseteq\left\{\frac1{n_p(N)}\sum_{t=1}^{n_p(N)}Z_t-C_p>\delta\right\}.
\end{align*}
If $n_p(N)<k_0$, the bound $Z_t\le1$ gives
\begin{equation*}
    \sum_{t=1}^{n_p(N)}Z_t\leq n_p(N)<k_0,
\end{equation*}
whereas $n_p(N)C_p+N\xi>k_0$ for all sufficiently large $N$. Hence the former event is then empty. Combining the two cases and using \eqref{eq:app-channel-info-sum} yields, uniformly over the transmitted codeword,
\begin{align}
\Pr\!\left\{
\imath_{(P_{Y_p}^\star)^{n_p(N)}}
(X_p^{n_p(N)};Y_p^{n_p(N)})
>
n_p(N)C_p+N\xi
\right\}
\longrightarrow0.
\label{eq:app-uniform-channel-wlln}
\end{align}

Suppose now that
\begin{align}
\limsup_{N\to\infty}
\frac{n_p(N)}{N}
<R_{\mathrm{FCC}}^\star.
\label{eq:app-rate-below-limit}
\end{align}
If $H(S\mid Y_U)=0$, \eqref{eq:app-rate-below-limit} is impossible because $n_p(N)\ge0$, so the strong-converse assertion is vacuous. Assume $H(S\mid Y_U)>0$. There exist $\tau>0$ and $N_0$ such that
\begin{align}
\frac{n_p(N)}{N}
\le
\frac{H(S\mid Y_U)}{C_p}-\tau
\qquad
\text{for every }N\ge N_0.
\label{eq:app-strict-rate-gap}
\end{align}
Choose $\xi$ such that $0<\xi<\frac{\tau C_p}{3}$. By \eqref{eq:app-conditional-aep} and \eqref{eq:app-uniform-channel-wlln}, with probability tending to one,
\begin{align}
&\jmath_{S^N\mid Y_U^N}(S^N,Y_U^N)
-
\imath_{(P_{Y_p}^\star)^{n_p(N)}}
(X_p^{n_p(N)};Y_p^{n_p(N)})
\nonumber\\
&\qquad\ge
N(H(S\mid Y_U)-\xi)-n_p(N)C_p-N\xi
\nonumber\\
&\qquad\ge
N(\tau C_p-2\xi)
>
N\xi.
\label{eq:app-density-gap}
\end{align}
Applying Lemma~\ref{lem:conditional-jscc-converse} with $\gamma=N\xi$ gives
\[
P_{\rm e}^{(N)}
\ge
1-o(1)-2^{-N\xi}
\longrightarrow1.
\]
This proves the strong-converse statement of Proposition~\ref{thm:operational_redundancy_limit} for every code sequence satisfying \eqref{eq:app-rate-below-limit}.

\emph{Fixed-error minimum length.}
Fix $\epsilon\in(0,1)$. The diagonal construction in \eqref{eq:app-diagonal-achievability} implies
\begin{align}
\limsup_{N\to\infty}
\frac{n_p^\star(N,\epsilon)}{N}
\le R_{\mathrm{FCC}}^\star.
\label{eq:app-min-length-upper}
\end{align}
If the corresponding liminf were strictly smaller than $R_{\mathrm{FCC}}^\star$, there would exist $\tau>0$ and a subsequence $N_k$ such that
\begin{equation*}
\frac{n_p^\star(N_k,\epsilon)}{N_k}
\le R_{\mathrm{FCC}}^\star-\tau.
\end{equation*}
Set $\delta_\epsilon=(1-\epsilon)/2$. By the definition of the infimum $P_{e}^{\star}$, for every $k$ one may choose an $(N_k,n_p^\star(N_k,\epsilon))$ code satisfying
\begin{align*}
P_{\rm e}^{(N_k)}
&\le
P_{e}^{\star}(N_k,n_p^\star(N_k,\epsilon))
+\delta_\epsilon\\
&\le
\epsilon+\delta_\epsilon
=
\frac{1+\epsilon}{2}<1.
\end{align*}
The strong converse applied along this subsequence instead forces $P_{\rm e}^{(N_k)}\to1$, a contradiction. Therefore,
\begin{align}
\lim_{N\to\infty}
\frac{n_p^\star(N,\epsilon)}{N}
=R_{\mathrm{FCC}}^\star.
\label{eq:app-min-length-limit}
\end{align}

\emph{Operational rates.}
The diagonal construction is admissible in the definition of $R_p^\star(0)$ and hence also in that of $R_p^\star(\epsilon)$ for every $\epsilon\in(0,1)$. Thus
\begin{equation*}
R_p^\star(\epsilon)\le R_{\mathrm{FCC}}^\star,
\qquad
\epsilon\in[0,1).
\end{equation*}
For the reverse inequality, fix $\epsilon\in[0,1)$ and suppose that an admissible redundancy-length sequence satisfies
\begin{equation*}
\limsup_{N\to\infty}\frac{n_p(N)}{N}<R_{\mathrm{FCC}}^\star,
\qquad
\limsup_{N\to\infty}P_{e}^{\star}(N,n_p(N))\le\epsilon.
\end{equation*}
Let $\delta=(1-\epsilon)/4$. For all sufficiently large $N$,
\begin{equation*}
P_{e}^{\star}(N,n_p(N))\le\epsilon+\delta.
\end{equation*}
Choose a code whose error is within $\delta$ of this infimum. Its error then satisfies
\begin{equation*}
P_{\rm e}^{(N)}
\le
\epsilon+2\delta
=
\frac{1+\epsilon}{2}<1
\end{equation*}
for all sufficiently large $N$, contradicting the strong converse. No admissible sequence can therefore have limiting rate below $R_{\mathrm{FCC}}^\star$, and
\begin{align}
R_p^\star(\epsilon)
=R_{\mathrm{FCC}}^\star,
\qquad
\epsilon\in[0,1).
\label{eq:app-operational-rate-limit}
\end{align}
Equations \eqref{eq:app-min-length-limit} and \eqref{eq:app-operational-rate-limit}, together with the strong converse proved above, establish all claims of Proposition~\ref{thm:operational_redundancy_limit}.
\end{proof}

\section{Proofs for Section~\ref{sec:flgcpc}}\label{Proof_Prop_Outer_Polar_Polarization}

\subsection{Proof of Lemma~\ref{lem:component_equivalence}}

Fix $j \in [1:q]$ and drop the subscript $j$ throughout: we write $(B,\mathsf R)$ for the component source, $V^N=B^NG_N$, $L(\cdot)$ for the component LLR~\eqref{Eq_LLR_Outer_Code_Posterior}, and $\widetilde W$ for the auxiliary BMS channel~\eqref{eq:induced-bms-channel}. Regular conditional distributions exist because $B$ is binary and $\mathsf R$ takes values in a standard Borel space. Since the pairs $(B_t,\mathsf R_t)$ are i.i.d.,
\begin{equation}\label{eq:app_product}
P_{B^N\mid \mathsf R^N}(b^N\mid \mathsf r^N)=\prod_{t=1}^{N}P_{B\mid \mathsf R}(b_t\mid \mathsf r_t).
\end{equation}

\emph{First claim (SC LLR recursion).} The matrix $G_N$ is an involution over $\mathrm{GF}(2)$, so $V^N=B^NG_N$ is a bijective image of $B^N$. By~\eqref{eq:app_product}, for every prefix $v^{i-1}$ and every $v\in\{0,1\}$,
\begin{equation}\label{eq:app_synthetic_weight}
P_{V_i,V^{i-1}\mid \mathsf R^N}\big(v,v^{i-1}\,\big|\,\mathsf r^N\big)
=\sum_{v_{i+1}^N\in\{0,1\}^{N-i}}\ \prod_{t=1}^{N}\omega_t\Big(\big[(v^{i-1},v,v_{i+1}^N)G_N\big]_t\Big),
\qquad \omega_t(b)\triangleq P_{B\mid \mathsf R}(b\mid \mathsf r_t).
\end{equation}
By~\eqref{eq:induced-bms-channel}, $\widetilde W((0,\mathsf r_t)\mid b)=P_{B\mid\mathsf R}(b\mid\mathsf r_t)=\omega_t(b)$, so the density of $\widetilde W_N^{(i)}$ at output $((0^N,\mathsf r^N),v^{i-1})$ and input $v$ is $2^{-(N-1)}$ times the right-hand side of~\eqref{eq:app_synthetic_weight}, which establishes~\eqref{Eq_Outer_Source_SC_Channel_Recursion}. Moreover, for arbitrary nonnegative weights $\omega_t(\cdot)$, the standard SC LLR recursion of~\cite{arikan2009channel} computes the logarithm of the ratio of~\eqref{eq:app_synthetic_weight} at $v=0$ and $v=1$ from the initial values $\ln\big(\omega_t(0)/\omega_t(1)\big)=L(\mathsf r_t)$, $t\in[1:N]$. Its derivation uses only the product form of~\eqref{eq:app_synthetic_weight} and the recursive structure of $G_N$, not the normalization of a channel transition law. The extended-real conventions $\ln(a/0)=+\infty$ and $\ln(0/a)=-\infty$, for $a>0$, apply when exactly one candidate likelihood is zero. If $P_{V^{i-1}\mid R^N}(v^{i-1}\mid r^N)>0$, the two candidate likelihoods in (113) cannot both vanish, so their log-ratio is well defined. Histories with zero total likelihood are handled by the deterministic termination rule in Section~\ref{subsec:outer-polar-code-decoding}.

\emph{Second claim (Distributional equivalence of absolute LLRs).} Let $\widetilde U^N$ be i.i.d.\ uniform bits independent of $(B^N,\mathsf R^N)$, and let $\widetilde X^N\triangleq\widetilde U^NG_N$ be the input to $N$ independent uses of $\widetilde W$. The outputs are $(C^N,\mathsf R^N)$ with $C^N=\widetilde X^N\oplus B^N$. The $i$-th synthetic channel $\widetilde W_N^{(i)}$ has input $\widetilde U_i$ and output $(C^N,\mathsf R^N,\widetilde U^{i-1})$, and its LLR under uniform input is the posterior LLR of $\widetilde U_i$ given this output.

Define $T^N\triangleq C^NG_N=\widetilde U^N\oplus V^N$. The map $C^N\mapsto T^N$ is a bijection, and given $T^N$, the prefixes $\widetilde U^{i-1}$ and $V^{i-1}$ determine each other through $V^{i-1}=T^{i-1}\oplus\widetilde U^{i-1}$. Hence the output of $\widetilde W_N^{(i)}$ is equivalent to $(T^N,\mathsf R^N,V^{i-1})$. Because $\widetilde U^N$ is uniform and independent of $(V^N,\mathsf R^N)$, the vector $T^N$ is uniform and independent of $(V^N,\mathsf R^N)$. Therefore, for $x\in\{0,1\}$,
\begin{equation*}
\Pr\big\{\widetilde U_i=x\,\big|\,T^N,\mathsf R^N,V^{i-1}\big\}
=\Pr\big\{V_i=x\oplus T_i\,\big|\,T^N,\mathsf R^N,V^{i-1}\big\}
=\Pr\big\{V_i=x\oplus T_i\,\big|\,\mathsf R^N,V^{i-1}\big\}.
\end{equation*}
Thus the LLR of $\widetilde W_N^{(i)}$ equals $(-1)^{T_i}L^{(i)}$, where $L^{(i)}$ is the posterior LLR of $V_i$ given $(V^{i-1},\mathsf R^N)$. Since $T_i$ is independent of $(V^N,\mathsf R^N)$, the absolute values of the two LLRs have the same distribution.

The source Bhattacharyya parameter $Z(V_i\mid V^{i-1},\mathsf R^N)$ equals $\mathbb{E}\big[1/\cosh(L^{(i)}/2)\big]$, the channel Bhattacharyya parameter $Z_{\rm B}(\widetilde W_N^{(i)})$ under uniform input equals the same expectation of the channel LLR, and the genie-aided MAP error probability equals $\mathbb{E}\big[1/(1+e^{|L^{(i)}|})\big]$. All three, as well as the Blackwell measure used in Section~IV, are functionals of the distribution of the absolute LLR. Consequently, $Z(V_i\mid V^{i-1},\mathsf R^N)=Z_{\rm B}(\widetilde W_N^{(i)})$.

\subsection{Shortened Coordinates as Noiseless Channels}

We first reconcile our indexing convention with that of~\cite{ShuvalTal2024}.
Let $\bar N=2^m$ and let $\Pi_{\bar N}$ denote the
bit-reversal permutation matrix. In the convention of~\cite{ShuvalTal2024}, a polar input vector $a$ produces $x^{\rm ref}=aF^{\otimes m}\Pi_{\bar N}$.
Relabeling the physical coordinates by $x=x^{\rm ref}\Pi_{\bar N}=aF^{\otimes m}$ gives the transform used here. Under this relabeling, the bit-reversed puncturing and shortening sets in ~\cite{ShuvalTal2024} become, respectively, the consecutive prefix and suffix specified in Section~\ref{sec:length-matched}. Applying the same relabeling to the channel outputs leaves the SC input order unchanged and preserves the synthetic-channel Bhattacharyya parameters.

For puncturing, the completely noisy BMS channel with uniform input used in Section~\ref{sec:flgcpc} is exactly how punctured coordinates are treated in~\cite{ShuvalTal2024}, so~\eqref{eq:shuval_tal} applies directly. For shortening, \cite{ShuvalTal2024} analyzes the code in which the shortened inputs are fixed to zero, whereas Section~\ref{sec:flgcpc} models the shortened coordinates as noiseless BMS channels with uniform inputs. We show that the two descriptions yield the same synthetic channels up to an invertible output map that does not depend on the input.

Fix $M_{\rm in}$ and write $\bar N\triangleq\bar N_{M_{\rm in}}$, $c\triangleq c_{M_{\rm in}}$, $\mathcal{D}\triangleq\mathcal{D}_{M_{\rm in}}=[1:\bar N-c]$, and $\mathcal{D}^{c}\triangleq[\bar N-c+1:\bar N]$. For index sets $\mathcal{A}$ and $\mathcal{B}$, let $G_{\mathcal{A},\mathcal{B}}$ denote the submatrix of $G_{\bar N}$ with rows in $\mathcal{A}$ and columns in $\mathcal{B}$. Since $G_{\bar N}$ is lower triangular with unit diagonal,
\begin{equation}\label{eq:app_block_structure}
X_{\mathcal{D}}=A_{\mathcal{D}}G_{\mathcal{D},\mathcal{D}}\oplus A_{\mathcal{D}^{c}}G_{\mathcal{D}^{c},\mathcal{D}},
\qquad
X_{\mathcal{D}^{c}}=A_{\mathcal{D}^{c}}G_{\mathcal{D}^{c},\mathcal{D}^{c}},
\end{equation}
and both $G_{\mathcal{D},\mathcal{D}}$ and $G_{\mathcal{D}^{c},\mathcal{D}^{c}}$ are invertible. We compare two models.
\begin{itemize}
\item \emph{Shortened code.} $A_{\mathcal{D}^{c}}=\mathbf{0}$, $A_{\mathcal{D}}$ is uniform on $\{0,1\}^{|\mathcal{D}|}$, and $X_{\mathcal{D}}=A_{\mathcal{D}}G_{\mathcal{D},\mathcal{D}}$ is transmitted over $W_p$. Since $G_{\mathcal{D},\mathcal{D}}$ is invertible, $X_{\mathcal{D}}$ is uniform, which is the setting analyzed in~\cite{ShuvalTal2024}.
\item \emph{Analysis model.} $A^{\bar N}$ is uniform on $\{0,1\}^{\bar N}$, $X_{\mathcal{D}}$ is transmitted over $W_p$, and $X_{\mathcal{D}^{c}}$ is observed noiselessly, $Y_{\mathcal{D}^{c}}=X_{\mathcal{D}^{c}}$.
\end{itemize}
For $i\in\mathcal{D}$, let $W^{(i),\mathrm{sh}}$ denote the $i$-th synthetic channel of the shortened code, with input $A_i$ and output $(Y_{\mathcal{D}},A^{i-1})$. The $i$-th synthetic channel of the analysis model is $W_{p,M_{\rm in}}^{(i)}$, with input $A_i$ and output $(Y_{\mathcal{D}},Y_{\mathcal{D}^{c}},A^{i-1})$. Since $\mathcal{D}$ precedes $\mathcal{D}^{c}$, the prefix $A^{i-1}$ contains coordinates in $\mathcal{D}$ only.

Let $\pi_p$ be an involution of $\mathcal{Y}_p$ such that $W_p(\pi_p(y)\mid x)=W_p(y\mid x\oplus1)$ for $x\in\{0,1\}$, which exists because $W_p$ is BMS. For $s\in\{0,1\}^{|\mathcal{D}|}$, let $\pi_p^{s}$ apply $\pi_p$ to the coordinates $t$ with $s_t=1$ and leave the others unchanged. In the analysis model, $Y_{\mathcal{D}^{c}}=A_{\mathcal{D}^{c}}G_{\mathcal{D}^{c},\mathcal{D}^{c}}$ is uniform, independent of $A_{\mathcal{D}}$, and determines $A_{\mathcal{D}^{c}}$. Given $Y_{\mathcal{D}^{c}}=y_{\mathcal{D}^{c}}$, define $s(y_{\mathcal{D}^{c}})\triangleq y_{\mathcal{D}^{c}}G_{\mathcal{D}^{c},\mathcal{D}^{c}}^{-1}G_{\mathcal{D}^{c},\mathcal{D}}$. By~\eqref{eq:app_block_structure}, $X_{\mathcal{D}}=A_{\mathcal{D}}G_{\mathcal{D},\mathcal{D}}\oplus s(y_{\mathcal{D}^{c}})$, so the symmetry of $W_p$ implies that, conditioned on $Y_{\mathcal{D}^{c}}=y_{\mathcal{D}^{c}}$, the pair $\big(A_{\mathcal{D}},\pi_p^{s(y_{\mathcal{D}^{c}})}(Y_{\mathcal{D}})\big)$ has the same distribution as $(A_{\mathcal{D}},Y_{\mathcal{D}})$ in the shortened code.

Consequently, the map
\begin{equation*}
(y_{\mathcal{D}},y_{\mathcal{D}^{c}},a^{i-1})\ \longmapsto\ \big(\pi_p^{s(y_{\mathcal{D}^{c}})}(y_{\mathcal{D}}),\,y_{\mathcal{D}^{c}},\,a^{i-1}\big),
\end{equation*}
which is invertible and does not depend on the input, transforms the output of $W_{p,M_{\rm in}}^{(i)}$ into the output of $W^{(i),\mathrm{sh}}$ augmented by the component $Y_{\mathcal{D}^{c}}$, which is independent of $(A_{\mathcal{D}},Y_{\mathcal{D}})$ after the transformation. An independent output component does not change the posterior of $A_i$. Hence the LLR of $W_{p,M_{\rm in}}^{(i)}$ equals the LLR of $W^{(i),\mathrm{sh}}$ evaluated at the transformed output, and the two synthetic channels have the same distribution of the absolute LLR. In particular, $Z_{\mathrm{B}}(W_{p,M_{\rm in}}^{(i)})=Z_{\mathrm{B}}(W^{(i),\mathrm{sh}})$, and their MAP error probabilities and Blackwell measures coincide. Moreover, at $y_{\mathcal{D}^{c}}=\mathbf{0}$, which is the value observed in the actual shortened code, the map is the identity, so the SC decoder of Section~\ref{sec:flgcpc} computes exactly the synthetic LLRs of the shortened code.

Under uniform input, $Z_{\mathrm{B}}(W^{(i),\mathrm{sh}})$ equals the source Bhattacharyya parameter~\eqref{eq:source-bhattacharyya-parameter} of $A_i$ given $(A^{i-1},Y_{\mathcal{D}})$ in the shortened code, which is the quantity analyzed in~\cite{ShuvalTal2024}. Therefore~\eqref{eq:shuval_tal} applies to $g(M_{\rm in})$ in~\eqref{eq:good_set_rm} for both rate-matching schemes.
\subsection{Proof of~\eqref{eq:inner-polar-block-error} in Lemma~\ref{lem:bms-maximal-message-sc}}

Write $\bar{N}=\bar{N}_{n_p}$, let $a=a(m) \in \{0,1\}^{\bar N}$ be the input vector carrying the payload $m$ on $\mathcal{A}$ with all frozen entries in $[1:\bar N]\setminus\mathcal A$ equal to zero, and let $W_t$, $t\in[1:\bar{N}]$, denote the coordinate channels of Section~\ref{subsec:outer-polar-code-decoding}. For each $i \in \mathcal A$, let $\mathcal E_i^{\mathrm{in}}$ denote the genie-aided SC error event at coordinate $i$ given the true prefix $A^{i-1}$, so that $p_i^{\mathrm{in}}(n_p)=\max_{a\in\mathcal V(n_p)} \Pr\{\cE_i^{\mathrm{in}}\mid A^{\bar N}=a\}$. The input vector $a(m)$ produced by the encoder lies in $\mathcal V(n_p)$, since all inputs outside $\mathcal D_{n_p}$
are frozen to zero.

\emph{First inequality in~\eqref{eq:inner-polar-block-error}.} If $\widehat{M}\neq m$, consider the first information position $i\in\mathcal{A}$ at which SC decoding errs. All earlier decisions are correct, because frozen inputs are known and earlier information decisions are correct by the choice of $i$. Hence $\mathcal E_i^{\mathrm{in}}$ occurs given $A^{\bar{N}}=a$. A union bound gives
\begin{equation*}
\Pr_m\{\widehat M\ne m\}
\le \sum_{i\in\mathcal{A}}\Pr\{\mathcal E_i^{\mathrm{in}}\mid A^{\bar{N}}=a\}
\le \sum_{i\in\mathcal{A}}p_i^{\mathrm{in}}(n_p).
\end{equation*}

\emph{Second inequality in~\eqref{eq:inner-polar-block-error}.} Each coordinate channel $W_t$ is BMS: $W_p$ by assumption, the completely noisy channel trivially, and the noiseless channel under the output involution $y\mapsto y\oplus1$. The inner SC decoder of Section~\ref{subsec:outer-polar-code-decoding} uses the corresponding channel LLRs. For BMS coordinate channels, possibly non-identical, the symmetry argument of~\cite[Sec.~VI-B]{arikan2009channel} applies coordinatewise. It shows that, for every $i\in\mathcal{A}$, the probability of
\begin{equation*}
\widetilde{\mathcal{E}}_i(a)\triangleq\Big\{W_{p,n_p}^{(i)}\big(Y^{\bar{N}},a^{i-1}\,\big|\,a_i\oplus1\big)\ge W_{p,n_p}^{(i)}\big(Y^{\bar{N}},a^{i-1}\,\big|\,a_i\big)\Big\}
\end{equation*}
given $A^{\bar{N}}=a$ does not depend on $a$. Averaging over a uniform input vector $A^{\bar N}$ and applying the Bhattacharyya bound~\cite[eq.~(63)]{arikan2009channel} shows that this common probability is at most $Z_{\rm B}(W_{p,n_p}^{(i)})$ (for continuous output alphabets, sums over outputs are replaced by integrals with respect to a dominating product measure). Under the deterministic tie-breaking rule in favor of 0,
$\cE_i^{\mathrm{in}}\subseteq\tilde \cE_i(a)$ given $A^{\bar N}=a$ for every $a\in\mathcal V(n_p)$. For such $a$, the shortened coordinates satisfy $X_t=0$, so the $+\infty$ LLRs fed by the decoder coincide with the noiseless observations used in $W_{p,n_p}^{(i)}$. Taking the maximum over $a\in\mathcal V(n_p)$ yields $p_i^{\mathrm{in}}(n_p)\le Z_{\rm B}(W_{p,n_p}^{(i)})$, which establishes the second inequality in~\eqref{eq:inner-polar-block-error}.

\subsection{Proof of Proposition~\ref{Prop_Outer_Polar_Polarization}}

By Lemma~\ref{lem:component_equivalence}, $Z(V_{j,i} \mid V_j^{i-1}, \mathsf R_j^N) = Z_{\rm B}(\widetilde W_{j,N}^{(i)})$ for the BMS channel $W \triangleq \widetilde W_j$, which has capacity $I(W) = 1 - H(B_j \mid \mathsf R_j)$. The limit for $|\mathcal L_j|/N$ follows directly from the rate-of-polarization theorem~\cite{arikan2009rate}.

To establish the high-entropy limit for $|\mathcal H_j|/N$, define
\begin{equation*}
  D_W(Y) \triangleq \big|P_{X\mid Y}(0\mid Y) - P_{X\mid Y}(1\mid Y)\big|,
  \qquad
  T(W) \triangleq \mathbb E[D_W(Y)],
\end{equation*}
where $X$ is uniform on $\{0,1\}$ and $Y$ is the output of $W$. For independent copies $D_1, D_2$ of $D_W(Y)$, the single-step polar transforms satisfy
\begin{equation*}
  T(W^-) = \mathbb E[D_1 D_2] = T(W)^2,
  \qquad
  T(W^+) = \mathbb E[\max\{D_1, D_2\}].
\end{equation*}
Since $d_1 \le \max\{d_1, d_2\} \le d_1 + d_2 - d_1 d_2$ for $d_1, d_2 \in [0,1]$, taking expectations gives
\begin{equation*}
  T(W) \le T(W^+) \le 2T(W) - T(W)^2.
\end{equation*}
Moreover, since $Z_{\rm B}(W) = \mathbb E\big[\sqrt{1 - D_W(Y)^2}\big]$, the elementary bounds $1 - d \le \sqrt{1 - d^2}$ and Jensen's inequality yield
\begin{equation*}
  1 - Z_{\rm B}(W) \le T(W) \le \sqrt{1 - Z_{\rm B}(W)^2}.
\end{equation*}

Let $\{W_n\}_{n \ge 0}$ be the polarization process starting at $W_0 = W$, and write $Z_n \triangleq Z_{\rm B}(W_n)$ and $T_n \triangleq T(W_n)$. Weak polarization~\cite{arikan2009channel} gives $Z_n \to Z_\infty \in \{0,1\}$ almost surely, with $\Pr\{Z_\infty = 1\} = 1 - I(W)$. The preceding inequalities imply $T_n \to 1 - Z_\infty$ almost surely. Furthermore, the recursion for $T_n$ satisfies the hypotheses of the rate-of-polarization theorem in~\cite{arikan2009rate} with the roles of the two branches exchanged (the degenerate cases $T(W) \in \{0,1\}$ are immediate). Hence, for $N = 2^n$ and $\delta_N = 2^{-N^{\beta_{\rm s}}}$,
\begin{equation*}
  \liminf_{n\to\infty} \Pr\{T_n \le \delta_N\} \ge 1 - I(W).
\end{equation*}
Finally, since $1 - Z_n \le T_n$, for all sufficiently large $N$ such that $\delta_N \le 1/2$,
\begin{equation*}
  \Pr\{T_n \le \delta_N\}
  \le \Pr\{Z_n \ge 1 - \delta_N\}
  \le \Pr\{Z_n \ge 1/2\}.
\end{equation*}
Because $\Pr\{Z_n \ge 1/2\} \to 1 - I(W)$ by weak polarization, we conclude that
\begin{equation*}
  \lim_{N\to\infty} \frac{|\mathcal H_j|}{N}
  = 1 - I(\widetilde W_j)
  = H(B_j \mid \mathsf R_j),
\end{equation*}
which completes the proof.

\section{Proof of Theorem~\ref{prop:representation-partition}}
\label{app:proof-representation-partition}

For any mapping $\lambda\in\Lambda_q$ and $j\in[1:q]$,
distinct reachable prefixes $a_1^{j-1}$ identify distinct cells
$\mathcal Q_{j-1}^{\lambda}(a_1^{j-1})$ of $\Pi_{j-1}^{\lambda}$,
and every cell of positive probability is identified by a unique
reachable prefix. Since unreachable prefixes have probability zero, all identities below hold almost surely. Throughout, $j\in[1:q]$ is fixed, and only the partitions at depths $j-1$ and $j$ enter the argument.

\subsection{Equivalence Under Identical Adjacent Partitions}

Suppose $\Pi_{j-1}^\lambda=\Pi_{j-1}^{\lambda'}$ and $\Pi_j^\lambda=\Pi_j^{\lambda'}$, and denote these common partitions by $\Pi_{j-1}$ and $\Pi_j$. Because both mappings induce $\Pi_{j-1}$, there exists a bijection $h_{j-1}$ from the prefixes reachable under $\lambda$ to those reachable under $\lambda'$ such that $\mathcal Q_{j-1}^{\lambda'}\bigl(h_{j-1}(a_1^{j-1})\bigr)= \mathcal Q_{j-1}^{\lambda}(a_1^{j-1})$. Because both mappings induce $\Pi_j$, they split every cell of $\Pi_{j-1}$ into the same unordered pair of child cells and differ at most in which child is assigned the bit~$0$. Hence there exists a binary function $g_j$ on the reachable prefixes such that
\begin{equation}\label{eq:pc-relabel}
  \mathsf R_j^{\lambda'}
= \bigl(Y_U,h_{j-1}(B^\lambda_{[1:j-1]})\bigr),
\qquad
B_j^{\lambda'}
= B_j^\lambda\oplus g_j(B_1^{j-1,\lambda}).
\end{equation}
This remains valid when one child of a cell is empty, since the $j$-th bit is then constant on that cell under both mappings.

Applying~\eqref{eq:pc-relabel} componentwise across the $N$ i.i.d.\ source copies shows that $\mathsf R_j^{N,\lambda'}$ is the image of $\mathsf R_j^{N,\lambda}$ under a coordinatewise bijection. For $t\in[1:N]$, let $E_{j,t}\triangleq g_j(B_{1,t}^{j-1,\lambda})$. Set $E_j^N\triangleq(E_{j,1},\ldots,E_{j,N})$ and $\widetilde E_j^N\triangleq E_j^N G_N$. Then
\begin{equation}\label{eq:pc-xor}
  B_j^{N,\lambda'}
= B_j^{N,\lambda}\oplus E_j^N,
\qquad
V_j^{N,\lambda'}
= V_j^{N,\lambda}\oplus\widetilde E_j^N,
\end{equation}
where both $E_j^N$ and $\widetilde E_j^N$ are deterministic functions of $\mathsf R_j^{N,\lambda}$.

For any $i\in[1:N]$, let
$\mathcal F\triangleq\sigma(V_j^{i-1,\lambda},\mathsf R_j^{N,\lambda})$.
The relation
$V_j^{i-1,\lambda'}
 =V_j^{i-1,\lambda}\oplus\widetilde E_j^{i-1}$
and the coordinatewise bijection for the side information show that
$V_j^{i-1,\lambda'}$ and $\mathsf R_j^{N,\lambda'}$ are determined
by $\mathcal F$ almost surely. Exchanging $\lambda$ and $\lambda'$
shows that $\sigma(V_j^{i-1,\lambda'},\mathsf R_j^{N,\lambda'})$
and $\mathcal F$ agree modulo null sets.
Since $\widetilde E_{j,i}$ is $\mathcal F$-measurable, we have
\[
  \Pr\{V_{j,i}^{\lambda'}=v\mid\mathcal F\}
  =\Pr\{V_{j,i}^{\lambda}
        =v\oplus\widetilde E_{j,i}\mid\mathcal F\}
  \quad\text{a.s.},\qquad v\in\{0,1\},
\]
so the two conditional distributions differ at most by a permutation of $\{0,1\}$. Thus, the two posterior reliabilities are equal almost surely. By Proposition~\ref{prop:ivb-exact-recursion}, this implies $\nu_{j,N}^{(i),\lambda}=\nu_{j,N}^{(i),\lambda'}$. Taking the minimum over $v\in\{0,1\}$ and the expectation in~\eqref{eq:bit-pos-error-bhatt} 
gives
\begin{align*}
  p_{j,i}^{\mathrm{out}}(\lambda')
  &=\mathbb E\Bigl[\min_{v\in\{0,1\}}\Pr\bigl\{V_{j,i}^{\lambda'}=v\bigm|\mathcal F\bigr\}\Bigr]\\
  &=\mathbb E\Bigl[\min_{v\in\{0,1\}}\Pr\bigl\{V_{j,i}^{\lambda}=v\bigm|\mathcal F\bigr\}\Bigr]
  =p_{j,i}^{\mathrm{out}}(\lambda),
\end{align*}
which establishes part~(i). If $\boldsymbol\Pi^\lambda=\boldsymbol\Pi^{\lambda'}$, the hypothesis holds for every $j\in[1:q]$, which gives the chain-level statement.

\subsection{Separation Under Distinct Splits of a Common Parent Partition}

Suppose $\Pi_{j-1}^\lambda=\Pi_{j-1}^{\lambda'}\triangleq\Pi_{j-1}$ but $\Pi_j^\lambda\neq\Pi_j^{\lambda'}$, and let $m\triangleq|\mathcal S|$. If $m\le2$, then $q=\lceil\log_2 m\rceil\le1$ and every injective mapping induces the same chain, so this case does not arise; hence $m\ge3$. Since $\Pi_j^\lambda$ and $\Pi_j^{\lambda'}$ are distinct refinements of $\Pi_{j-1}$, some parent cell $C\in\Pi_{j-1}$ is partitioned differently by $\lambda$ and $\lambda'$. Consequently, there exist two elements $s,t\in C$ that are separated into different child cells under one mapping and placed into the same child cell under the other. Since the claim is symmetric in $\lambda$ and $\lambda'$, we assume that $\lambda$ separates $s$ and $t$.

Consider a systematic channel whose output $Y_U$ is independent of $U$, e.g., a completely noisy BMS channel $W_s$. The target distribution $P_S$ constructed below and this channel are used for every blocklength $N$. For $\tilde\lambda\in\{\lambda,\lambda'\}$ and $Q\in\Pi_{j-1}$, let $Q^{\tilde\lambda,0}$ and $Q^{\tilde\lambda,1}$ denote the depth-$j$ children of $Q$ under $\tilde\lambda$ that are assigned the bits $0$ and $1$, respectively, with empty children assigned probability zero. Define
\begin{equation}\label{eq:pc-stage-err}
  \bar p_j(\tilde\lambda)\triangleq\sum_{Q\in\Pi_{j-1}}
  \min\bigl\{P_S(Q^{\tilde\lambda,0}),P_S(Q^{\tilde\lambda,1})\bigr\}.
\end{equation}
Since $\min\{a,b\}\le(a+b)/2$, we have $0\le\bar p_j(\tilde\lambda)\le1/2$.

Because $Y_U$ is independent of $U$, the side information $\mathsf R_j^{\tilde\lambda}$ conveys information about $S$ only through the prefix, which identifies the cell $Q\in\Pi_{j-1}$ containing $S$. The bit $B_j^{\tilde\lambda}$ indicates which child of $Q$ contains $S$. Hence, on the event $\{S\in Q\}$, the posterior of $B_j^{\tilde\lambda}$ given $\mathsf R_j^{\tilde\lambda}$ assigns probability $P_S(Q^{\tilde\lambda,b})/P_S(Q)$ to $b\in\{0,1\}$, and the reliability in~\eqref{eq:ivb-blackwell-reliability}
equals
\begin{equation*}
  d_Q^{\tilde\lambda}\triangleq
  \frac{\bigl|P_S(Q^{\tilde\lambda,0})-P_S(Q^{\tilde\lambda,1})\bigr|}{P_S(Q)}.
\end{equation*}
Under a full-support $P_S$, every $Q\in\Pi_{j-1}$ has $P_S(Q)>0$, and the Blackwell measure~\eqref{eq:ivb-blackwell-measure} 
of the component source $(B_j^{\tilde\lambda},\mathsf R_j^{\tilde\lambda})$ is
\begin{equation}\label{eq:pc-noisy-measure}
  \nu_j^{\tilde\lambda}=\sum_{Q\in\Pi_{j-1}}P_S(Q)\,\Delta_{d_Q^{\tilde\lambda}}.
\end{equation}
Using $|a-b|=a+b-2\min\{a,b\}$ and $\sum_{Q\in\Pi_{j-1}}\bigl[P_S(Q^{\tilde\lambda,0})+P_S(Q^{\tilde\lambda,1})\bigr]=1$, its first moment is
\begin{equation}\label{eq:pc-first-moment}
  \int_{[0,1]}x\,\nu_j^{\tilde\lambda}(\mathrm dx)
  =\sum_{Q\in\Pi_{j-1}}\bigl|P_S(Q^{\tilde\lambda,0})-P_S(Q^{\tilde\lambda,1})\bigr|
  =1-2\bar p_j(\tilde\lambda).
\end{equation}

The following identity in fact holds for an arbitrary systematic channel.
Let $N=2^n$. By \eqref{eq:ivb-exact-recursion}, the first synthetic measure
$\nu_{j,N}^{(1),\tilde\lambda}$ is obtained from
$\nu_j^{\tilde\lambda}$ by $n$ successive minus transforms.
By \eqref{eq:ivd-minus-derivation}, each minus transform squares the first moment. Hence,
\[
    \int_{[0,1]} x\,\nu_{j,N}^{(1),\tilde\lambda}(\mathrm{d}x)
    =
    \left(
        \int_{[0,1]} x\,\nu_j^{\tilde\lambda}(\mathrm{d}x)
    \right)^N
    =
    \left[
        1-2\operatorname{err}\!\left(\nu_j^{\tilde\lambda}\right)
    \right]^N.
\]
Proposition~\ref{prop:ivb-exact-recursion} and \eqref{eq:ivb-blackwell-pe} give
\begin{equation}    p_{j,1}^{\mathrm{out}}(\tilde\lambda)
    =\operatorname{err}\!\left(\nu_{j,N}^{(1),\tilde\lambda}\right)
    =
    \frac{ 1-\left[1-2\operatorname{err}\!\left(\nu_j^{\tilde\lambda}\right)
        \right]^N
    }{2}.\label{eq:pc-closed-form}
\end{equation}
For every finite polar blocklength $N$, the right-hand side is strictly increasing in $\operatorname{err}(\nu_j^{\tilde\lambda})\in[0,1/2]$.
For the completely noisy systematic channel considered above, \eqref{eq:pc-first-moment}
yields $\operatorname{err}(\nu_j^{\tilde\lambda})
=\bar p_j(\tilde\lambda)$. It therefore suffices to construct $P_S$
such that $\bar p_j(\lambda)\ne\bar p_j(\lambda')$.

Choose
\begin{equation}\label{eq:pc-delta}
  0<\delta<\frac{1}{3(m-2)},\qquad
  a_\delta\triangleq\frac{1-(m-2)\delta}{2},
\end{equation}
and define the full-support target distribution
\begin{equation}\label{eq:pc-prior}
  P_S(s)=P_S(t)=a_\delta,\qquad
P_S(s')=\delta
\quad\text{for all }s'\in\mathcal S\setminus\{s,t\},
\end{equation}
which is induced by any full-support source distribution $P_U$ satisfying $P_U(\mathcal U_{s'})=P_S(s')$ for all $s'\in\mathcal S$. Under $\lambda$, the elements $s$ and $t$ lie in different children of $C$, so $\min\{P_S(C^{\lambda,0}),P_S(C^{\lambda,1})\}\ge a_\delta$. Under $\lambda'$, both $s$ and $t$ lie in the same child of $C$. Thus the other child of $C$, as well as every cell $Q\in\Pi_{j-1}\setminus\{C\}$, is contained in $\mathcal S\setminus\{s,t\}$. Summing~\eqref{eq:pc-stage-err} over $Q\in\Pi_{j-1}$ therefore bounds $\bar p_j(\lambda')$ by the total mass $(m-2)\delta$ of $\mathcal S\setminus\{s,t\}$, which yields
\begin{equation}\label{eq:pc-separation}
  \bar p_j(\lambda)\ge a_\delta>(m-2)\delta\ge\bar p_j(\lambda'),
\end{equation}
where the strict inequality follows from~\eqref{eq:pc-delta}. By~\eqref{eq:pc-closed-form} and its strict monotonicity, $p_{j,1}^{\mathrm{out}}(\lambda)>p_{j,1}^{\mathrm{out}}(\lambda')$ for every polar blocklength $N=2^n$, $n\ge0$, under the same $P_S$ and systematic channel. This establishes part~(ii).

\bibliographystyle{IEEEtran}
\begingroup
\hypersetup{urlcolor=black}
\bibliography{ref}
\endgroup

\end{document}